\documentclass[acmsmall,screen,nonacm]{acmart}
\acmYear{2026}
\startPage{1}

\setcopyright{none}

\usepackage{booktabs}
\usepackage{subcaption}
\usepackage[percent]{overpic}
\usepackage{xspace}
\usepackage{amsthm}
\usepackage[linesnumbered]{algorithm2e}
\usepackage{empheq}
\usepackage{amsmath, bm}
\usepackage{mathtools}
\usepackage{pifont}
\usepackage{array}
\usepackage{multirow}
\usepackage{wrapfig}
\usepackage{listings}
\usepackage[inline]{enumitem}
\usepackage{multicol}
\usepackage{bm}

\newtheorem*{theorem*}{Theorem}
\newtheorem{theorem}{Theorem}

\newtheorem*{corollary*}{Corollary}

\newtheorem*{lemma*}{Lemma}
\newtheorem{lemma}{Lemma}
\newtheorem*{property*}{Property}
\newtheorem{property}{Property}

\theoremstyle{definition}
\newtheorem{definition}{Definition}[section]

\newcommand{\eg}{\emph{e.g.}\xspace}
\newcommand{\ie}{\emph{i.e.}\xspace}
\newcommand{\etal}{\emph{et al.}\xspace}
\newcommand{\ro}{\textnormal{RO}\xspace}
\newcommand{\RO}{\textnormal{RO}\xspace}
\newcommand{\rz}{\textnormal{RZ}\xspace}

\newcommand{\ru}{\textnormal{RU}\xspace}
\newcommand{\rd}{\textnormal{RD}\xspace}
\newcommand{\rn}{\textnormal{RN}\xspace}

\newcommand{\rne}{\textnormal{RNE}\xspace}
\newcommand{\faith}{\textnormal{FR}\xspace}
\newcommand{\fma}{\texttt{fma}}

\newcommand{\ufp}{\textnormal{ufp}\xspace}
\newcommand{\ulp}{\textnormal{ulp}\xspace}

\newcommand{\fpred}{\textnormal{pred}}
\newcommand{\fsucc}{\textnormal{succ}}

\newcommand{\sign}{\textnormal{sign}}
\newcommand{\Z}{\mathbb{Z}}
\newcommand{\F}{\mathbb{F}}
\newcommand{\fl}{\textnormal{fl}}
\newcommand{\R}{\mathbb{R}}
\newcommand{\rlibm}{\textsc{RLibm}\xspace}

\usepackage[linesnumbered]{algorithm2e}
\DontPrintSemicolon
\SetKwProg{Fn}{Function}{}{}
\SetKwComment{Comment}{// }{}

\newcommand{\fts}{\textsc{FastTwoSum}\xspace}
\newcommand{\tp}{\textsc{TwoProd}\xspace}
\newcommand{\es}{\textsc{ExtractScalar}\xspace}
\newcommand{\ev}{\textsc{ExtractVector}\xspace}

\newcommand{\rorneadd}{\textsc{RO-RNE-Add}\xspace}
\newcommand{\esro}{\textsc{ExtractScalarRO}\xspace}
\newcommand{\evro}{\textsc{ExtractVectorRO}\xspace}
\newcommand{\transformro}{\textsc{TransformRO}\xspace}
\newcommand{\transformkro}{\textsc{TransformKRO}\xspace}

\newcommand{\accsignro}{\textsc{AccSignRO}\xspace}
\newcommand{\nearsum}{\textsc{NearSum}\xspace}
\newcommand{\oddsum}{\textsc{OddSum}\xspace}
\newcommand{\odddot}{\textsc{OddDot}\xspace}
\newcommand{\infersign}{\textsc{QuickInfer}\xspace}

\newcommand{\cmark}{\ding{51}}
\newcommand{\xmark}{\textcolor{red}{\ding{55}}}

\newcommand{\PreserveBackslash}[1]{\let\temp=\\#1\let\\=\temp}
\newcolumntype{C}[1]{>{\PreserveBackslash\centering}p{#1}}

\hypersetup{plainpages=false,hypertexnames=false}

\begin{document}
\title[OddDot: Formally Verified, Correctly Rounded Dot Products under
  Round-to-Odd]{OddDot: Formally Verified, Correctly Rounded Dot Products
  under Round-to-Odd}
\subtitle{Rutgers Department of Computer Science Technical Report DCS-TR-767}

\author{Sehyeok Park}
\affiliation{%
  \institution{Rutgers University}
  \country{USA}}
\email{sp2044@cs.rutgers.edu}

\author{Tung-Che Chang}
\affiliation{%
  \institution{Rutgers University}
  \country{USA}}
\email{tc.chang@rutgers.edu}

\author{Jay P. Lim}
\affiliation{%
  \institution{University of California, Riverside}
  \country{USA}}
\email{jlim@ucr.edu}

\author{Santosh Nagarakatte}
\affiliation{%
  \institution{Rutgers University}
  \country{USA}}
\email{santosh.nagarakatte@cs.rutgers.edu}

\begin{abstract}
Correctly rounded dot products are vital for reproducibility in
scientific computing and machine learning. Existing algorithms assume
round-to-nearest arithmetic, whereas emerging accelerators and
standards such as IEEE~P3109 increasingly adopt \emph{round-to-odd}
(sticky rounding). Because round-to-odd uniquely guarantees error-free
double rounding, a single $p$-bit round-to-odd result can be rounded
once to yield the exact correctly rounded answer in any standard
rounding mode for any precision up to $p-2$ bits. However, classical
round-to-nearest distillation algorithms lose their exactness
guarantees when executed in round-to-odd arithmetic.

This paper proposes \odddot and \oddsum, the first algorithms for
correctly rounded dot products and summations using purely
round-to-odd operations. After expanding $n$ pairwise products into
$2n$ exact terms, our approach combines three
ideas. (1)~\emph{Lossless high-to-low bit extraction} to iteratively
peel off and sum aligned leading bits without rounding
error. (2)~\emph{Constant-time tight candidate synthesis} to fold the
extracted partial sums into a faithfully rounded candidate using just
three synthesized round-to-nearest additions.  (3)~\emph{Odd-parity
(sticky-bit) early exit and fast sign inference}, which returns
immediately whenever the candidate's significand is odd and otherwise
resolves the remainder's sign in $O(1)$ time in common cases. We
verify our algorithms with both paper-and-pencil proofs and an
end-to-end Lean~4 mechanization. Our prototype runs over $4\times$
faster than MPFR while achieving $100\%$ correct rounding across all
five standard rounding modes for target precisions $p \le 51$.
\end{abstract}

\maketitle

\section{Introduction}
\label{sec:intro}

Computing the dot product of two vectors, $x \cdot y = \sum_{i=1}^{n}
x_i y_i$, is a foundational primitive in scientific computing,
numerical linear algebra, signal processing, and machine learning. Yet
evaluating a dot product accurately in finite-precision floating-point
(FP) arithmetic is surprisingly difficult. Each pairwise multiplication
discards up to half of its exact product bits, and subsequent additions
compound these roundoff errors. The accuracy loss is particularly
severe under \emph{catastrophic cancellation}, when intermediate sums
of similar magnitude and opposite sign cancel their leading significant
bits, leaving behind mostly roundoff noise. On ill-conditioned inputs,
standard recursive implementations and heavily tuned vendor libraries
such as NVIDIA's \texttt{cublasDdot}~\cite{cublas} can silently lose
\emph{every} bit of accuracy while producing platform-dependent results.

\textbf{A case for correctly rounded results}. The gold standard for
numerical accuracy and bitwise reproducibility is \emph{correct
rounding}~\cite{ieee754:2019}: returning the exact same FP value as if
$x \cdot y$ were computed in infinite real precision and rounded once at
the very end. The need for correct rounding has grown even more urgent
as modern workloads span a rapidly expanding ecosystem of FP formats
(\eg, from binary64 and binary32 down to bfloat16, binary16, FP8, and
emerging low-bitwidth machine learning formats) across all standard
rounding modes. Maintaining specialized correctly rounded routines for
every combination of format and rounding mode is impractical, whereas
falling back to arbitrary-precision software libraries such as GNU
MPFR~\cite{laurent:mpfr:2007} incurs steep runtime overhead. Ideally,
one would evaluate a dot product \emph{once} in a higher working
precision (\eg, binary64) and round that single result down to any
target precision and rounding mode.

Unfortunately, existing correctly rounded summation and dot-product
algorithms (\eg,
\nearsum~\cite{rump:accsum-1:siam:2008,rump:accsum-2:siam:2009} and
the Ozaki scheme~\cite{ozaki:ozaki-scheme:2012}) target
round-to-nearest-ties-to-even (\rne), which suffers from
\emph{double-rounding errors}~\cite{boldo:ro:2005,
  boldo:ro-emul:trans:2008,lim:rlibm-all:popl:2022,
  park:rlibm-multi:pldi:2025}. An
intermediate \rne rounding can map an inexact real value onto the
exact midpoint of a narrower target format, erasing the directional
information needed to break ties correctly in the second rounding no
matter how much extra precision is used.

\textbf{The round-to-odd mode}. Under \emph{round-to-odd} (\ro, also
known as \emph{sticky rounding})~\cite{goldberg:fp:acm:1991,
  ieee754:2019}, if a real value is exactly representable in the
working FP format $\F$, \ro returns it unchanged; otherwise, \ro rounds
to the unique adjacent FP neighbor whose integer significand is
\emph{odd} (\ie, its least significant bit is $1$). Intuitively, \ro
acts as a lossless algebraic sticky bit: an even significand certifies
that a value is exact, whereas an odd significand records that a
non-zero tail was folded into the least significant bit.

\textbf{\ro avoids double-rounding errors}. Rounding an exact real
value to $p$-bit \ro preserves all exactness and tie-breaking
information required by a subsequent rounding to any target precision up
to $p - 2$ bits under \emph{any} standard rounding mode (\rne, \rd,
\ru, \rz, or \ro)~\cite{boldo:ro:2005, boldo:ro-emul:trans:2008}. Just
as the \rlibm project exploits \ro to build single-implementation
universal math libraries for elementary
functions~\cite{lim:rlibm-all:popl:2022,park:rlibm-multi:pldi:2025,
  aanjaneya:hull-rlibm:pldi:2024}, a single $p$-bit \ro dot product
serves as a universal oracle across narrower FP formats and all five
rounding modes.

\textbf{\ro in emerging standards}. Beyond its classical role as an
internal hardware sticky bit~\cite{goldberg:fp:acm:1991} and a tool for
software \texttt{fma} emulation~\cite{boldo:ro:2005,
  boldo:ro-emul:trans:2008}, \ro has recently become a first-class
standard rounding mode: it has been adopted by the IEEE P3109 working
group for machine learning arithmetic~\cite{chang:flops:fmcad:2026,p3109wg:p3109:2026} and is under consideration by
the IEEE-754 2029 working group. This adoption creates an immediate
need for core numerical kernels that execute natively in \ro arithmetic.

\textbf{Challenges of correctly rounded dot products with \ro}.
Computing a correctly rounded dot product natively in uniform $p$-bit
\ro arithmetic poses fundamental challenges, especially without wider
hardware accumulators or arbitrary-precision software. One cannot
simply compute an \rne dot product and round it to \ro without
reintroducing double-rounding errors. Moreover, state-of-the-art
distillation algorithms based on error-free transformations (EFTs),
such as
\nearsum~\cite{rump:accsum-1:siam:2008,rump:accsum-2:siam:2009}, break
when executed under \ro for two reasons. First, classical bit-slicing
EFTs extract high-order bits by adding and subtracting power-of-two
masks ($2^k$) whose significands are \emph{even} (ending in
$0$). Under \ro, adding any tiny non-zero summand forces sticky
rounding to flip the mask's last bit from $0$ to $1$, injecting a
large spurious error at the mask's scale that corrupts both the
extracted slice and the low-order remainder. Second, folding the
extracted partial sums into a faithfully rounded candidate, which is
strictly bracketed by the true sum's adjacent FP neighbors, relies on
\rne's tight $\frac{1}{2}\ulp$ error bound. Native \ro addition, by
contrast, can err by up to a full $\ulp$, pushing the candidate across
an FP neighbor boundary and invalidating the final rounding decision.

\textbf{\odddot and \oddsum}. This paper presents \odddot (and its
core summation engine \oddsum), an efficient, formally verified
algorithm that computes correctly rounded dot products natively in a
uniform $p$-bit FP format $\F$ under \ro. Assuming \emph{only} five
primitive $p$-bit operations (\ie, correctly rounded \ro addition,
multiplication, and fused-multiply-add, as well as $\fpred(x)$ and
$\fsucc(x)$), \odddot overcomes the pitfalls of \ro arithmetic and
turns \ro's parity structure into a performance advantage in three
stages.

\textbf{Lossless odd-mask bit extraction}. \odddot first applies \tp,
an exact EFT for multiplication, to reduce an $n$-element dot product
to an exact $2n$-element vector sum. Building on odd-mask scalar
splitting~\cite{park:odd-fts:2026}, \oddsum iteratively slices this
vector from high-order to low-order bits using shared \emph{odd masks}
whose least significant bit is already $1$. By reserving sufficient
carry bits, \odddot executes all $O(n)$ vector passes in fast, native
$p$-bit \ro arithmetic with zero intermediate rounding error.

\textbf{Faithful candidate synthesis via $O(1)$ emulated \rne}.  Once
sufficient post-cancellation bits have been accumulated, \oddsum
sidesteps \ro's full-$\ulp$ looseness without slowing down its vector
loops: it folds the leading partial sums and approximate residual into
a faithfully rounded candidate and exact residual decomposition using
\emph{just three} $O(1)$ software-synthesized \rne additions built
entirely from \ro primitives.

\textbf{Sticky-bit early exit and fast sign inference}. \odddot
exploits \ro's odd-parity geometry as an algorithmic shortcut.
Whenever the faithful candidate has an \emph{odd} significand (\ie,
both its FP neighbors are even), \oddsum returns it immediately
without inspecting the remainder. When the faithful candidate is
\emph{even}, the correctly rounded \ro result depends solely on the
exact \emph{sign} of the residual, which our fast interval filter
resolves in $O(1)$ time from already-computed quantities in nearly all
cases.

To provide rigorous correctness guarantees, we develop parameterized
mathematical proofs over general $p$-bit binary FP formats and
mechanize the end-to-end correctness proof of the core \odddot
pipeline in Lean~4, building on the FLoPS
library~\cite{chang:flops:fmcad:2026}. Across a wide range of vector
dimensions and condition numbers, \odddot delivers $100\%$ correctly
rounded results across all standard rounding modes and target
precisions up to $p - 2$ bits while running $4\times$ faster on
average than GNU MPFR's correctly rounded dot product.

\section{Background}
\label{sec:background}

\textbf{Floating-Point representations}. A general binary FP format
$\F$ is parameterized by the available precision $p$ (\eg, 53 for
binary64) and exponent bounds $[E_{min}, E_{max}]$.  Any non-zero
finite real value $x \in \F$ is representable as $x = M_{x} \times
2^{E_{x}-p+1}$ using a unique pair of $M_{x}, E_{x} \in
\mathbb{Z}$. $M_{x}$ and $E_{x}$ represent the binary
\textit{significand} and \textit{exponent}, respectively.  An FP value
$x$ is normal when $|M_{x}| \in [2^{p - 1}, 2^{p})$ and $E_{min} \leq
  E_{x} \leq E_{max}$, while $x$ is subnormal when $|M_{x}| \in (0,
    2^{p-1})$ and $E_{x} = E_{min}$.

FP standards~\cite{ieee754:2019, p3109wg:p3109:2026,
  Micikevicius:ofp8:2023, intel:bfloat16:2018} specify binary
encodings, precision, exponent bounds, and special values (\eg, $\pm
\infty$, $\mathit{NaN}$). For example, the IEEE-754 
binary format~\cite{ieee754:2019} 
encodes FP values in $K$ bits consisting of one
sign bit, $W = K - p$ exponent bits, and $p-1$ mantissa bits. For
normal values $x$, the bias-scaled exponent bits store $E_{bits} =
E_{x} + B$ where the bias $B = 2^{W-1}-1$, and mantissa bits encode
$|M_{x}|$ excluding the implicit leading bit. A zero exponent field
represents subnormal values where the mantissa directly encodes
$|M_{x}|$, or signed zero if the mantissa field is zero. When the
exponent bits are all ones ($E_{bits} = 2^W - 1$), it encodes either
infinities (zero mantissa field) or $\mathit{NaN}$s otherwise.

We do not assume a particular FP format. Instead, we make a broader
set of assumptions for the chosen format $\F$: $p \ge 2$ and $\F$ is
an \textit{unbounded} format, where no overflow occurs under the
chosen $\F$ (\ie, no explicit bound on $E_{max}$). We also assume 
$E_{min} < 0$. Finally, all inputs
are finite real values representable in $\F$. Hence, the value set of
$\F$ considered in this paper is a subset of reals $\mathbb{R}$ (\ie,
no $\pm \infty$ or $\mathit{NaN}$).

For a given $r \in \mathbb{R}$, we define the FP predecessor $\fpred(r)$ as
the largest value in $\F$ smaller than $r$, \ie, $\fpred(r) = 
\text{max}\{x \in \F \vert x < r \}$. Similarly, the FP successor
$\fsucc(r)$ is defined as $\fsucc(r) = \text{min}\{x \in \F \vert x >
r \}$. Collectively, they form the FP neighbors of $r$. We denote by $\alpha$ 
the smallest non-zero magnitude in $\F$, which
is $2^{E_{min}-p+1}$.  We denote by $u = 2^{-p}$ the unit round-off,
which is the distance between 1 and its FP predecessor.
Given $\alpha$ and $u$, the distance between $r$ and its FP neighbors is 
bounded by the unit in the last place ($\ulp(r)$), which is in turn determined 
by $r$'s exponent $e_{r}$ and the unit in the first place ($\ufp(r)$):

\begin{definition}
  \small
\label{def:ufp-ulp}
For $r \in \mathbb{R}$,
\begin{center}
\begin{minipage}{.3\linewidth}
\begin{align*}
	e_r = \begin{cases}
		-\infty &\text{if } r = 0\text{,}\\
		\lfloor \text{log}_{2}(|r|) \rfloor &\text{otherwise}
	\end{cases}
\end{align*}
\end{minipage}
\begin{minipage}{.2\linewidth}
\begin{align*}
	\ufp(r) = 2^{e_r}
\end{align*}
\end{minipage}
\begin{minipage}{.4\linewidth}
\begin{align*}
	\ulp(r) = 
	\begin{cases}
		2u \cdot \ufp(r) &\text{if } |r| \ge 2^{E_{min}}\text{,}\\
		\alpha &\text{otherwise}
	\end{cases}
\end{align*}
\end{minipage}
\end{center}
\end{definition}

Abstractly, if $r \in \F$, $\ufp(r)$ and $\ulp(r)$ represent the
magnitude of the most and least significant bit in the significand,
respectively. If $r \notin \F$, then $\ufp(r)$ and $\ulp(r)$ describe
the magnitude of the significand bits of $r$ truncated to $p$ bits.

\begin{figure}[t!]
  \includegraphics[width=\linewidth]{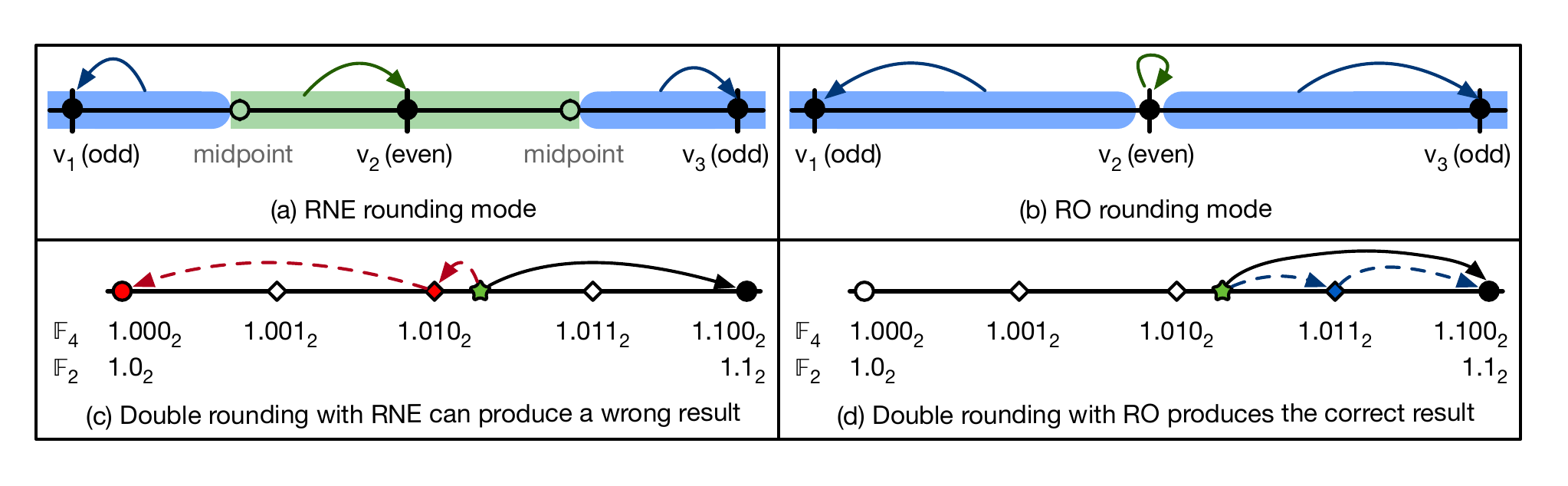}
  \caption{\small Rounding boundaries for adjacent FP values $v_1$,
    $v_2$, and $v_3$ under (a) \rne and (b) \ro rounding modes. (c)
    Double rounding error with \rne rounding: directly rounding the
    real value (star) to a 2-bit precision format $\F_2$ produces
    $1.1_2$ (solid arrow). However, rounding through a 4-bit precision
    $\F_4$ followed by another rounding to $\F_2$ using \rne produces
    the incorrect result $1.0_2$ (dotted arrows). (d) Instead, using
    \ro for the intermediate rounding to $\F_4$ preserves correct
    rounding to $\F_2$ under any standard rounding mode (dotted arrow
    shows the case for \rne rounding).}
  \label{fig:rounding}
\end{figure}

\textbf{Floating-Point rounding and roundoff error}. With a finite
($p$-bit) precision, an FP format $\F$ can only represent a discrete
subset of real numbers. Hence, rounding operations $\circ : \mathbb{R}
\to \F$ are used to map arbitrary real values $r \in \mathbb{R}$ to
$\F$. Rounding subsequently induces a rounding error $\delta = r -
\circ(r)$. A notable requirement for controlling this error is
\textit{faithfulness}. A rounding operation $\circ$ is faithful if for
all $r \in \mathbb{R}$, $\circ(r) = r$ when $r \in \F$ and $\circ(r)
\in \{ \fpred(r), \fsucc(r) \}$ otherwise.  Abstractly, faithful
rounding preserves the exact result if $r \in \F$ and otherwise
restricts rounding to one of the two FP neighbors, bounding the
roundoff error to $|\delta| < \ulp(r)$. We use $\circ \in \faith$ to
denote that the given rounding operation $\circ$ is faithful.

A correctly rounded result is a faithfully rounded result that adheres
to a specific rounding mode. The IEEE-754 standard supports four
faithful rounding modes: round-to-nearest-ties-to-even ($\rne$),
round-down ($\rd$), round-up ($\ru$), and round-towards-zero
($\rz$). The IEEE-754 standard specifies \rne as the default rounding
mode, which returns the closest FP neighbor. In the case that $r$ is
at the exact midpoint between its neighbors (\ie, $|\fsucc(r) - r| =
|\fpred(r) - r|$), $\rne$ chooses the neighbor with an \textit{even
  integer significand}. This results in a tighter error bound for
\rne, \ie, $|\delta| \leq \frac{1}{2}\ulp(r)$.
Figure~\ref{fig:rounding}(a) illustrates the rounding boundaries for
the \rne rounding mode.

To produce the correctly rounded arithmetic result, FP arithmetic
applies rounding to the exact result of an arithmetic
operation. Throughout the paper, we use $\oplus$, $\ominus$, and
$\otimes$ to denote FP addition, subtraction, and multiplication under
faithful rounding (\eg, $a \oplus b = \circ(a+b)$ for $a, b \in \F$
and a faithful rounding $\circ$).  We explicitly specify the rounding mode when
needed (\eg, $\rne(a+b)$).

\begin{wrapfigure}{R}{0.38\textwidth}
  \small
  \label{fig:scalar-eft}
  \begin{subfigure}[b]{0.19\textwidth}\centering
    \setlength{\abovedisplayskip}{0pt}
    \setlength{\abovedisplayshortskip}{0pt}
    \setlength{\belowdisplayskip}{0pt}
    \setlength{\belowdisplayshortskip}{0pt}
    \setlength{\jot}{0pt}
    \begin{align*}
      \texttt{\small Tw}&\texttt{\small oProd}(a, b)\text{\small :}\\
      &x = a \otimes b\\
      &y = \text{fma}(a, b, -x) \\
      &\text{\small return } x, y
    \end{align*}
    \caption{\centering}
    \label{fig:tp}
  \end{subfigure}
  \begin{subfigure}[b]{0.17\textwidth}\centering
    \setlength{\abovedisplayskip}{0pt}
    \setlength{\abovedisplayshortskip}{0pt}
    \setlength{\belowdisplayskip}{0pt}
    \setlength{\belowdisplayshortskip}{0pt}
    \setlength{\jot}{0pt}
    \begin{align*}
      \texttt{\small Fas}&\texttt{\small tTwoSum}(a, b)\text{\small :}\\
      &x = a \oplus b\\
      &z = x \ominus a\\
      &y = b \ominus z\\
      &\text{\small return } x, y
    \end{align*}
    \caption{\centering}
    \label{fig:fts}
  \end{subfigure}
  \caption{\small (a) The \tp algorithm guarantees $x + y = a \times
    b$ if the rounding error $\delta = a \times b - x$ incurred by the
    first operation is exactly representable in $\F$. Fused
    multiply-add ($\text{fma}$) performs both multiplication and
    addition with one instance of rounding (\ie, $y = \circ(a \times b
    - x)$).  (b) The \fts algorithm guarantees $x + y = a + b$ if the
    rounding error $\delta = a + b - x$ is exactly representable in
    $\F$ and $z = x \ominus a$ is exact.}
\end{wrapfigure}

\textbf{Round-to-odd rounding}.  The rounding mode of our focus is
\emph{round-to-odd} ($\RO$, also known as sticky
rounding). Historically, the idea of folding discarded low-order bits
into the least significant bit (LSB) dates back to von Neumann's
carry-free rounding scheme and the internal sticky bit of IEEE-754
hardware~\cite{goldberg:fp:acm:1991, ieee754:2019}, before Boldo and
Melquiond~\cite{boldo:ro:2005, boldo:ro-emul:trans:2008} formalized
$\RO$ as a first-class rounding mode to eliminate double-rounding
errors in software $\fma$ emulation.  More recently, $\RO$ has powered
the \rlibm framework for generating universal correctly rounded math
libraries~\cite{lim:rlibm-all:popl:2022,park:rlibm-multi:pldi:2025}. It
has been adopted as a standard rounding mode by the IEEE P3109 working
group for machine-learning
arithmetic~\cite{p3109wg:p3109:2026,chang:flops:fmcad:2026} and is under 
consideration by the IEEE-754 2029 working group.

Formally, for any real $r \in \R$, $\RO(r)$ returns $r$ if $r \in \F$;
otherwise, $r$ lies strictly between two adjacent FP neighbors
$\fpred(r)$ and $\fsucc(r)$ of opposite parity, and $\RO(r)$ returns
the unique neighbor whose integer significand is \emph{odd} (\ie, its
LSB is $1$). At the bit level, $\RO(r)$ truncates the binary
significand of $r$ to $p$ bits and sets the $p$-th bit to the logical
OR of itself and all discarded bits below position $p$.
As illustrated in Figure~\ref{fig:rounding}(b), the odd values
$v_1, v_3 \in \F$ attract the entire open intervals $(v_1, v_2)$ and
$(v_2, v_3)$ adjacent to the even value $v_2$, whereas the even value
$v_2$ is produced if and only if the real input equals $v_2$ \emph{exactly}.
Consequently, $\RO$ is faithful ($|\delta| < \ulp(r)$)
and losslessly records in the parity of the LSB whether a value is
exact or carries a non-zero inexact tail.

\textbf{Correct double rounding with RO}. An advantage of $\ro$
rounding is that it guarantees correct double rounding under suitable
precision. Double rounding is defined as an operation that first
rounds an input $r$ to an FP format $\F_{p'}$ with $p'$-bit precision
using a rounding mode $\diamond$, then subsequently rounds to a
lower-precision format $\F_{p}$ using a second rounding mode $\circ$,
where $p' > p$. Double rounding is correct if it produces the same
result as rounding $r$ directly to $\F_{p}$ with $\circ$, \ie,
$\circ_{p}(\diamond_{p'}(r)) = \circ_p(r)$. The subscripts denote the
target precision for each rounding operation.

Using \rne for the intermediate rounding ($\diamond = \rne$) does not
guarantee correct double rounding. Figure~\ref{fig:rounding}(c)
illustrates an example with $\diamond = \circ = \rne$. Directly
rounding the real value (star) to $\F_{2}$ produces $1.1_2$ (solid
arrow), whereas rounding the real value to $\F_{4}$ first using \rne
and then to $\F_{2}$ results in $1.0_2$ (dotted arrow). Double
rounding error arises because the intermediate \rne rounding can
discard information needed for the second
rounding~\cite{lim:rlibm-all:popl:2022,
  saiki:2026:doubleround}. Increasing $p'$ does not eliminate this
problem in general. Consequently, computing the correct \rne result of
a dot product using an existing correctly rounded algorithm (\eg,
\nearsum~\cite{rump:accsum-2:siam:2009}, Ozaki scheme~\cite{ozaki:ozaki-scheme:2012}) and then 
rounding it to \ro does not guarantee correct \ro results.

In contrast, using $\diamond = \ro$ guarantees correct double rounding
for $\circ \in \{\rne, \rd, \ru, \rz, \ro\}$ as long as $p' \geq p +
2$ and no overflow or underflow occurs~\cite{lim:rlibm-all:popl:2022,
  saiki:2026:doubleround, boldo:ro:2005}. The two additional precision
bits combined with \ro preserve all necessary information for the
correct second rounding.  Figure~\ref{fig:rounding}(d) illustrates
this guarantee for $\circ=\rne$ where double rounding matches the
directly rounded result. Hence, a dot product algorithm producing the
correct \ro result at $p + 2$ precision can be used to produce the
correctly rounded result in \rne, \rd, \ru, \rz, and \ro, for up to
$p$ precision.

\textbf{Error-free transformation of FP multiplication and addition}.
To develop an accurate numerical algorithm, it is often desirable to
capture the rounding errors emanating from primitive FP operations to
minimize loss of accuracy. For multiplications, this is done via \tp
(Figure~\ref{fig:tp}). Given two operands $a, b \in \F$, \tp produces
$x$, the FP product $\circ(a \times b)$, and $y$, an approximation of
the associated rounding error $\delta = a \times b - x$. In cases
where $\delta$ is exactly representable in $\F$, the sum $x + y$ is
the exact result of the operation and \tp is an error-free
transformation (EFT) for FP multiplication, \ie, $x + y = a \times
b$. \tp is an EFT for \textit{all faithful rounding modes} if the
exact product is an integer multiple of the smallest representable
value in $\F$, \ie, $a \times b \in \alpha \mathbb{Z}$.

Similarly, \fts (Figure~\ref{fig:fts}) approximates $a+b$ by producing
$x$, the FP sum $\circ(a + b)$, and $y$, an approximation of the
rounding error $\delta = a + b - x$. \fts is an EFT for FP addition if
$\delta$ as well as $x - a$ is exactly representable in $\F$. Unlike
the EFT condition for \tp, there is no universal condition for \fts
that applies to all rounding modes. Instead, a collection of prior
studies have established that \fts is an EFT under \rne if $a$ is an
integer multiple of the $\ulp$ of $b$, \ie, $a \in
\ulp(b)\mathbb{Z}$~\cite{jeannerod:fts-revisited:arith:2025,
  dekker:fts:1971}. Intuitively, this condition bounds the magnitude
of $a$ compared to $b$: The position of the least significant non-zero
bit in $a$'s significand must not be below the position of
$\ulp(b)$. Further, \fts is proven to be an EFT under \ro if (i) $a
\in \ulp(b)\mathbb{Z}$ and (ii) $a$ has an odd
significand~\cite{linnainmaa:fp-analysis:1974, park:odd-fts:2026}.

\begin{figure}[t!]
  \includegraphics[width=0.95\linewidth]{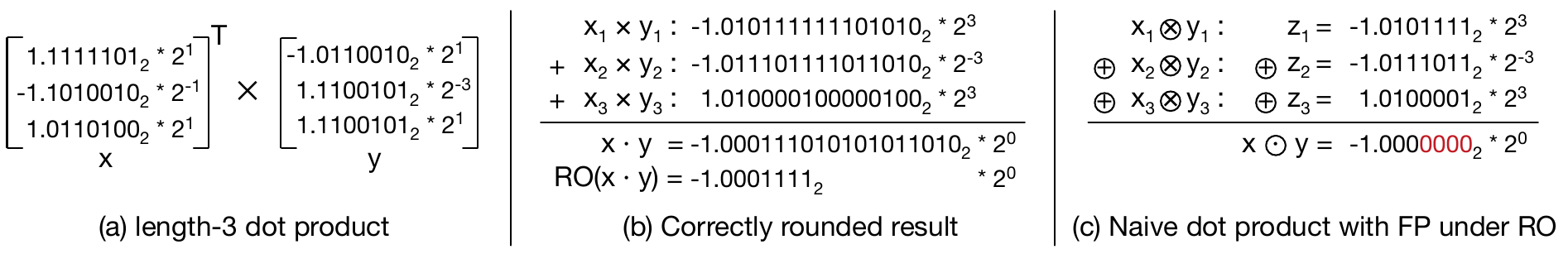}
  \caption{\small (a) An example of a dot product in the 8-bit
    precision FP format $\F$. (b) The correctly rounded result
    produced by computing the dot product in real arithmetic and
    rounding the final result to $\F$ is $-1.0001111_2 \times 2^0$. (c)
    However, naively computing the dot product with FP arithmetic 
    results in 4 bits of error. In this example, all operations
    ($\oplus$ and $\otimes$) use the $\circ = \ro$ rounding mode. }
  \label{fig:dot-prod-ex}
\end{figure}

\textbf{Challenges in computing dot products accurately}.  Consider a
dot product example $x \cdot y$ for two vector inputs $x$ and $y$ of
size $n=3$, as illustrated in Figure~\ref{fig:dot-prod-ex}(a).
The exact result is $x \cdot y = -1.00011101\dots_2 \times 2^0$.
Given the FP format $\F$ with 8-bit precision and \ro rounding, the
correctly rounded result is $\ro(x \cdot y) = -1.0001111_2 \times 2^0$
as shown in Figure~\ref{fig:dot-prod-ex}(b). However, naively
computing the identical sequence of operations using FP arithmetic
under \ro rounding produces $x \odot y = -1.0000000_2 \times 2^0$
where $\odot$ denotes the dot product routine executed with addition
and multiplication operations under \ro rounding. As highlighted in
Figure~\ref{fig:dot-prod-ex}(c), this naive FP execution suffers a
loss of four bits of precision.

The divergence between $x \cdot y$ and $x \odot y$ stems from a
combination of compounded roundoff errors in addition, multiplication,
and cancellation error. In general, the product of two $p$-bit
operands in $\F$ requires up to $2p$ bits of precision to be
represented exactly.  Hence, FP multiplication operators round away
the lower $p$ bits to satisfy $\F$'s precision, resulting in roundoff
error.

This error is subsequently propagated by the recursive accumulation sequence and
amplified by a cancellation effect. Consider the intermediate sum of
the first two pairwise products in Figure~\ref{fig:dot-prod-ex}(c),
$s_1 = \ro(z_1 + z_2) = -1.0110001_2 \times 2^3$. While the exact sum
requires 14 bits of precision, the lower 6 bits are rounded off to
conform to $\F$. The subsequent operation, $\ro(s_1 + z_3)$, adds two
values of similar magnitudes but opposing signs, canceling the three
most significant bits of the significands. Because both addends are
inexact results of the earlier computations, this causes the loss of
three bits of precision from a single operation, for a total of four
bits of error.

\section{High-Level Overview of \odddot}
\label{sec:overview}
\begin{figure}[t!]
  \includegraphics[width=0.95\linewidth]{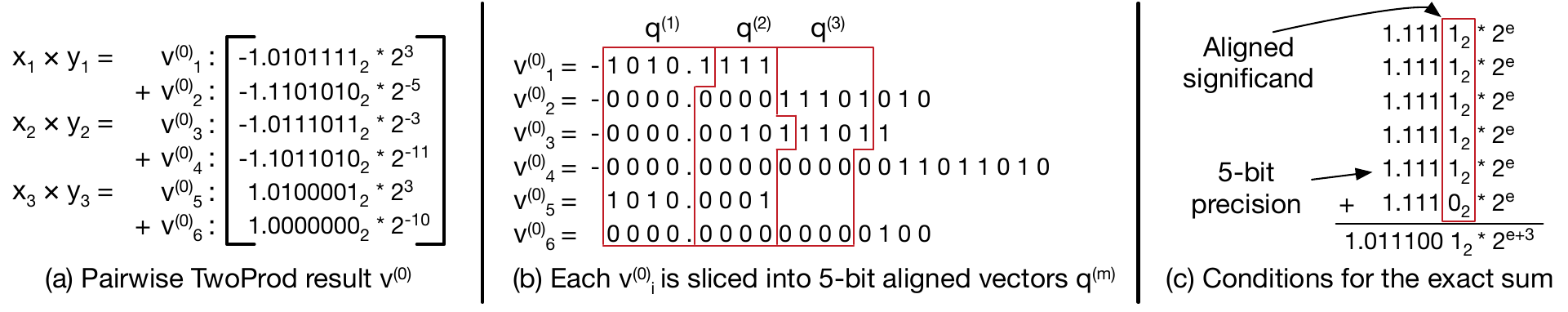}
  \caption{ An overview of how \odddot handles the pairwise
    multiplication and the subsequent summation to compute the correct
    \ro result of $x \cdot y$ from Figure~\ref{fig:dot-prod-ex}. (a)
    Each pairwise multiplication is performed with \tp to produce a
    six-element vector $v^{(0)}$ satisfying $x \cdot y=\sum_{i}v^{(0)}_{i}$. 
    (b) The vector is sliced into smaller vectors $q^{(1)}$, $q^{(2)}$,
    and $q^{(3)}$ (red regions) where the sum of each sliced vector is
    computed exactly and accumulated to a running sum. (c) Each vector sum 
    $\sum_iq^{(m)}_i$ is added without loss of precision because 6
    aligned, 5-bit precision FP numbers can be added exactly in
    8-bit precision.}
  \label{fig:approach-overview}
\end{figure}

\begin{figure}[t!]
  \includegraphics[width=0.95\linewidth]{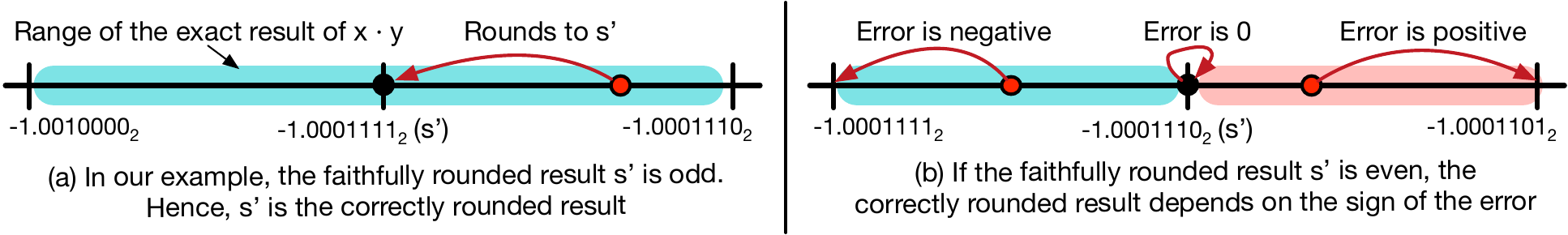}
  \caption{ Given a faithfully rounded result $s'$ of a real value
    $r$, (a) if $s'$ has an odd significand, then $s'$ is already the
    correctly rounded \ro result. (b) If $s'$ has an even significand,
    then the sign of the error $r - s'$ can determine the correctly
    rounded result. }
  \label{fig:approach-faithful}
\end{figure}

In this section, we present an end-to-end overview of $\odddot$ using
the running dot-product example from Figure~\ref{fig:dot-prod-ex} to
illustrate how our pipeline computes the correctly rounded result
under $\RO$.
Specifically, our framework operates in three phases.
(1)~\textbf{Error-free pairwise multiplication}.  We apply EFTs for
multiplication to reduce the $n$-element dot product $x \cdot y$ to an
exact summation over $2n$ FP terms $v^{(0)} \in \F^{2n}$
(Figure~\ref{fig:approach-overview}(a)).
(2) \textbf{Lossless high-to-low bit extraction and tight candidate
  synthesis}. We iteratively slice $v^{(0)}$ from high-order to
low-order bits using odd-mask EFTs for addition to extract aligned bit
windows $q^{(m)}$ whose elements sum with \emph{zero rounding error}
under $\RO$
(Figures~\ref{fig:approach-overview}(b)--(c)). Subsequently, we
combine the leading partial sums using just three software-synthesized
$\rne$ additions to obtain a faithfully rounded candidate $s'$ and its
exact residual.
(3) \textbf{Odd-parity early exit and fast sign inference}. We exploit
the odd-parity property of $\RO$ to return $s'$ \emph{immediately}
whenever its significand is odd
(Figure~\ref{fig:approach-faithful}(a)), and otherwise resolve the
exact sign of the residual via an $O(1)$ interval filter before
falling back to further bit extraction
(Figure~\ref{fig:approach-faithful}(b)).

\textbf{Why is our approach novel?} While our approach is inspired by
the $\nearsum$ algorithm~\cite{rump:accsum-1:siam:2008,
  rump:accsum-2:siam:2009} that was originally developed to guarantee
the correctly rounded sum $\sum_i v_i$ under round-to-nearest ($\rne$),
executing the original $\nearsum$ algorithm directly breaks under $\RO$ for two
reasons. First, classical bit slicing uses power-of-two masks whose
significands are \emph{even} (ending in~$0$), so adding any tiny
non-zero element forces $\RO$ to flip the mask's last bit to~$1$,
injecting a large spurious error that corrupts the low-order
remainder. Second, combining the obtained partial sums into a
faithfully rounded candidate requires $\rne$'s half-$\ulp$ error
bound, whereas native $\RO$ addition can err by a full $\ulp$ and push
the candidate past the true sum's adjacent FP neighbors.  $\odddot$
overcomes both obstacles while keeping all $O(n)$ vector passes in
native $\RO$ arithmetic by slicing with \emph{odd masks} (already
ending in~$1$) and using just three synthesized $\rne$ additions after
the loop.

\textbf{Error-free pairwise multiplication}. To eliminate roundoff
errors during the pairwise multiplication, \odddot deploys \tp, a
multiplicative EFT. Given two $n$-element vectors $x$ and $y$, \odddot
applies \tp pairwise to each $x_i$ and $y_i$ to produce a vector of
pairs $[(v_1, v_2), (v_3, v_4), \dots]$. As long as $x_i \times y_i$
does not overflow and the smallest non-zero significand bit fits
within the FP format's exponent range (\ie, $x_{i} \times y_{i} \in
\alpha\Z$), \tp is exact: $v_{2i-1} + v_{2i} = x_i \times y_i$. This
vector can be flattened to an expanded vector $v$ of size $2n$ where
the exact sum of the elements in $v$ is identical to the real-valued
dot product, \ie, $\sum_{i=1}^{2n} v_i = x \cdot y$.
Figure~\ref{fig:approach-overview}(a) illustrates the resulting
6-element vector $v^{(0)}$ generated by applying \tp pairwise to the
vectors in Figure~\ref{fig:dot-prod-ex}(a).

\textbf{Lossless high-to-low bit extraction using vector partitioning}. To
produce the correctly rounded sum $\sum_i v^{(0)}_i$, \odddot invokes
\oddsum, which performs in-place accumulation by computing exact
partial sums using additive EFT primitives. The \oddsum pipeline is
inspired by the foundational \nearsum
algorithm~\cite{rump:accsum-2:siam:2009}, which guarantees a correctly
rounded vector sum under \rne by utilizing EFTs. \oddsum adapts the
core mechanism of \nearsum to the \ro domain and additionally
leverages the \ro properties to efficiently resolve the correct \ro
result from a faithful result of $\sum_i v^{(0)}_i$ and the sign of its
error.

Similar to \nearsum, \oddsum partitions the input vector $v^{(0)}$
into a sequence of precision-bounded vectors $q^{(m)}$ and a final
residual vector $v'$, \ie, $v^{(0)} = q^{(1)} + q^{(2)} + \dots +
q^{(\eta)} + v'$. This decomposition is executed with EFTs, ensuring
that the sum of the partitioned vectors remains identical to the exact
dot product, $x \cdot y = \sum_{i}v^{(0)}_{i} 
= \sum_{m = 1}^{\eta} \sum_i q^{(m)}_i +\sum_i v'_i$. 
Furthermore, the elements within each sliced vector $q^{(m)}$
are structurally aligned such that the sum of the elements, $\sum_i
q^{(m)}_i$, is guaranteed to be evaluated exactly using FP arithmetic
without incurring roundoff errors.

The slices are extracted incrementally from the high-order bits of
$v^{(0)}$ to its low-order bits. In each iteration $m$, the high-order
bits of the active residual vector $v^{(m-1)}$ (or the input vector
$v^{(0)}$ for iteration 1) are extracted into $q^{(m)}$, while the
remaining low-order bits are propagated into the next residual vector
$v^{(m)}$, \ie, $v^{(m-1)} = q^{(m)} + v^{(m)}$. This process iterates
$\eta$ times and generates $\eta$ vectors $q^{(1)}, q^{(2)}, \dots,
q^{(\eta)}$ and the residual $v' =
v^{(\eta)}$. Figure~\ref{fig:approach-overview}(b) illustrates how
\oddsum decomposes the higher-order bits of $v^{(0)}$ into the aligned
vectors $q^{(1)}$, $q^{(2)}$, $q^{(3)}$ (highlighted in red boxes),
and the low-order bits into the residual vector $v'$. While the figure
shows the values in a fixed-point format for exposition, all values
are stored and computed strictly via FP operations.

The aligned elements within each sliced vector $q^{(m)}$ have a
smaller precision footprint compared to the working precision of the
chosen format $\F$. This constraint guarantees that the sum of each
sliced vector, $\tau^{(m)} = \sum_i q^{(m)}_i$, can be evaluated
exactly using FP arithmetic, maintaining the exactness invariant, 
$x \cdot y = \sum_i v^{(0)}_i = \tau^{(1)} + \tau^{(2)} + \tau^{(3)} + \sum_i
v'_i$. \oddsum then aggregates these partial sums, $\tau^{(1)},
\tau^{(2)}, \dots, \tau^{(\eta)}$, and the final residual vector $v'$
in a mathematically prescribed sequence. This aggregation step
ensures the final output is the correctly rounded
result for $x \cdot y$.

\textbf{Exact summation
  condition}. Figure~\ref{fig:approach-overview}(c) illustrates the
condition under which \oddsum{} sums $n$ FP values without rounding
error under \ro: all addends have their least significant non-zero
bits aligned to a common binary weight, and each significand spans at
most $L = p - \lceil \log_2(n + 2) \rceil$ effective bits. Reserving
$\lceil \log_2(n + 2) \rceil$ bits of headroom for carries makes this
FP summation mathematically equivalent to adding $n$ aligned $L$-bit
\textit{fixed-point values} inside a $p$-bit accumulator, ensuring
that no intermediate sum ever overflows $p$ bits of precision. In our
$8$-bit precision example ($p = 8$), restricting $n = 6$ aligned
addends of $v^{(0)}$ to $L = 8 - \lceil \log_2(8) \rceil = 5$ bits
guarantees that their sum is completely error-free.

\begin{figure}[t!]
  \includegraphics[width=0.95\linewidth]{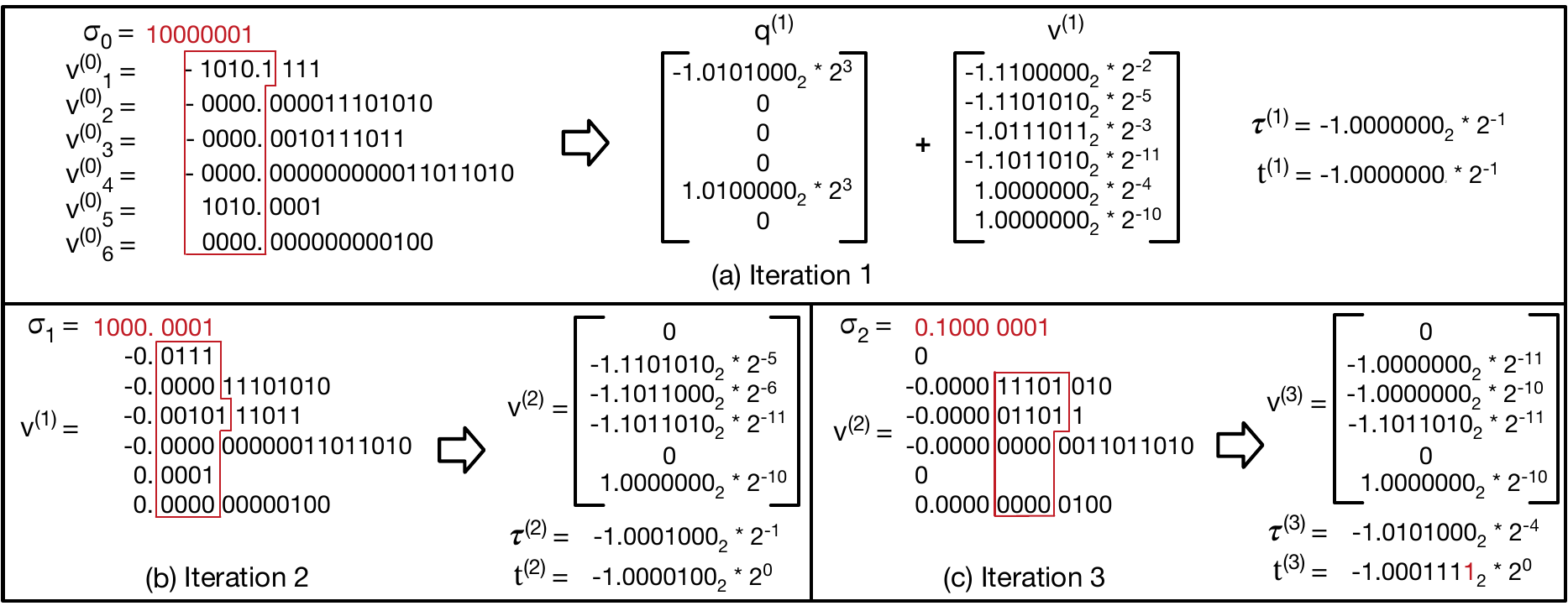}
  \caption{ An illustration of our iterative process that 
    1. slices $v^{(m-1)}$ into two vectors containing the
    high-order bits ($q^{(m)}$) and low-order bits ($v^{(m)}$), 
    2. computes the partial sum $\tau^{(m)}$, and 
    3. accumulates it in $t^{(m)}$. Each
    figure presents the sliced bits and the output at the end of (a)
    iteration 1, (b) iteration 2, and (c) iteration 3.}
  \label{fig:approach-loop}
\end{figure}

\textbf{Splitting an FP Value with \esro}. To slice aligned high-order
bits from each FP value, we use a scalar splitting
EFT~\cite{rump:accsum-1:siam:2008} that decomposes an input $x \in \F$
into two non-overlapping parts satisfying $x = x^{(1)} + x^{(2)}$. By
adding and subtracting a large mask $\sigma \in \F$, the split shifts
out the low-order bits of $x$ to isolate its leading bits in
$x^{(1)}$, then subtracts $x^{(1)}$ from $x$ to recover the exact
low-order residue $x^{(2)}$.
For this split to remain error-free under \ro, the mask $\sigma$ must
have an \emph{odd} significand so that small inputs below $\sigma$'s
bit window round back to $\sigma$ untouched. Following Park
\etal~\cite{park:odd-fts:2026}, \esro{} sets $\sigma = \fsucc(2^k)$,
the FP successor of a power of two (whose LSB 
is~$1$). Figure~\ref{fig:approach-loop}(a) illustrates this for $k =
7$ in $8$-bit precision, yielding the odd mask $\sigma_0 =
10000001_2$, which guarantees an exact split whenever $|x| < \sigma_{0}$.

Geometrically, \esro{} extracts the significand bits of $x$ that
overlap with $\sigma$ (plus at most one bit just below the overlap
boundary when $\sigma + x$ crosses into the next smaller binade). In
Figure~\ref{fig:approach-loop}(a), the four lowest bits of $\sigma_0$
align with the four leading bits of $v^{(0)}_1$ and $v^{(0)}_5$ (red
boxes): \esro{} extracts those four bits plus one boundary bit from
$v^{(0)}_1$, and the exact four overlapping bits from $v^{(0)}_5$. All
remaining elements lie entirely below $\sigma_0$'s bit window and pass
through unchanged ($x^{(1)} = 0$ and $x^{(2)} = x$).

\textbf{Vector alignment and exact slicing}. Building on \esro, we
develop \evro{}, which applies \esro{} element-wise across the input
vector to decompose $v^{(0)} = q^{(1)} + v^{(1)}$. \evro{} satisfies
both requirements of our exact summation condition through its choice
of mask: (i) applying a \textit{single shared} mask $\sigma_0$ across
the entire vector aligns the least significant non-zero bits of all
extracted elements in $q^{(1)}$ to the same binary weight, and (ii)
calibrating $\sigma_0$'s exponent relative to the largest-magnitude
element in $v^{(0)}$ restricts every extracted significand in
$q^{(1)}$ to at most $L$ effective bits.
Figure~\ref{fig:approach-loop}(a) illustrates this for our running
example, where $\sigma_0$ is calibrated to extract at most $L = 5$
aligned bits from $v^{(0)}$. Because \esro{} can capture one bit past
the overlap boundary, $\sigma_0$ is chosen to overlap the four most
significant bits of the largest element $v^{(0)}_1$, guaranteeing that
every element of $q^{(1)}$ spans at most $L = 5$ aligned bits. By the
exact summation condition, \evro{} can therefore accumulate
$\tau^{(1)} = \sum_i q^{(1)}_i$ with zero rounding error.

\textbf{Iterative splitting and the exactness invariant}. In each
iteration $m$, we shift the mask down to the next bit window and
invoke \evro{} to split $v^{(m-1)} = q^{(m)} + v^{(m)}$, compute the
exact slice sum $\tau^{(m)} = \sum_i q^{(m)}_i$, and update the
running accumulator $t^{(m)} = t^{(m-1)} \oplus \tau^{(m)}$. Whenever
leading bits cancel (as in Iteration~1), $t^{(m-1)}$ remains narrow
enough to absorb the next slice sum $\tau^{(m)}$ without overflowing
$p$ bits. As long as $t^{(m)}$ incurs no roundoff error, every step is
lossless and preserves the exact loop invariant $x \cdot y = t^{(m)} +
\sum_i v^{(m)}_i$, as illustrated at the end of Iterations~1 and~2 in
Figures~\ref{fig:approach-loop}(a) and~\ref{fig:approach-loop}(b).

The loop halts as soon as the residual vector vanishes or $t^{(m-1)} +
\tau^{(m)}$ spans more than $p$ bits, which means that enough
post-cancellation significant bits have been accumulated. In
Figure~\ref{fig:approach-loop}(c) (Iteration~3), the exact sum
$t^{(2)} + \tau^{(3)}$ requires $9$ bits of precision and can no
longer fit in a single $8$-bit FP value $t^{(3)}$. Upon termination,
we apply \fts{} to $t^{(m-1)}$ and $\tau^{(m)}$ to capture their exact
sum as a two-term expansion $\tau_1 + \tau_2 = t^{(m-1)} +
\tau^{(m)}$, preserving the exact decomposition $x \cdot y = \sum_i
v^{(0)}_i = \tau_1 + \tau_2 + \sum_i v'_i$ with $v' = v^{(m)}$.

\textbf{Faithfully rounded result of \bm{$x \cdot y$}}. Next,
\transformkro folds $\tau_1$, $\tau_2$, and the residual sum
$\fl(\sum_i v'_i) = \ro(\ro(\ro(v'_1 + v'_2) + v'_3) + \dots)$ into a 
\emph{faithfully rounded} candidate $s'$ of
$x \cdot y$ and an exact scalar offset $\rho = \tau_1 + \tau_2 - s'$
such that $x \cdot y = s' + (\rho + \sum_i v'_i)$.  Because native
\ro{} addition can err by up to a full ulp and push $s'$ across an FP
boundary, we perform these final $O(1)$ scalar additions using \rne's
tighter half-ulp bound, synthesized entirely from \ro{} operations. In
our running example, this produces $s' = -1.0001111_2 \times 2^0$.

\textbf{The correctly rounded result under \ro}. Because $s'$ is faithfully
rounded, the true dot product is strictly bracketed by its two adjacent FP
neighbors: $\fpred(s') < x \cdot y < \fsucc(s')$. When $s'$ has an \emph{odd}
significand---as in our running example ($s' = -1.0001111_2 \times 2^0$)---both
neighbors $\fpred(s')$ and $\fsucc(s')$ are \emph{even}. By definition of \ro,
every real value in the open interval $(\fpred(s'), \fsucc(s'))$ (the blue
region in Figure~\ref{fig:approach-faithful}(a)) rounds to the unique odd value
$s'$, allowing us to return $s'$ \emph{immediately} as the correctly rounded
result without inspecting the remainder.

Conversely, when $s'$ is \emph{even} (Figure~\ref{fig:approach-faithful}(b)),
both $\fpred(s')$ and $\fsucc(s')$ are odd, so the correctly rounded result
depends solely on the \textit{sign} of the exact error
$\rho + \sum_i v'_i = x \cdot y - s'$: it is $\fpred(s')$ if the error is
negative ($x \cdot y < s'$, blue interval), $\fsucc(s')$ if positive
($x \cdot y > s'$, red interval), and $s'$ if zero. In nearly all cases, we
resolve this sign in $O(1)$ time by checking whether the approximate residual
sum exceeds its worst-case roundoff bound; otherwise, we fall back to our
iterative splitting routine with a relaxed stopping threshold that extracts
just enough bits to certify the \textit{sign} of $\rho + \sum_i v'_i$.

\section{\odddot: Correctly Rounded Dot Product in \ro Rounding Mode}

\begin{algorithm}[!t]
  \small
  \DontPrintSemicolon
  \caption{\small Given two $n$-element vectors $x$ and $y$, \odddot
    outputs the correct \ro result of the dot product, $s'' = \ro(x
    \cdot y)$. \oddsum computes the correct \ro result of the vector
    sum, $s'' = \ro(\sum_i v_i)$. \transformkro, presented in
    Algorithm~\ref{alg:transformk-ro-new}, returns the faithfully
    rounded sum of $\sum_i v_i$ and \accsignro, presented in
    Algorithm~\ref{alg:accsignro-new}, computes the sign of $\rho + \sum_i
    v'_i$.}
  \label{alg:odddotsum}
  \par
  \everypar{}
  \makebox[\linewidth][l]{%
    
    \begin{minipage}[t]{0.47\linewidth}
      \label{alg:odddot}
      \SetKwProg{generate}{Function \emph{\odddot($x, y$)}}{}{end}
      \setcounter{AlgoLine}{0}
      \everypar{\nl}
      \generate{}{
        $v = 0^{2n}$\;
        \For{$i \gets 1$ \KwTo $n$}{
          $v_{2i-1}, v_{2i} = \tp(x_{i}, y_{i})$
        }
        $s'' = \oddsum(v)$\;
        return $s''$
      }
    \end{minipage}%
    \hspace{0.04\linewidth}%
    \begin{minipage}[t]{0.47\linewidth}
      \label{alg:oddsum}
      \SetKwProg{generate}{Function \emph{\oddsum($v$)}}{}{end}
      \setcounter{AlgoLine}{0}
      \everypar{\nl}
      \generate{}{
        $s', \rho, v', \tau_3, \sigma, M = \transformkro(v)$\;
        $s'' = s'$\;
        \If{$s'$ has an even significand}{
          $\delta' = \accsignro(v', \rho, \tau_3, \sigma, M)$\;
          \lIf{$\delta' < 0$}{$s'' = \fpred(s')$}
          \lElseIf{$\delta' > 0$}{$s'' = \fsucc(s')$}
        }
        return $s''$
      }
    \end{minipage}%
  }
\end{algorithm}

\begin{wrapfigure}{R}{0.45\textwidth}
  \small
  \begin{algorithm}[H]
    \DontPrintSemicolon
    \caption{\small \transformkro outputs $s'$, which is a faithfully rounded 
      result for $\sum_i v_i$, the residual $\rho$, and the
      residual vector $v'$ such that $\sum_i v_i = s' + \rho + \sum_i v'_i$.
      \transformro, presented in Algorithm~\ref{alg:transform-ro-new},
      computes the intermediate sum $\tau_1 + \tau_2$ of $\sum_i v_i$ and
      the residual vector $v'$. $\fl(\sum_iv'_i)$ denotes the FP sum
      over $v'$ under $\ro$. \rorneadd simulates \rne addition with
      \ro operations. }
    \label{alg:transformk-ro-new}
    
    \SetKwProg{generate}{Function \emph{\transformkro($v$)}}{}{end}
    \setcounter{AlgoLine}{0}
    \everypar{\nl}
    \generate{}{
      $\tau_{1}, \tau_{2}, v', \sigma, M = \transformro(v, 0)$\;
      $\tau_{3} = \fl(\sum_{i}v'_{i})$\;
      $\tau_{2}' = \rorneadd(\tau_{2}, \tau_{3})$\;
      $s' =  \rorneadd(\tau_{1}, \tau_{2}')$\;
      $\rho = \ro(\tau_{2} - \ro(s' - \tau_{1}))$\;
      return $s', \rho, v', \tau_{3}, \sigma, M$
    }
  \end{algorithm}
\end{wrapfigure}

Our goal is to efficiently compute the correctly rounded \ro dot
product $\ro(x \cdot y)$ of two $n$-element vectors using a uniform
$p$-bit FP format $\F$ for all inputs, outputs, and intermediate
values. Because \ro avoids double-rounding errors, a single subsequent
rounding of $\ro(x \cdot y)$ yields the correctly rounded dot product
under \emph{any} standard mode (\rd, \ru, \rz, \rne, or \ro) for any
target precision up to $p-2$ bits.

\textbf{Assumptions}. We assume only five $p$-bit primitives:
correctly rounded \ro addition, multiplication, and \fma, along with
$\fsucc(x)$ and $\fpred(x)$.  All other required operations (\eg,
\rne addition) are synthesized entirely from these five primitives. We
also assume that the precision and dynamic range of $\F$ are large
enough that intermediate values do not overflow and \tp remains
error-free (\ie, no underflow); Theorem~\ref{theorem:odddot}
formalizes the exact bounds on $\F$.

\textbf{Main insight and algorithm
  overview}. Algorithm~\ref{alg:odddotsum} (\odddot and \oddsum)
computes $\ro(x \cdot y)$ by combining two key
insights. (1)~\emph{Error-free reduction to summation (\odddot, lines
2-5)}. Applying the error-free transformation \tp to each pairwise
product splits $x_i \times y_i = v_{2i-1} + v_{2i}$ exactly, reducing
the $n$-element dot product to the exact $2n$-element vector sum $x
\cdot y = \sum_{i=1}^{2n} v_i$ (lines 2-5), which is then passed to
\oddsum (line 6).
(2)~\emph{Correct \ro rounding via faithful rounding and residual sign
(\oddsum, lines 2-9)}. \oddsum first invokes \transformkro to distill
$v$ into a faithfully rounded sum $s'$, a scalar residual $\rho$, and
a residual vector $v'$ satisfying $\sum_i v_i = s' + (\rho + \sum_i
v'_i)$ (\oddsum, line 2).  If $s'$ has an odd significand, faithfulness alone
guarantees $s' = \ro(x \cdot y)$
(Figure~\ref{fig:approach-faithful}(a)), so \oddsum returns $s'$
immediately (\oddsum, line 9). If $s'$ is even, the correct \ro result depends
solely on the sign of the exact error $\delta = \sum_i v_i - s' = \rho
+ \sum_i v'_i$ (Figure~\ref{fig:approach-faithful}(b)): \oddsum
computes this sign via \accsignro (\oddsum,  line 5) and returns $\fpred(s')$
if $\delta < 0$, $s'$ if $\delta = 0$, or $\fsucc(s')$ if $\delta > 0$
(\oddsum, lines 3, 6-9).

\subsection{Faithfully Rounded Sum Using Bit Extraction and Exact Intermediate Sum}
\label{sec:methodology:faithful}

\transformkro (Algorithm~\ref{alg:transformk-ro-new}) computes a
faithfully rounded sum $s'$ of an input vector $v$ in two stages. First,
it calls \transformro (line 2), which repeatedly splits
$v_i = q_i + v'_i$ and accumulates $\sum_i q_i$ exactly in FP arithmetic
(as previewed in Section~\ref{sec:overview}) to compress $\sum_i v_i$
into a two-term intermediate sum $\tau_1 + \tau_2$ and a residual vector
$v'$. Second, \transformkro reduces $\tau_1$, $\tau_2$, and $v'$ in a
specific order (lines 3-6) to produce the faithfully rounded result
$s'$ and scalar residual $\rho$ satisfying $\sum_i v_i = s' + \rho +
\sum_i v'_i$. Note that \transformro takes an initial offset $\rho$ and
returns the final splitting mask $\sigma_{m-1}$: \transformkro passes
$\rho = 0$, whereas \accsignro later reuses \transformro with a non-zero
$\rho$ (Section~\ref{sec:methodology:sign}). We first describe
\transformro before examining the final reduction in \transformkro.

\begin{wrapfigure}{R}{0.50\textwidth}
  \small
  \begin{algorithm}[H]
    \DontPrintSemicolon
    \caption{\small \transformro produces $\tau_1 + \tau_2$, an
      approximation of $\rho + \sum_i v^{(0)}_i$, and the residual
      $v^{(m)}$ such that $\rho + \sum_i v^{(0)}_i = \tau_{1} +
      \tau_{2} + \sum_i v^{(m)}_i$. The default value of $\phi$ is
      $2^{2M+2}u$.  \evro (Algorithm~\ref{alg:esvro}) slices
      $v^{(m-1)}$ using the mask $\sigma_{m-1}$ and produces the
      partial sum $\tau^{(m)}$ and the residual vector $v^{(m)}$.}
    \label{alg:transform-ro-new}
    
    \SetKwProg{generate}{Function \emph{\transformro($v^{(0)}$, $\rho$)}}{}{end}
    \everypar{\nl}
    \generate{}{
      $\mu = \max_{i}(|v^{(0)}_{i}|)$ \;
      $M = \lceil \text{log}_{2}(n+2) \rceil$ \;
      \If {$\mu = 0$} {
        return $\rho, 0, v^{(0)}, \fsucc(2\alpha), M$
      }
      $\sigma' = 2^{M + \lceil \text{log}_{2}(\mu) \rceil}$ \;
      $\sigma_{0} = \ro(\sigma' + \ro(2u \times \sigma'))$ \;
      $t^{(0)} = \rho$, $m = 0$\;
      \While{$\mathit{TRUE}$}{
        $m = m+1$\;
        $[\tau^{(m)}, v^{(m)}] = \evro(\sigma_{m-1}, v^{(m-1)})$ \;
        $t^{(m)} = \ro(t^{(m-1)} + \tau^{(m)})$\;
        \If{$\sigma_{m-1} < u^{-1}\alpha$ or $|t^{(m)}| \ge 
          \ro(\phi \times \sigma_{m-1})$}{
          break
        }
        $\sigma_{m} = \ro(2^{M+1}u \times \sigma_{m-1})$\;
      }
      $\tau_{1} = \rorneadd(t^{(m-1)}, \tau^{(m)})$\;
      $\tau_{2} = \ro(\tau^{(m)} - \ro(\tau_{1} - t^{(m-1)}))$\;
      return $\tau_{1}, \tau_{2}, v^{(m)}, \sigma_{m-1}, M$
    }  
  \end{algorithm}
\end{wrapfigure}

\transformro (Algorithm~\ref{alg:transform-ro-new}) begins by finding
the maximum magnitude $\mu = \max_i |v^{(0)}_i|$ (line 2). If $\mu = 0$,
all inputs are zero, and it immediately returns $\rho$, $0$, $v^{(0)}$,
$\fsucc(2\alpha)$ (the smallest mask that supports error-free
splitting under \ro), and $M = \lceil \log_2(n+2) \rceil$ (lines 3-6). 
Otherwise, \transformro constructs the initial mask
$\sigma_0$ from $\mu$ and $n$ (lines 7-8). It first reserves
$M = \lceil \log_2(n+2) \rceil$ carry bits (line 3) so that
$\sigma' = 2^{M + \lceil \log_2(\mu) \rceil}$ bounds the maximum possible
sum $\sum_i |v^{(0)}_i| \le n\mu$ (line 7), and then sets the least
significant bit to $1$ via $\sigma_0 = \ro(\sigma' + \ro(2u \times
\sigma'))$ to ensure error-free splitting under
\ro~\cite{park:odd-fts:2026} (line 8). For example, in
Figure~\ref{fig:approach-loop}(a) ($p = 8$, $n = 6$), $M = \lceil
\log_2(6+2) \rceil = 3$ and $\sigma' = 2^{3+\lceil \log_2(\mu) \rceil} =
2^7$, giving $\sigma_0 = \ro(2^7 + \ro(2 \times 2^{-8} \times 2^7)) =
\ro(2^7 + 1) = 10000001_2$.

After initializing $t^{(0)} = \rho$ (line 9), each iteration $m \ge 1$
(line 11) invokes \evro with mask $\sigma_{m-1}$ to split each element
$v^{(m-1)}_i = q^{(m)}_i + v^{(m)}_i$ and accumulate the exact slice sum
$\tau^{(m)} = \sum_i q^{(m)}_i$ (line 12). This step preserves
$\sum_i v^{(m-1)}_i = \tau^{(m)} + \sum_i v^{(m)}_i$ while bounding every
residual element by $\max_i |v^{(m)}_i| < \ulp(\sigma_{m-1})$. The slice
sum $\tau^{(m)}$ is then added to the running total
$t^{(m)} = \ro(t^{(m-1)} + \tau^{(m)})$ (line 13). If the stopping
condition does not hold (lines 14-16), \transformro scales the mask by
$2^{M+1}u = 2^{-(p-M-1)}$ to obtain $\sigma_m = \ro(2^{M+1}u \times
\sigma_{m-1})$ (line 17), shifting the extraction window down by
$-\log_2(2^{M+1}u) = p - M - 1$ bits. In Figure~\ref{fig:approach-loop}(a),
this stride is $p - M - 1 = 8 - 3 - 1 = 4$ bits, shifting $\sigma_0$ by
$2^{3+1}2^{-8} = 2^{-4}$ to produce $\sigma_1 = 2^{-4}\sigma_0 =
1000.0001_2$ (Figure~\ref{fig:approach-loop}(b)).

\textbf{Loop termination condition}. The loop terminates when either of
two conditions holds (line 14). First, if $\sigma_{m-1} < u^{-1}\alpha$
(\ie, twice the smallest positive normal value), the mask is small
enough that \evro extracts all remaining bits of $v^{(m-1)}$
(Lemma~\ref{lemma:transformro-inv-7-sup} in the supplemental materials), 
leaving $v^{(m)} = 0$ and 
$t^{(m-1)} + \tau^{(m)} = \rho + \sum_i v^{(0)}_i$. Second, if
$|t^{(m)}| \ge \ro(\phi \times \sigma_{m-1})$ (where $\phi = 2^{2M+2}u$
by default), the updated accumulator $t^{(m)}$ may exceed $p$-bit
precision and cease to be exact; conversely, whenever neither condition
holds, $t^{(m)} = t^{(m-1)} + \tau^{(m)}$ is guaranteed to be exact
(Lemma~\ref{lemma:transformro-inv-4}). In
Figure~\ref{fig:approach-loop}(b) ($p = 8, M = 3, u = 2^{-8}$, so
$\phi = 2^{2(3)+2}2^{-8} = 1$), $|t^{(2)}| < \sigma_1$ and the loop
continues; in iteration $3$ (Figure~\ref{fig:approach-loop}(c)), where
$t^{(2)} + \tau^{(3)}$ requires $9$ bits and $t^{(3)}$ is no longer
exact, $|t^{(3)}| \ge \sigma_2$ triggers termination.

Once the loop exits, \transformro applies \fts to the last exact
accumulator $t^{(m-1)}$ and slice sum $\tau^{(m)}$ (lines 19-20) to
obtain the exact two-term expansion $\tau_1 + \tau_2 = t^{(m-1)} +
\tau^{(m)}$ (Lemma~\ref{lemma:transformro-inv-6}). Because the
subsequent reduction in \transformkro requires the rounding error of
$\tau_1$ to be bounded by $\frac{1}{2}\ulp(\tau_1)$, line 19 computes
$\tau_1$ under \rne using \rorneadd, which simulates \rne addition
purely from \ro operations (detailed in Section~\ref{sec:supp-rorneadd} 
in the supplemental materials). 
\transformro then returns $\tau_1$,
$\tau_2$, $v^{(m)}$, $\sigma_{m-1}$, and $M$ (line 21), guaranteeing
$\tau_1 + \tau_2 + \sum_i v^{(m)}_i = \rho + \sum_i v^{(0)}_i$
(Theorem~\ref{theorem:transformro}).

\textbf{Faithfully rounded sum}. Once \transformro returns,
\transformkro computes the faithfully rounded sum $s'$ of $v$ by first
summing the residual vector $v'$ using native addition under \ro
to obtain $\tau_3 = \fl(\sum_i v'_i)$ (line 3), and then adding $\tau_1$, $\tau_2$, and $\tau_3$ under simulated \rne (\rorneadd) to obtain 
$s'$ (lines 4-5).
Because \transformro's termination threshold guarantees that $v'$ is
much smaller in magnitude than $\tau_1$, the roundoff error in $\tau_3$
does not affect the faithful rounding of $s'$
(Lemma~\ref{lemma:transformkro-def-2} in the supplemental materials, 
Theorem~\ref{theorem:faith-sum}).
Next, \transformkro computes the exact difference between $\tau_1 +
\tau_2$ and $s'$ as $\rho = \ro(\tau_2 - \ro(s' - \tau_1))$ (line 6),
so that $\rho + \sum_i v'_i = \sum_i v_i - s'$ captures the exact error
of $s'$. Finally, \transformkro returns $s'$, $\rho$, $v'$, $\tau_{3}$,  
$\sigma$, and $M$ satisfying $s' + \rho + \sum_i v'_i = \sum_i v_i$ (line 7,
Theorem~\ref{theorem:faith-error-exact}).

\begin{algorithm}[!t]
  \small
  \DontPrintSemicolon
  \caption{\small \evro splits each element of the input $v$ into $q_i
    + v'_i$ and outputs $\tau = \sum_i q_i$ along with the remaining
    $v'$. The outputs guarantee $\sum_i v_i = \tau + \sum_i v'_i$. \esro
    splits an FP value $x$ into $x^{(1)} + x^{(2)}$ using the provided
    mask $\sigma$ such that $x = x^{(1)} + x^{(2)}$.}
  \label{alg:esvro}
  \par
  \everypar{}
  \makebox[\linewidth][l]{%
    \begin{minipage}[t]{0.47\linewidth}
      \label{alg:evro}
      \SetKwProg{generate}{Function \emph{\evro($\sigma$, $v$)}}{}{end}
      \setcounter{AlgoLine}{0}
      \everypar{\nl}
      \generate{}{
        $\tau^{(0)} = 0$ \;
        \For{$i \gets 1$ \KwTo $n$}{
          $q_{i}, v'_{i} = \esro(\sigma, v_{i}) $\;
          $\tau^{(i)} = \ro(\tau^{(i-1)} + q_{i})$
        }
        return $\tau^{(n)}, v'$ 
      }
    \end{minipage}%
    \hspace{0.04\linewidth}%
    \begin{minipage}[t]{0.47\linewidth}
      \label{alg:esro}
      \SetKwProg{generate}{Function \emph{\esro($\sigma$, $x$)}}{}{end}
      \setcounter{AlgoLine}{0}
      \everypar{\nl}
      \generate{}{
        $\sigma' = \ro(\sigma + x)$\;
        $x^{(1)} = \ro(\sigma' - \sigma)$\;
        $x^{(2)} = \ro(x - x^{(1)})$\;
        return $x^{(1)}, x^{(2)}$
      }
    \end{minipage}%
  }
\end{algorithm}

\textbf{Extracting and computing intermediate sums with \evro}.
At each iteration, \transformro invokes \evro
(Algorithm~\ref{alg:esvro}) to split $v^{(m-1)} = q^{(m)} + v^{(m)}$ and
accumulate the exact slice sum $\tau^{(m)} = \sum_i q^{(m)}_i$.
Figure~\ref{fig:approach-loop}(a) illustrates this step for $m = 1$,
where the mask $\sigma_0$ extracts the high-order significand bits (red
boxes) of $v^{(0)}$ into $q^{(1)}$, leaves the lower bits in $v^{(1)}$,
and sums $q^{(1)}$ into $\tau^{(1)}$.

Specifically, for each element $v_i$, \evro calls \esro by 
Park \etal~\cite{park:odd-fts:2026} (line 4), which implements 
\fts using an odd mask.  \esro adds and subtracts $\sigma$
under \ro to extract the significand bits $x^{(1)}$ that overlap with
$\sigma$ (lines 2-3), and then computes the exact remainder $x^{(2)} =
\ro(x - x^{(1)})$ (line 4).  The pair $(x^{(1)}, x^{(2)})$ satisfies
$x = x^{(1)} + x^{(2)}$ (Lemma~\ref{lemma:esro-1} in the supplemental materials) 
and is returned to \evro as $(q_i, v'_i)$.  
\evro accumulates each $q_i$ into
$\tau^{(i)}$ (line 5); because the mask $\sigma$ constructed by
\transformro prevents both carry overflow and low-order rounding, the
final sum $\tau^{(n)} = \sum_i q_i$ is exact, and \evro returns
$\tau^{(n)}$ and $v'$ satisfying $\sum_i v_i = \tau^{(n)} + \sum_i
v'_i$ (line 7).

\subsection{Computing the Sign of the Error Term}
\label{sec:methodology:sign}

When the faithfully rounded sum $s'$ has an even significand, \oddsum
invokes \accsignro (Algorithm~\ref{alg:accsignro-new}) to determine the
exact sign of the error term $\delta = \rho + \sum_i v'_i$. \accsignro
follows a two-tier strategy: it first calls \infersign (line 2), a fast
$O(1)$ filter that resolves the sign directly from values already
computed during \transformkro. If \infersign certifies that $\delta$ is
strictly positive or negative ($\delta' \neq 0$), \accsignro returns
that sign immediately (line 3); otherwise ($\delta' = 0$), \accsignro
falls back to an exact distillation pass that is guaranteed to resolve
the sign for all inputs (lines 4-7).

\begin{algorithm}[!t]
  \small
  \DontPrintSemicolon
  \caption{\small \accsignro determines the sign of $\rho + \sum_i v'_i$.
    \infersign uses the previously computed components $\rho$, $\tau_3$, 
    $\sigma$, and $M$ to quickly determine the sign of $\rho + \sum_i v'_i$ in
    common cases.}
  \label{alg:accsignro-new}
  
  \makebox[\linewidth][l] {%
    \begin{minipage}[t]{0.47\linewidth}
      \SetKwProg{generate}{Function \emph{\accsignro($v'$, $\rho$, $\tau_{3}$, $\sigma$, $M$)}}{}{end}
      \setcounter{AlgoLine}{0}
      \everypar{\nl}
      \generate{}{
        $\delta' = \infersign(\rho, \tau_{3}, \sigma, M)$\;
        \lIf {$\delta' \neq 0$}{return $\delta'$}
        // set $\phi = 2^{M+2}u$ in \transformro \;
        $\tau'_{1}, \tau_{2}', v'', \sigma', M' = \transformro(v', \rho)$\;
        $\tau = \ro(\tau'_{1} + \tau'_{2})$\;
        return $\sign(\tau)$
      }
      
    \end{minipage}%
    \hspace{0.04\linewidth}%
    
    \begin{minipage}[t]{0.47\linewidth}
      \SetKwProg{generate}{Function \emph{\infersign($\rho, \tau_{3}, 
      \sigma, M$)}}{}{end}
      \setcounter{AlgoLine}{0}
      \everypar{\nl}
      \generate{}{
        $\delta' = \ro(\rho + \tau_3)$\;
        $D = \ro(2^{2M+1} u^2 \ufp(\sigma))$\;
        \lIf {$|\delta'| > D$} {return $\sign(\delta')$}
        return $0$
      }
    \end{minipage}%
  }
\end{algorithm}

\textbf{Accurately measuring the sign of the error term (lines 4-7)}.
When the fast filter is inconclusive, \accsignro invokes \transformro
on the residual $\rho + \sum_i v'_i$ (line 5). Because only the
\emph{sign} of $\delta$ is needed rather than a full $p$-bit faithful
sum, \accsignro relaxes \transformro's stopping threshold from $\phi =
2^{2M+2}u$ to $\phi = 2^{M+2}u$ (line 4). With this smaller threshold,
the extraction loop terminates as soon as $|t^{(m)}| \ge \ro(2^{M+2}u
\times \sigma_{m-1})$, when the leading extracted sum dominates the
remaining tail by roughly one bit. At that point, the sign of $\tau =
\ro(\tau'_1 + \tau'_2)$ is guaranteed to match the exact sign of $\delta
= \rho + \sum_i v'_i$ (Theorem~\ref{theorem:acc-sign}), which
\accsignro returns (lines 6-7).

\textbf{Fast sign inference}. In most cases, \infersign
resolves the sign of $\delta = \rho + \sum_i v'_i$ without running
\transformro by reusing three quantities already computed in
\transformkro: the carry bound $M$, 
the approximate residual sum $\tau_3 = \fl(\sum_i v'_i)$,
 and the final mask $\sigma = \sigma_{m-1}$
(passed directly from \transformkro).
Specifically, $\tau_3$ approximates $\sum_i v'_i$ with roundoff error
at most $|\sum_i v'_i - \tau_3| \le D = \ro(2^{2M+1}u^2\ufp(\sigma))$
(Lemma~\ref{lemma:delta3-bound-sup} in the supplemental materials), 
which traps the true residual inside
the interval $\delta \in [\rho + \tau_3 - D,\, \rho + \tau_3 + D]$.
Whenever $|\rho + \tau_3| > D$, this entire interval lies strictly on
one side of zero, so $\rho + \tau_3$ and $\delta$ must have the same
sign. \infersign evaluates the rounded approximation $\delta' =
\ro(\rho + \tau_3)$ (line 2) and the power-of-two bound $D =
\ro(2^{2M+1}u^2\ufp(\sigma))$ (line 3). Even accounting for roundoff
error in $\delta'$, the condition $|\delta'| > D$ guarantees
$\sign(\delta') = \sign(\delta)$ (Lemma~\ref{lemma:infersign}); thus,
\infersign returns $\sign(\delta')$ when $|\delta'| > D$ (line 4) and
$0$ otherwise (line 5).

\section{Correctness of \odddot}
\label{sec:correctness}

In this section, we illustrate our approach to verifying the
correctness of our algorithms. We show that \transformro can
accumulate the higher-order bits of its input addends while (i)
avoiding intermediate rounding errors and (ii) preserving the exact
residuals. Through relative bounds on \transformro's outputs, we
confirm that \transformkro and \accsignro respectively produce a
faithfully rounded vector sum and the sign of the associated error.
Combining the guarantees of \transformkro and \accsignro, we establish
that \oddsum produces the correctly rounded sum. Lastly, we integrate
the conditions of \oddsum and \tp to certify \odddot. We additionally
mechanized the correctness proofs for the core \odddot in the
Lean~4~\cite{moura:lean4:cade:2021} proof assistant to ensure the
written proofs are correct. The mathematical proofs and the mechanized
proof scripts are available in the supplemental materials.

\textbf{Correctness of \evro.}
As described in Section~\ref{sec:methodology:faithful},
\transformro iteratively splits its input vector and accumulates partial sums 
through \evro. \evro extracts the aligned, high-order bits of all the elements
by invoking \esro with a mask $\sigma$ (line 4 in Algorithm~\ref{alg:evro}) and 
accumulates them via \ro addition (line 5). Through Lemmas~\ref{lemma:evro-1} 
and~\ref{lemma:evro-2}, we establish the properties of \esro that 
ensure \evro produces an error-free vector splitting and an exact partial sum.

\begin{lemma}[$\evro$: Exact Split]
\label{lemma:evro-1}
Let $v$ be an $n$-length FP vector. Let $2^{k}$ be an integer power of two 
(i) greater than the smallest subnormal in $\F$ 
(\ie, $k \in \Z$ such that $2^k > \alpha$) 
and (ii) at least twice as large as the largest magnitude in $v$ 
(\ie, $\max_i|v_i| \le 2^{k-1}$). 
If $\sigma = \fsucc(2^k)$, then $q_i, v'_i = \esro(\sigma, v_i)$ 
satisfy  

\begin{itemize}
  \item[\textnormal{(L1.1)}] $v_i = q_i + v'_i$
  \item[\textnormal{(L1.2)}] $v'_i$ and $\sigma$ are non-overlapping (\ie, $|v'_i| < \ulp(\sigma)$)
\end{itemize}
\end{lemma}

\begin{lemma}[$\evro$: Exact Partial Sum]
\label{lemma:evro-2}
Let $v$ be an $n$-length FP vector. Let $2^{k}$ be an integer power of two 
(i) greater than the smallest subnormal in $\F$ (\ie, $k \in \Z$ such that 
$2^k > \alpha$) and (ii) $\max_i|v_i| \le 2^{k-M}$ for a positive integer $M$ such that $n < 2^M$. 
Let $q_i, v'_i = \esro(\sigma, v_i)$, $\tau^{(0)} = 0$, and 
$\tau^{(i)} = \ro(\tau^{(i-1)} + q_i)$. If $\sigma = \fsucc(2^k)$, 
then $\tau^{(i)}$ satisfies 

\begin{itemize}
  \item[\textnormal{(L2.1)}] 
  No non-zero bit in $\tau^{(i)}$ is below 
  $\frac{1}{2}\ulp(\sigma)$ (\ie, $\tau^{(i)} \in \frac{1}{2}\ulp(\sigma)\Z$)
  \item[\textnormal{(L2.2)}] $|\tau^{(i)}| \le i \times 2^{k-M} < 2^k$ 
  (\ie, $|\tau^{(i)}| \le i \times 2^{-M}\ufp(\sigma) < \ufp(\sigma)$) 
  \item[\textnormal{(L2.3)}] Every $\tau^{(i)}$ is exact (\ie, 
  $\tau^{(i)} = \ro(\tau^{(i-1)}+q_i) = \tau^{(i-1)}+q_i$)
\end{itemize}
\end{lemma}

The conditions on $\sigma$ ensure that it is a sufficiently large, odd  
FP number. Since all powers of two greater than the smallest subnormal 
in $\F$ have an even significand, their FP successors 
must have odd significands.  We prove Lemma~\ref{lemma:evro-1} by establishing 
that $\sigma$ is sufficient for every instance of \esro to perform the exact 
splitting $v_i = q_i + v'_i$. The remaining guarantees of the lemmas stem 
from auxiliary properties of \esro. L2.1 in Lemma~\ref{lemma:evro-2} 
ensures that every instance of the intermediate partial sum remains aligned 
to the mask. Given the exponent difference between $\max_i|v_i|$ and the mask 
(\ie, $M$ such that $\log_2(n) < M$), L2.2 ensures that the partial 
sum's magnitude remains smaller than the mask, even in the presence of carries.
Collectively, the properties guarantee that the real result of every 
accumulation step in \evro (\ie, $\tau^{(i-1)}+q_i$) is exactly representable 
in the working precision: $\tau^{(i-1)}+q_i$ is a representable number in $\F$. 
These properties jointly ensure every intermediate partial FP sum in \evro is 
exact (L2.3 in Lemma~\ref{lemma:evro-2}). We apply Lemmas~\ref{lemma:evro-1} 
and~\ref{lemma:evro-2} to derive the following theorem, which summarizes 
\evro's guarantees.

\begin{theorem}[$\evro$: EFT]
\label{theorem:ev-ro}
Let $v$ be an $n$-length FP vector. Let $2^{k}$ be an integer power of two 
(i) greater than the smallest subnormal in $\F$ (\ie, $k \in \Z$ such that 
$2^k > \alpha$) and (ii)  $\max_i|v_i| \le 2^{k-M}$ for a positive integer $M$ such that $n < 2^M$. 
Let $\tau, v' = \evro(\sigma, v)$. If $\sigma = \fsucc(2^k)$, 
then $\tau$ and $v'$ satisfy

\begin{enumerate}
  \item[\textnormal{(T1.1)}] $\sum_i v_i = \tau + \sum_i v'_i$
  \item[\textnormal{(T1.2)}] $\max_i |v'_i|$ and $\sigma$ are non-overlapping 
  (\ie, $\max_i |v'_i| < \ulp(\sigma)$)
\end{enumerate}
\end{theorem}

\textbf{Correctness of \transformro.}
At each iteration $m \ge 1$, \transformro extracts a partial 
sum $\tau^{(m)}$ through \evro using a mask 
$\sigma_{m-1}$ tailored to the running residual $v^{(m-1)}$ 
(line 12 in Algorithm~\ref{alg:transform-ro-new}). 
The expected behavior of \evro at every iteration is as follows.

\begin{lemma}
[$\transformro$: Iterative EFT]
\label{lemma:transformro-inv-3}
Let $v^{(0)}$ be an $n$-length FP vector and let 
$M = \lceil \log_{2}(n+2) \rceil$ for $n \ge 2$. 
Suppose $\transformro(v^{(0)}, \rho)$ enters its loop at iteration 
$m \ge 1$. If $M$, $\sigma_{0}$, and $\rho$ satisfy

\begin{itemize}
  \item $2^{M}$ is at most $\frac{1}{2}\sqrt{2^{p}}$ for working precision 
  $p$ (\ie, $2^{2M+2}u \le 1$)
  \item $\sigma_{0}$ is an FP successor of a power of two and has an exponent 
  at least $M$ greater than the next power of two for 
  $\mu = \max_i |v^{(0)}_i|$ 
  (\ie, $\sigma_{0} = \fsucc(2^{M+\lceil \log_2 \mu \rceil})$)
  \item No non-zero bit in $\rho$ is below 
  $\frac{1}{2}\ulp(\sigma_{0})$
  (\ie, $\rho \in \frac{1}{2}\ulp(\sigma_{0})\Z$)
\end{itemize}

Then, $\tau^{(m)}, v^{(m)}  = \evro(\sigma_{m-1}, v^{(m-1)})$ satisfy 

\begin{enumerate}
  \item[\textnormal{(L3.1)}] $\sum_i v^{(m-1)}_i = \tau^{(m)} + \sum_i v^{(m)}_i$
  \item[\textnormal{(L3.2)}] $\max_i |v^{(m)}_i|$ and $\sigma_{m-1}$ are 
  non-overlapping (\ie, $\max_i |v^{(m)}_i| < \ulp(\sigma_{m-1})$)
\end{enumerate}
\end{lemma}

\transformro aggregates the partial sums $\tau^{(m)}$  
into the accumulator $t^{(m-1)}$ 
(line 13 in Algorithm~\ref{alg:transform-ro-new}), where 
$t^{(0)}$ is assigned an initial offset value $\rho$ (line 9). 
Lemma~\ref{lemma:transformro-inv-3}'s condition on $\sigma_{0}$ requires  
the initial mask value (line 8) to adhere to the requirement in 
Theorem~\ref{theorem:ev-ro}. 
The condition on $\rho$ enforces that the initial accumulator value $t^{(0)}$ 
is aligned with respect to $\sigma_{0}$. 
The condition on $M$ subsequently 
ensures that every intermediate sum $t^{(m-1)} + \tau^{(m)}$ that does not 
trigger the break condition 
(line 14) is exactly representable in the working precision $p$,
even in the presence of carries. 
We confirm Lemma~\ref{lemma:transformro-inv-3} by 
proving that \textit{every} mask $\sigma_{m-1}$ (lines 8 and 17) adheres to 
Theorem~\ref{theorem:ev-ro}. Through Lemma~\ref{lemma:transformro-inv-3}, 
we derive \transformro's loop invariant.

\begin{lemma}
[$\transformro$: Exact Accumulator]
\label{lemma:transformro-inv-4}
Let $v^{(0)}$ be an $n$-length FP vector and let 
$M = \lceil \log_{2}(n+2) \rceil$ for $n \ge 2$. 
Suppose $\transformro(v^{(0)}, \rho)$ enters its loop at iteration 
$m \ge 2$. If $M$ and $\rho$ satisfy the conditions of 
Lemma~\ref{lemma:transformro-inv-3}, then the incoming accumulator value  
$t^{(m-1)}$ is exact: $t^{(m-1)} = \ro(t^{(m-2)} + \tau^{(m-1)}) 
= t^{(m-2)} + \tau^{(m-1)} = \rho + \sum_{i=1}^{m-1}\tau^{(i)}$.
\end{lemma}

\begin{lemma}
[$\transformro$: EFT Loop Invariant]
\label{lemma:transformro-inv-5}
Let $v^{(0)}$ be an $n$-length FP vector and let 
$M = \lceil \log_{2}(n+2) \rceil$ for $n \ge 2$. 
Suppose $\transformro(v^{(0)}, \rho)$ enters its loop at iteration 
$m \ge 1$. If $M$ and $\rho$ satisfy the conditions of 
Lemma~\ref{lemma:transformro-inv-3}, then  
$t^{(m-1)}$, $\tau^{(m)}$, and $v^{(m)}$ preserve $\rho$ and $v^{(0)}$:
$t^{(m-1)} + \tau^{(m)} + \sum_{i}v^{(m)}_{i} = \rho + \sum_{i}v^{(0)}_{i}$.
\end{lemma}

Lemma~\ref{lemma:transformro-inv-4} enforces the loop 
pre-condition that every incoming $t^{(m-1)}$ is an exact sum over 
$\rho$ and the previous partial sums (\ie, 
$\rho + \sum_{i=1}^{m-1}\tau^{(i)}$). Combining 
Lemma~\ref{lemma:transformro-inv-3} (see L3.1) and
Lemma~\ref{lemma:transformro-inv-4}, we derive 
Lemma~\ref{lemma:transformro-inv-5} as follows: 
$t^{(m-1)} + \tau^{(m)} + \sum_{i}v^{(m)}_{i} 
= t^{(m-2)} + \tau^{(m-1)} + \sum_{i}v^{(m-1)}_{i}   
= \dots = \rho + \sum_{i}v^{(0)}_{i}$.

\transformro iteratively invokes \evro and updates its accumulator until 
either $\sigma_{m-1} < u^{-1}\alpha$ or $|t^{(m)}| 
\ge \ro(\phi \times \sigma_{m-1})$ (line 14 in 
Algorithm~\ref{alg:transform-ro-new}). We prove that the masks $\sigma_{m-1}$ 
are strictly decreasing to ensure that \transformro terminates; 
the former condition is reachable even when the latter condition is not 
(see Lemma~\ref{lemma:transformro-inv-1-sup} in the supplemental materials). 
As noted in Section~\ref{sec:methodology:faithful}, the second 
condition indicates that $t^{(m)}$ may be inexact. In other words, 
the last attempted accumulation $t^{(m-1)} + \tau^{(m)}$ may not be 
exactly representable in FP, thus requiring an EFT. 
Upon exiting its loop, \transformro performs \fts 
on $t^{(m-1)}$ and $\tau^{(m)}$ to produce 
$\tau_{1}$ and $\tau_{2}$ (lines 19 and 20 in 
Algorithm~\ref{alg:transform-ro-new}). Recall that \transformro computes 
$\tau_{1}$ and $\tau_{2}$ while emulating \rne addition via \rorneadd.
We prove the correctness of \rorneadd and apply the properties of \fts 
under \rne to derive Lemma~\ref{lemma:transformro-inv-6} below. 

\begin{lemma}
[$\transformro$: \rne \fts]
\label{lemma:transformro-inv-6}
Let $v^{(0)}$ be an $n$-length FP vector for $n \ge 2$. 
Let $\tau_{1}, \tau_{2}, v', \sigma, M = \transformro(v^{(0)}, \rho)$. 
Suppose \transformro exits its while loop at iteration $m \ge 1$. 
If $M$ and $\rho$ satisfy the conditions of 
Lemma~\ref{lemma:transformro-inv-3}, then 
$\tau_{1}+\tau_{2} = t^{(m-1)}+\tau^{(m)}$, 
$\tau_{1} = \rne( t^{(m-1)}+\tau^{(m)})$, and 
$|\tau_{2}| \le \frac{1}{2}\ulp(\tau_{1})$. 
\end{lemma}

Lemma~\ref{lemma:transformro-inv-6} confirms that 
$\tau_{1}$ and $\tau_{2}$ preserve the real sum 
$t^{(m-1)} + \tau^{(m)}$. By simulating \rne for  
$\tau_{1}$ (\ie, $\tau_{1} = \rne(t^{(m-1)} + \tau^{(m)})$),
we bound $\tau_{2}$ by half the least significant bit 
of $\tau_{1}$ (\ie, $|\tau_{2}| \le \frac{1}{2}\ulp(\tau_{1})$).
The bound is particularly relevant to our later claims regarding \transformkro. 
Combining Lemmas~\ref{lemma:transformro-inv-5} and~\ref{lemma:transformro-inv-6}, we confirm \transformro
generates its expected EFT.

\begin{theorem}
[$\transformro$: EFT]
\label{theorem:transformro}
Let $v^{(0)}$ be an $n$-length FP vector for $n \ge 2$. 
Let $\tau_{1}, \tau_{2}, v', \sigma, M \\ = \transformro(v^{(0)}, \rho)$.
If $M$ and $\rho$ satisfy the conditions of 
Lemma~\ref{lemma:transformro-inv-3}, then 
$\tau_{1}$, $\tau_{2}$, and $v'$ preserve $\rho$ and $v^{(0)}$:
$\tau_{1} + \tau_{2} 
+ \sum_i v'_i = \rho + \sum_i v^{(0)}_i$.
\end{theorem}

\textbf{Correctness of \transformkro and \accsignro.}
\transformkro aggregates the outputs $\tau_{1}$, $\tau_{2}$, and 
$v'$ of $\transformro(v, 0)$ to produce $s'$, 
a faithful rounding of $\sum_{i}v_{i}$ 
(lines 3-5 in Algorithm~\ref{alg:transformk-ro-new}). 
As explained in Section~\ref{sec:methodology:faithful}, each intermediate 
FP sum incurs a rounding error. The intermediate rounding errors 
collectively form the total error of $s'$ relative to the real sum:  
$\delta = \sum_i v_i - s'$.
Leveraging previously established bounds on $\tau_{2}$ 
(see Lemma~\ref{lemma:transformro-inv-6}) and $\max_{i}|v'_{i}|$
(see L3.2 in Lemma~\ref{lemma:transformro-inv-3}), we show that 
any errors in $\tau_{3} = \fl(\sum_i v'_i)$ and $\tau'_{2} = 
\rorneadd(\tau_{2}, \tau_{3})$ are significantly smaller than $\tau_{1}$.
We subsequently confirm that the total error $\delta$ must always be small 
enough that $s'$ is a faithful rounding 
(\ie, $|\delta| < \ulp(\sum_i v_i)$).
We also deduce from these bounds that subsequent operations (line 6) 
in \transformkro are exact: $\rho = \tau_{1} + \tau_{2} - s'$. 
We subsequently derive $\rho = \sum_{i}v_{i} - s' - \sum_{i}v'_{i}$. 

\begin{theorem}
[$\transformkro$: Faithfully Rounded Sum]
\label{theorem:faith-sum}
Let $v$ be an $n$-length FP vector for $n \ge 2$. 
Let $s', \rho, v', \tau_3, \sigma, M  = \transformkro(v)$. 
If $2^{2M+2}u \le 1$, then $s'$ is a faithful rounding of $\sum_{i}v_i$.
\end{theorem}

\begin{theorem}
[$\transformkro$: EFT]
\label{theorem:faith-error-exact}
Let $v$ be an $n$-length FP vector for $n \ge 2$. 
Let $s', \rho, v', \tau_3, \sigma, M  = \transformkro(v)$. 
If $2^{2M+2}u \le 1$, then $\rho + \sum_{i}v'_{i} = \sum_{i}v_{i} - s'$.
\end{theorem}

\accsignro, introduced in Section~\ref{sec:methodology:sign}, computes
the sign of the faithfully rounded sum's error, \ie,
$\sign(\sum_{i}v_{i} - s')$. Lemma~\ref{lemma:infersign} verifies that
\infersign (lines 2-3 in Algorithm~\ref{alg:accsignro-new}) can
soundly determine the sign of the error for easy-to-detect
cases. Through Theorem~\ref{theorem:acc-sign}, we ensure that
\accsignro's invocation of \transformro (lines 5-6 in
Algorithm~\ref{alg:accsignro-new}) sufficiently detects the sign for
the general cases. In proving this theorem, we show that \transformro
invoked with $\phi = 2^{M+2}u$ can produce an approximation of
$\sum_{i}v_{i} - s'$ with at least 1 bit of accuracy, which is
sufficient for obtaining the correct sign.

\begin{lemma}
[$\infersign$: Soundness]
\label{lemma:infersign}
Let $v$ be an $n$-length FP vector for $n \ge 2$. 
Let $s', \rho, v',  \tau_3, \sigma, M = \transformkro(v)$, 
$\delta' = \ro(\rho + \tau_{3})$, and 
$D = \ro(2^{2M+1}u^{2}\ufp(\sigma))$.
If $2^{2M+2}u \le 1$, then 
$|\delta'| > D$ implies $\sign(\delta') = \sign(\rho + \sum_iv'_i)$ 
for \infersign.
\end{lemma}

\begin{theorem}
[$\accsignro$: Correct Sign]
\label{theorem:acc-sign}
Let $v$ be an $n$-length FP vector for $n \ge 2$. 
Let $s', \rho, v', \tau_3, \sigma, \\ M = \transformkro(v)$. 
If $2^{2M+2}u \le 1$, then 
$\accsignro(v', \rho, \tau_3, \sigma, M) = \sign(\rho + \sum_{i}v'_{i})$.
\end{theorem}

\textbf{Correctness of \oddsum and \odddot.}  As shown in
Algorithm~\ref{alg:odddotsum}, \oddsum determines the final sum using
the outputs of \transformkro and \accsignro.  By applying
Theorems~\ref{theorem:faith-error-exact} and~\ref{theorem:acc-sign} to
the conditional statements in \oddsum, we verify that the algorithm
returns the correctly rounded result for \ro for all possible cases
(\eg, $s'$ has an even significand and $s' < \sum_{i}v_{i}$).

\begin{theorem}
[$\oddsum$: Correctly Rounded Sum]
\label{theorem:oddsum}
Let $v$ be an $n$-length FP vector and let 
$M = \lceil \log_{2}(n+2) \rceil$ for $n \ge 2$. 
If $2^{2M+2}u \le 1$, then $\oddsum(v) = \ro(\sum_{i}v_{i})$.
\end{theorem}

\tp as introduced in Section~\ref{sec:background} ensures an EFT for
FP multiplication under all faithful rounding modes in the absence of
underflow.

\begin{lemma}
[$\tp$: EFT]
\label{lemma:tp-eft}
Let $a, b \in \F$.  Let $x = \circ(a \times b)$
and $y = \circ(a \times b - x)$.  If $a \times b$ does not underflow (\ie, 
$a \times b \in\alpha\mathbb{Z}$), then $x + y = a \times b$ for all faithful 
rounding modes.
\end{lemma}

By extending the EFT condition in Lemma~\ref{lemma:tp-eft} to \textit{all} 
pairwise multiplications $x_{i} \times y_{i}$, 
we confirm that \odddot's pairwise \tp operations 
(line 4 in Algorithm~\ref{alg:odddot}) successfully reduce  
a dot product to a summation. Integrating the conditions in 
Theorem~\ref{theorem:oddsum} and Lemma~\ref{lemma:tp-eft}, we derive 
our final claim on the correctness of \odddot.

\begin{theorem}
[$\odddot$: Correctly Rounded Dot Product]
\label{theorem:odddot}
Let $x, y$ be $n$-length FP vectors and let 
$M = \lceil \log_{2}(2n+2) \rceil$ for $n \ge 1$. 
If $2^{2M+2}u \le 1$ and no pairwise product underflows (\ie, 
$\forall_{1 \le i \le n}, x_{i} \times y_{i} \in \alpha\mathbb{Z}$), 
then $\odddot(x, y) = \ro(x \cdot y)$.
\end{theorem}

\textbf{Mechanization in Lean~4 with AI Assistance.} To ensure the
correctness of the written proofs we developed, we mechanize the core
\odddot proofs in Lean~4, building on the FLoPS
library~\cite{chang:flops:fmcad:2026}. The mechanization follows the
proof structure presented in the supplemental materials. Although our
written proofs establish the correctness of \infersign, its proof has
not yet been mechanized. The mechanized proof excludes \infersign from
\odddot by removing lines 2-3 in \accsignro.

To expedite the translation process into Lean~4, we supplied the
theorem statements and the written proofs to Harmonic's
Aristotle~\cite{achim:aristotle:2025} and OpenAI
Codex~\cite{openai:codex}, which assisted in developing the proof
scripts. Lean checked the resulting scripts, and we manually reviewed
the formal statements to confirm that the generated proof scripts
accurately expressed the intended mathematical claims. The Lean~4
formalization is included in the supplemental materials.

\section{Experimental Evaluation}
\label{sec:evaluation}

\textbf{Methodology}. We evaluate the correctness, numerical accuracy,
and performance of \odddot in the presence of cancellation using a
double-precision (binary64, $p = 53$) implementation. Because commodity
CPUs lack native \ro instructions, our correctness experiments emulate
$53$-bit \ro addition and multiplication on top of \rne hardware using
the technique of Park \etal~\cite{park:rlibm-multi:pldi:2025}, which
augments each FP operation with an EFT (\fts or \tp) to determine the
sign of the roundoff error and recover the exact \ro result. By
computing the correctly rounded $53$-bit \ro dot product, \odddot can
be rounded once more to produce the correctly rounded result under all
five standard rounding modes (\rne, \rd, \ru, \rz, and \ro) for any
target precision $p \le 51$. We compare correctness and accuracy against
both a standard recursive double-precision dot product and
\texttt{cublasDdot} from NVIDIA cuBLAS~\cite{cublas}.

To evaluate performance, we compare \odddot against the
arbitrary-precision \texttt{mpfr\_dot} routine from GNU
MPFR~\cite{laurent:mpfr:2007}. We use the \texttt{rdtsc} cycle counter
to measure the cycles required to compute a correctly rounded binary64
result averaged over $1{,}000$ sampled inputs, and report the average
speedup over \texttt{mpfr\_dot}. To reflect the expected performance of
\odddot on hardware with native \ro support, our timing experiments
execute primitive FP operations directly in hardware without software
\ro-emulation overhead. All experiments were conducted on an Intel Xeon
Silver 4310 CPU (2.10~GHz base frequency) running Ubuntu~24.04.

To systematically vary the degree of cancellation, we parameterize our
inputs by the dot-product condition number
$\mathit{cond}(x \cdot y) = \frac{2|x|\cdot|y|}{|x\cdot y|}$~\cite{ogita:accurate-sum:siam:2005}.
When all pairwise products have the same sign (zero cancellation),
$\mathit{cond}(x \cdot y) = 2$; as cancellation increases, the
denominator $|x \cdot y|$ shrinks and $\mathit{cond}(x \cdot y)$ grows,
with $\log_2\mathit{cond}(x \cdot y)$ measuring the approximate number
of leading bits lost to cancellation. We generate input vectors across a
wide range of target condition numbers using the \texttt{GenDot} and
\texttt{GenDot2}
generators~\cite{ogita:accurate-sum:siam:2005,yamanaka:parallel-dp:2008}.

\begin{wraptable}{r}{8cm}
\centering
\begin{small}
	\footnotesize
	\begin{tabular}{|c|c|c|c|}
	\hline
	Precision & OddDot & Recursive & cublasDdot \\  
	\hline
	$1 \le p < 10$ & \cmark & \cmark & \cmark \\
	\hline
	$10 \le p < 20$ & \cmark & \xmark \ ($0\% - 15.4\%$) & \xmark \ ($0\% - 9.2\%$) \\
	\hline
	$20 \le p < 30$ & \cmark & \xmark \ ($40.9\% - 99.9\%$) & \xmark \ ($28.6\% - 83.6\%$) \\
	\hline
	$30 \le p < 40$ & \cmark & \xmark \ ($99.3\% - 100\%$) & \xmark \ ($80.3\% - 84.6\%$) \\
	\hline
	$40 \le p \le 51$ & \cmark & \xmark \ ($99.3\% - 100\%$) & \xmark \ ($80.1\% - 83.3\%$) \\
	\hline
	\end{tabular}
	\caption{\small We use \cmark \ to indicate that the algorithm produces 
	correctly rounded results for all sampled inputs for all rounding modes. Otherwise, we apply \xmark \ and report the percentage of 
	incorrect results. Average condition number across all samples is 
	$2^{15}$. The input dimension for all samples is $n = 1000$.} 
	\label{tab:correctness_eval}
\end{small}
\vspace{-20pt}
\end{wraptable}

\textbf{Ability to produce correctly rounded results for all standard
rounding modes}. Table~\ref{tab:correctness_eval} reports the correctness of \odddot and the baselines for
target precisions $p \le 51$. For each sample, we round the input
vectors to $p$ bits, round each implementation's output to $p$ bits
under each target rounding mode, and compare against the exact
\texttt{mpfr\_dot} reference. \odddot achieves $100\%$ correctly rounded
results across all sampled inputs, target precisions, and rounding
modes. In contrast, while the recursive baseline and \texttt{cublasDdot}
often succeed at very low precisions ($p < 10$), their accuracy drops
sharply as $p$ increases. This degradation stems from the average
condition number of the sampled inputs ($\approx 2^{15}$): both
baselines accumulate pairwise products in $53$-bit precision without
compensating for cancellation. When $15$ leading bits cancel, the
accumulated sum retains only about $53 - 15 = 38$ accurate bits, which
is insufficient to round correctly as $p$ approaches $40$. Moreover, as
soon as exact pairwise products exceed $38$ bits ($p \ge 20$),
subsequent cancellation amplifies intermediate rounding errors accrued
during accumulation, causing frequent incorrect results. 

\begin{figure}[t]
  \captionsetup[subfigure]{font=small}
  \begin{subfigure}[t]{0.48\textwidth}
    \centering
     \includegraphics[width=\textwidth]{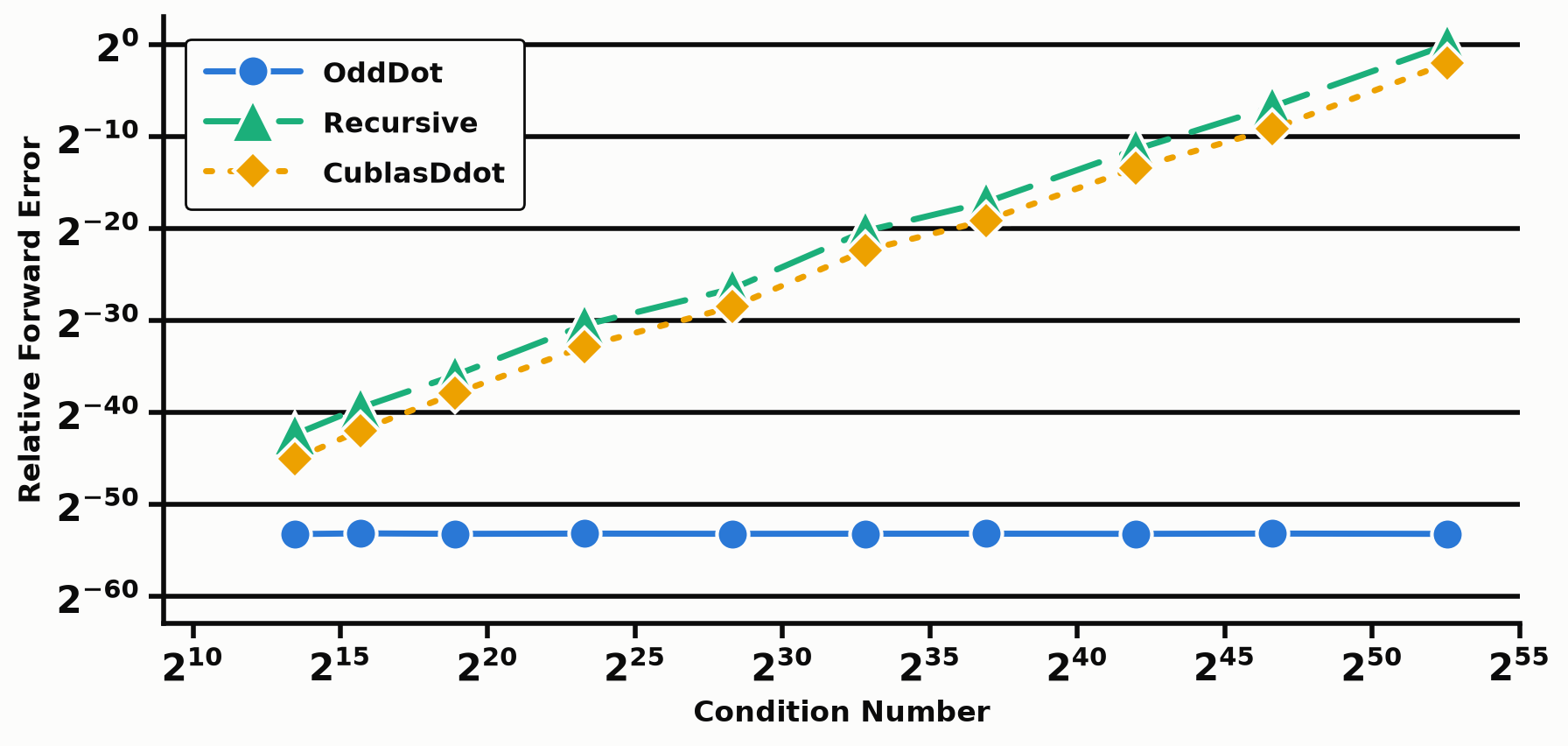}
    \caption{\small\centering}\vspace{-10pt}
    \label{fig:forward_error}
  \end{subfigure}
  \hfill
  \begin{subfigure}[t]{0.48\textwidth}
    \centering
    \includegraphics[width=\textwidth]{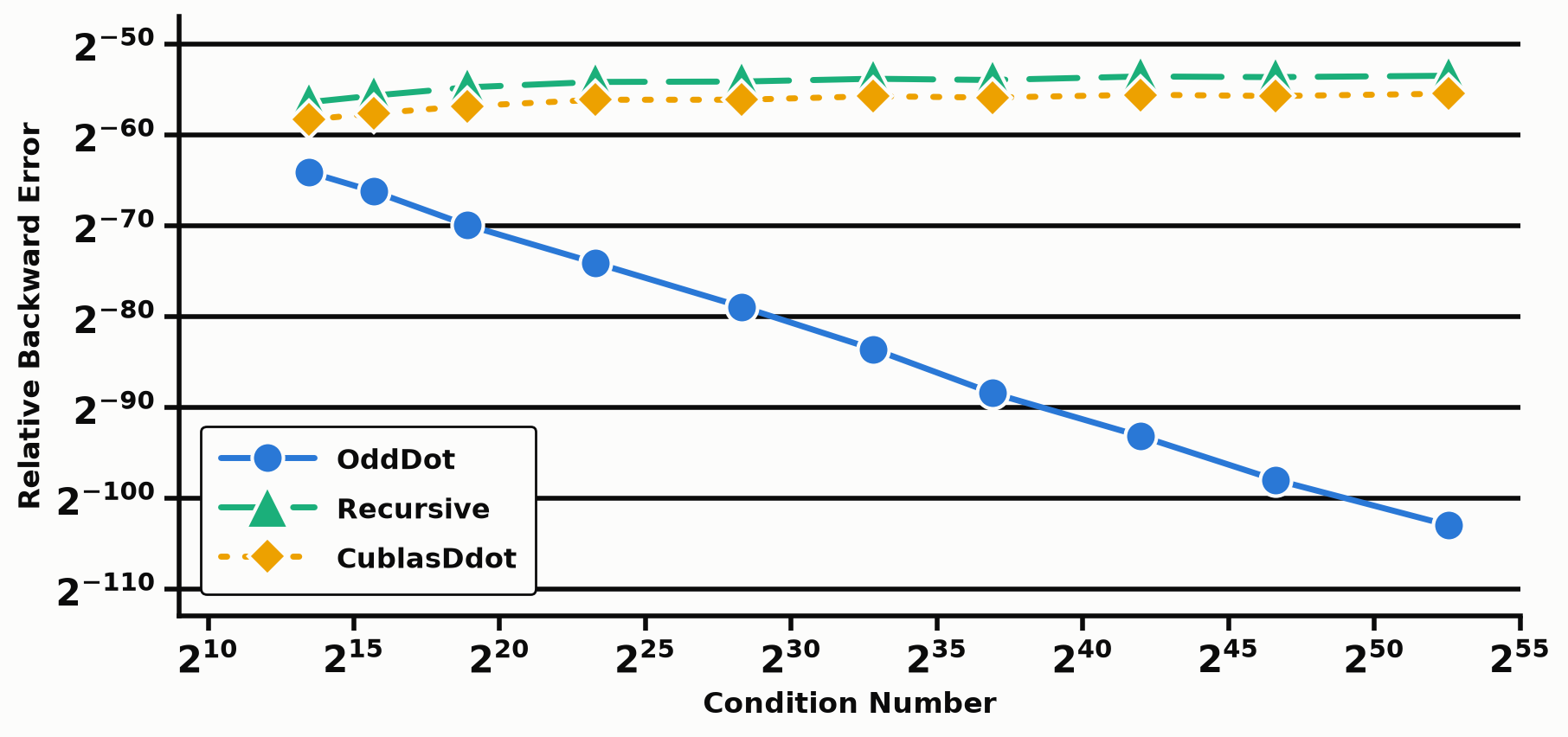}
    \caption{\small\centering}\vspace{-10pt}
    \label{fig:backward_error}
  \end{subfigure}
  \caption{
  Relative error of \odddot, recursive dot product in double precision, and 
  \texttt{cublasDdot} across different condition numbers. 
  (a) Relative forward error.
  (b) Relative backward error.
  } 
  \label{fig:error_eval}
\end{figure}

\textbf{Ability to produce accurate results for ill-conditioned inputs}.
Figure~\ref{fig:forward_error} reports the relative forward error,
$\frac{|x \cdot y - \fl(x \cdot y)|}{|x \cdot y|}$, averaged over
$1{,}000$ \texttt{GenDot} samples per condition number against the exact
\texttt{mpfr\_dot} reference. For both the recursive baseline and
\texttt{cublasDdot}, relative forward error grows linearly with the
condition number, reaching $2^0 = 1$ ($0$ bits of accuracy) as
$\mathit{cond}(x \cdot y)$ approaches $2^{53}$. In contrast, \odddot's
relative forward error remains flat below $2^{-52}$ ($1\ \ulp$) across
all condition numbers, as expected for a correctly rounded binary64
result.

\begin{figure}[htbp!]
  \captionsetup[subfigure]{font=small}
  \begin{subfigure}[t]{0.48\textwidth}
    \centering
     \includegraphics[width=\textwidth]{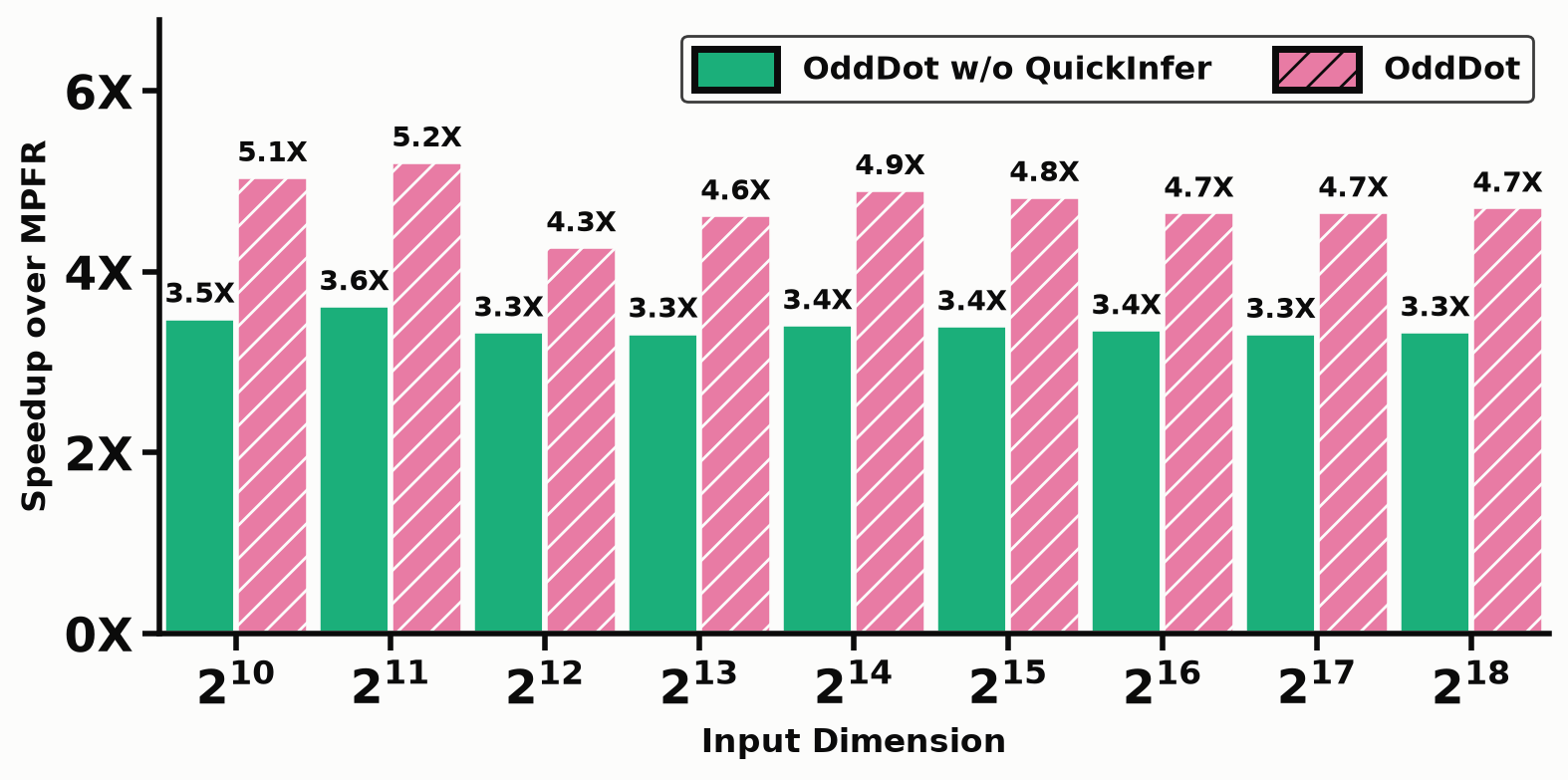}
    \caption{\small}\vspace{-10pt}
    \label{fig:n-speedup}
  \end{subfigure}
  \hfill
  \begin{subfigure}[t]{0.48\textwidth}
    \centering
    \includegraphics[width=\textwidth]{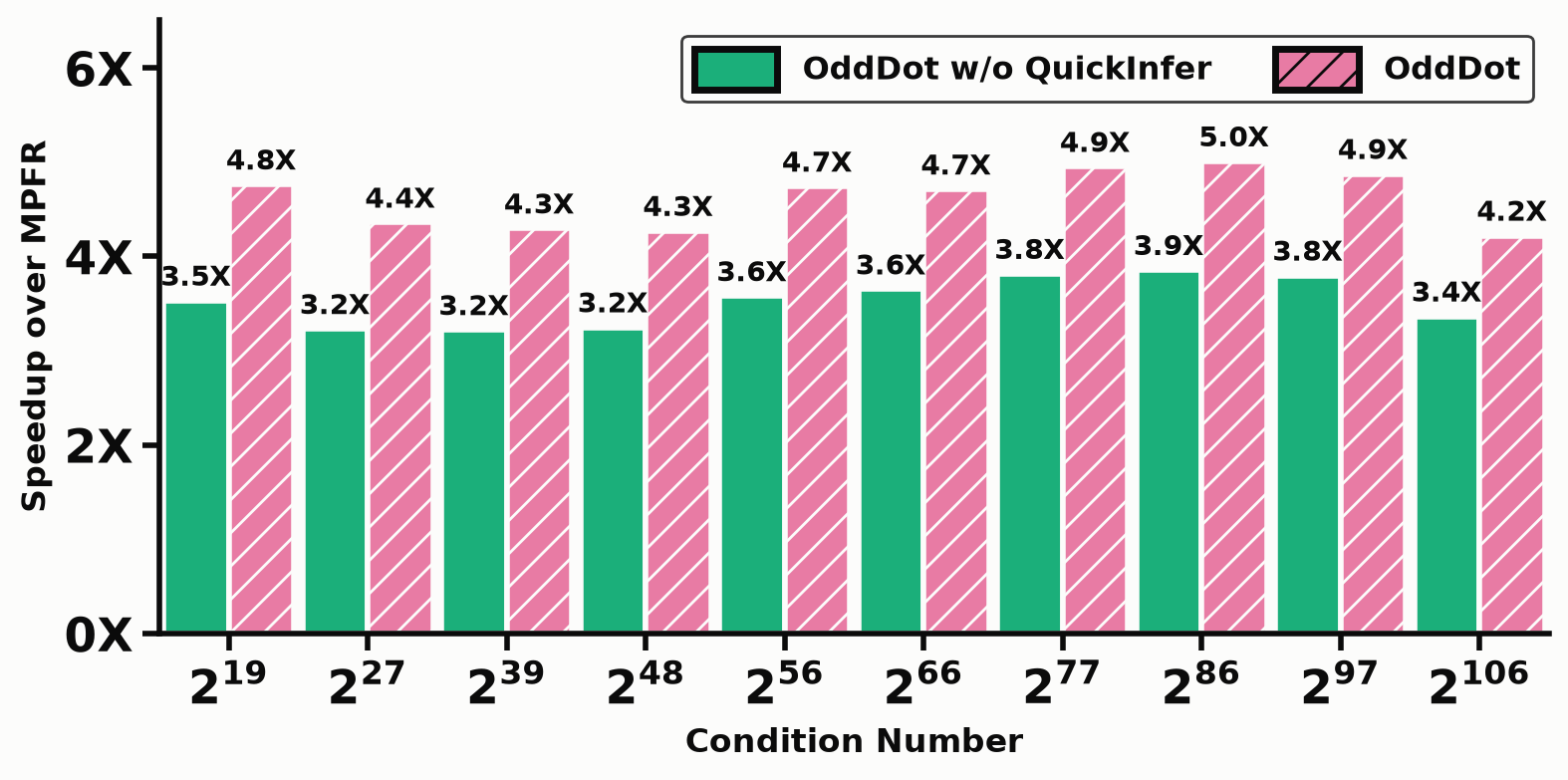}
    \caption{\small}\vspace{-10pt}
    \label{fig:cond-speedup}
  \end{subfigure}
  \caption{
  Speedup over \texttt{mpfr\_dot}. 
  (a) Average speedup across different input dimensions. 
  For all samples, $2^{11} \le \mathit{cond}(x \cdot y) \le 2^{33}$.
  (b) Average speedup across different condition numbers.
  For all samples, $n = 1000$.
  } 
  \label{fig:speedup_eval}
\end{figure}

Figure~\ref{fig:backward_error} complements this view by reporting the
relative backward error on the same inputs, which is estimated as the
relative forward error divided by $\mathit{cond}(x \cdot
y)$~\cite{higham:acuracy:2002}. Whereas forward error measures output
accuracy, backward error measures how small an input perturbation is
needed to explain the output. Both \texttt{cublasDdot} and the
recursive baseline exhibit a constant backward error near $2^{-55}$
regardless of conditioning; because forward error scales as
$\text{backward error} \times \mathit{cond}(x \cdot y)$, their forward
accuracy inevitably collapses on ill-conditioned inputs
(Figure~\ref{fig:forward_error}). In contrast, \odddot's backward
error decreases \emph{inversely} with the condition number: as
cancellation deepens, \odddot automatically extracts additional
low-order bit slices to maintain full forward accuracy.

\textbf{Speedup over MPFR}. Figure~\ref{fig:speedup_eval} reports the
speedup of \odddot over \texttt{mpfr\_dot} across input dimensions
(Figure~\ref{fig:n-speedup}) and condition numbers
(Figure~\ref{fig:cond-speedup}). To isolate the benefit of the $O(1)$
early-exit sign filter in \accsignro (lines 2-3 of
Algorithm~\ref{alg:accsignro-new}), we evaluate \odddot both with and
without \infersign. Across vector lengths from $2^{10}$ to $2^{18}$
(Figure~\ref{fig:n-speedup}), \odddot achieves a $3.4\times$ average
speedup over \texttt{mpfr\_dot} without \infersign, and enabling
\infersign boosts the average speedup to $4.8\times$. Across moderate
to extreme condition numbers (Figure~\ref{fig:cond-speedup}), \odddot
sustains a $3.5\times$ average speedup without \infersign and a
$4.6\times$ speedup with \infersign, demonstrating that \infersign
consistently eliminates the fallback distillation pass across diverse
inputs.

\section{Related Work}
\label{sec:related}

\textbf{Accurate FP summation and dot products}. Our work builds on a
long line of EFT-based summation algorithms. Early compensated
summation methods, such as Kahan's~\cite{kahan:trunc:acm:1965} and
Neumaier's~\cite{neumaier:sum:zamm:1974} algorithms, use \fts at each
addition step to track roundoff error and effectively double the
working precision. Vector distillation algorithms generalize scalar
EFTs by transforming an input vector $v$ into an alternate vector $v'$
that preserves the exact sum while resisting
cancellation~\cite{bohlender:sum:ieee:1977,priest:arbitrary-prec:arith:1991,
  shewchuk:adaptive-prec:1997,anderson:distill:siam:1999,
  zielke:distillation:gamm:2003,zhu:new-distill:siam:2005}. Our
summation pipeline is most closely related to
\nearsum~\cite{rump:accsum-1:siam:2008,rump:accsum-2:siam:2009}, which
computes correctly rounded sums under \rne using the vector-splitting
primitive \ev. Like our \evro routine, \ev slices summands into
aligned high-order parts that sum exactly in FP arithmetic and
low-order residuals. However, \ev and \nearsum fundamentally require
round-to-nearest (\rn) arithmetic and therefore cannot execute under
\ro; moreover, because \rne suffers from double-rounding errors, a
correctly rounded \rne result cannot be rounded again to serve lower
precisions or other rounding modes.

For dot products and matrix multiplication, the Ozaki
scheme~\cite{ozaki:ozaki-scheme:2012} applies a variant of \ev to
split input vectors into multiple low-precision slices whose partial
dot products can be evaluated without roundoff error. Because these
slices can be multiplied on low-precision matrix engines, the Ozaki
scheme has been widely adopted to emulate double-precision matrix
multiplication (DGEMM) on bfloat16, FP8, and INT8 tensor
cores~\cite{mukunoki:ozaki-tc:hpc:2020,
  mukunoki:dgemmfp64arithmetic:arxiv:2025,ootomo:ozaki-int8:hpc:2024,
  schwarz:nvidia-ozaki:hpc:2026}, with recent variants using the
Chinese Remainder Theorem to reduce the number of partial
products~\cite{ozaki:ozaki2:hpc:2026,uchino:ozaki2int8:sc:2025}. Even
though its partial products are exact, the Ozaki scheme still requires
an accurate final reduction over those intermediate products; \oddsum
is therefore orthogonal and can serve as a correctly rounded \ro
reduction stage for Ozaki-style pipelines.

\textbf{EFTs under various rounding modes}. Dekker showed that \fts
captures the exact roundoff error of \rn addition for properly ordered
operands in radices $\beta \le 3$~\cite{dekker:fts:1971}, whereas other
rounding modes require stricter preconditions. Jeannerod and
Zimmermann~\cite{jeannerod:fts-revisited:arith:2025} proved that
guaranteeing an EFT with \fts under directed rounding modes (\rd, \ru,
and \rz) requires restricting the signs of the operands. Under \ro, 
by contrast, Linnainmaa proved that \fts can produce an EFT if the
larger-magnitude operand has an odd
significand~\cite{linnainmaa:fp-analysis:1974}.

\fts also underpins scalar splitting algorithms that decompose a
$p$-bit FP number into an unevaluated sum of lower-precision
components.  Veltkamp's splitting halves the effective precision of an
FP operand, while \nearsum~\cite{rump:accsum-1:siam:2008} applies \fts
with a configurable mask to split an operand at an arbitrary bit
boundary.  Because both rely on \fts, they originally required \rn
arithmetic.  Graillat \etal~\cite{graillat:alt-split:arith:2020}
subsequently adapted Veltkamp's splitting to directed rounding modes,
and Park \etal~\cite{park:odd-fts:2026} leveraged Linnainmaa's
condition to develop \esro, which replicates \es's configurable
splitting under \ro using an odd-significand mask.

\textbf{Correct double rounding using round-to-odd}. Finally, our work
is motivated by prior uses of \ro to prevent double-rounding
errors~\cite{boldo:ro:2005,saiki:2026:doubleround}. Boldo and
Melquiond~\cite{boldo:ro-emul:trans:2008} proved a recursive summation
algorithm in \ro arithmetic, but their guarantee requires strict
preconditions on the relative magnitudes and ordering of the summands,
whereas \oddsum handles arbitrary FP vectors. Boldo
\etal~\cite{boldo:correct-dot:arith:2020} also used \ro to design a
correctly rounded fixed-point dot-product algorithm. In the context of
elementary functions, the \rlibm
project~\cite{lim:rlibm-all:popl:2022,park:rlibm-multi:pldi:2025}
computes correctly rounded $34$-bit \ro results so that a single
implementation can be rounded to produce correctly rounded outputs
across all FP formats up to $32$ bits and all standard rounding modes.

\section{Conclusion}
\label{sec:conclusion}

This paper presented \odddot and \oddsum, the first formally verified
algorithms for computing correctly rounded dot products and vector
sums natively in uniform $p$-bit round-to-odd (\ro) arithmetic. Our
approach combines three key ideas: (i)~\emph{lossless odd-mask bit
extraction}, which uses \ro error-free transformations to accumulate
exact high-to-low partial sums and exact residuals across $O(n)$
vector passes in native \ro arithmetic; (ii)~\emph{faithful candidate
synthesis}, which folds the extracted partial sums into a faithfully
rounded candidate using just three $O(1)$ software-synthesized \rne
additions; and (iii)~\emph{parity- and sign-driven resolution}, which
returns odd faithful candidates immediately and resolves even
candidates from the sign of the residual via a fast $O(1)$ interval
filter. We established end-to-end correctness through both
parameterized mathematical proofs and a mechanized formalization in
Lean. By making double rounding exact through \ro, a single $p$-bit
\odddot implementation serves as a fast, universal oracle across all
standard rounding modes and target precisions up to $p - 2$ bits,
laying the foundation for future parallel \ro linear-algebra kernels.

\section{AI Use}
The authors claim responsibility for the ideas, experimental design,
research methodology, findings, paper-and-pencil proofs, and
exposition in this paper. As we described in
Section~\ref{sec:correctness}, we gave the paper-and-pencil proofs to
Harmonic's Aristotle~\cite{achim:aristotle:2025} and OpenAI
Codex~\cite{openai:codex} to generate Lean implementations. We
differentially tested the Lean development with Google's Gemini Argon
4 model. We also manually vetted each theorem with respect to the
corresponding Lean theorem.

\begin{acks}
  We thank Bill Zorn for feedback about this project. This work is
  based on work supported in part by research gifts from the Intel
  Corporation, Google GEMINI research award from Google Inc, and
  grants from the National Science Foundation: 2551479, 2312220, and
  2110861.
\end{acks}

\renewcommand\refname{References}
\bibliography{references}
\newpage
\raggedbottom

\section{Supplemental Materials}
\label{sec:supplemental}

As supplemental material, we present an end-to-end proof of our
algorithms.  Specifically, we describe a bottom-up construction of the
lemmas and theorems presented in the main paper.  We first provide
properties of FP arithmetic most relevant to our proofs in
Section~\ref{sec:sup-faith} and Section~\ref{sec:sup-round}.  We proceed
to prove the properties of our algorithms' core EFTs (\eg, \tp, \fts,
\esro, \evro) in Section~\ref{sec:scalar-eft},
Section~\ref{sec:sup-esro}, and Section~\ref{sec:vector-eft}. Then, we present the
\rne addition emulator, \rorneadd, in
Section~\ref{sec:supp-rorneadd}. Finally, we prove the correctness
of our algorithms, \transformro (Section~\ref{sec:sup-transformro}),
\transformkro (Section~\ref{sec:sup-transformkro}), \accsignro
(Section~\ref{sec:sup-accsignro}), along with \oddsum and
\odddot (Section~\ref{sec:odd-sum-dot}) in order.

\subsection{Properties of Floating-Point Representations}
\label{sec:sup-faith}
\setcounter{property}{0}

A number $r \in \mathbb{R}$ is an element of $\F$ if there exist
$M_{r}, E_{r} \in \mathbb{Z}$ such that $r = M_{r} \times 2^{E_r - p +
  1}$, $|M_{r}| < 2^{p}$, and $E_{min} \le E_{r}$. Using $\alpha$ and
$u$, we present the following property that determines whether a given
number $r$ is exactly representable as a number in $\F$.

\begin{property}\label{prop:fp-exact}
Let $r \in \mathbb{R}$, $k \in \mathbb{Z}$, and $\sigma = 2^{k}$. If
$r \in \max(\sigma, \alpha)\mathbb{Z}$ and $|r| \le u^{-1}\sigma$,
then $r \in \F$.
\end{property}

The notation $x \in y\mathbb{Z}$ for any $x, y \in \mathbb{R}$
signifies $x$ is an integer multiple of $y$. If $x \in
2^{k}\mathbb{Z}$ for some $k \in \mathbb{Z}$, $x$ satisfies $x \in
2^{\ell}\mathbb{Z}$ for any integer $\ell$ such that $\ell \le k$. As
such, Property~\ref{prop:fp-exact} imposes the following constraints:
$r$ is a number in $\F$ if there exists an integer power of two
$\sigma$ such that (i) $r$ is an integer multiple of $\max(\sigma,
\alpha)$ and (ii) $|r|/\sigma \le u^{-1} = 2^{p}$. The first condition
implies that $r$ is an integer multiple of $\alpha$, which
subsequently ensures all bits of $r$ are within the representable
dynamic range. The second condition then guarantees $r$'s binary
significand (\ie, $M_{r}$) is \textit{an integer exactly representable
  using at most $p$ bits of precision}.

The numbers in a given format $\F$ form a discrete subset over
$\mathbb{R}$. For a given $r \in \mathbb{R}$, we define the FP
predecessor ($\fpred(r)$) and FP successor ($\fsucc(r)$) again for
convenience:

\begin{definition}
  \label{def:pred-succ-real}
    For $r \in \mathbb{R}$,\\
    \begin{center}
    \begin{minipage}{.4\linewidth}
        \begin{equation*}
		\fpred(r) = \text{max}\{x \in \F \vert x < r \}
        \end{equation*}
    \end{minipage}
    \begin{minipage}{.4\linewidth}
        \begin{equation*}
		\fsucc(r) = \text{min}\{x \in \F \vert x > r \}
        \end{equation*}
	\end{minipage}
    \end{center}
\end{definition}

Given the definition of $\ufp$, it follows that all $r \in \mathbb{R}$
that are integer powers of two (\ie, $r = 2^{k}$ for some $k \in
\mathbb{Z}$) satisfy $|r| = \ufp(r)$. The same applies to these
numbers' negatives. Combining Definitions~\ref{def:pred-succ-real}
and~\ref{def:ufp-ulp}, we define the FP neighbors for numbers in $\F$
as follows.

\begin{definition}\label{def:pred-succ-fp}
For $x \in \F$,
\begin{align*}
&\fpred(x) = 
\begin{cases}
  -\alpha &\text{if } x = 0\text{,}\\
	x - \frac{1}{2}\ulp(x) &\text{if } x = \ufp(x) \text{ and } x > 2^{E_{min}}\text{,}\\
	x - \ulp(x) &\text{otherwise}
\end{cases}\\
&\fsucc(x) = 
\begin{cases}
  \alpha &\text{if } x = 0\text{,}\\
	x + \frac{1}{2}\ulp(x) &\text{if } x = -\ufp(x) \text{ and } x < -2^{E_{min}}\text{,}\\
	x + \ulp(x) &\text{otherwise}
\end{cases}
\end{align*}
\end{definition}

Applying the definitions of \ufp and \ulp, we present below the bounds
on numbers in $\F$ and their corresponding binary factors.

\begin{property}\label{prop:fp-bin-factor}
If $x \in \F$, then $x \in \ulp(x)\mathbb{Z}$, $x \in 2u \cdot \ufp(x)
\mathbb{Z}$, and $x \in \alpha\mathbb{Z}$.
\end{property}

\begin{property}\label{prop:ufp-mag-bound}
If $r \in \mathbb{R} \setminus \{ 0 \}$, then $\ufp(r) \le |r| < 2\ufp(r)$.
\end{property}

\begin{property}\label{prop:ufp-mag-bound-fp}
If $x \in \F \setminus \{ 0 \}$, then $\ufp(x) \le |x| \le
\fpred(2\ufp(x)) < 2\ufp(x)$.
\end{property}

Every real in a binary format $\F$ with finite precision is an integer
multiple of some integer power of two. Specifically,
Property~\ref{prop:fp-bin-factor} dictates that every $x \in \F$ is an
integer multiple of $\ulp(x)$. Because $\ulp(x)$, $2u \cdot \ufp(x)$,
and $\alpha$ are all integer powers of two and $\ulp(x) = \max(2u
\cdot \ufp(x), \alpha)$ (see Definition~\ref{def:ufp-ulp}), it follows
that $x$ is an integer multiple of $2u \cdot \ufp(x)$ and $\alpha$.
Property~\ref{prop:ufp-mag-bound} is a direct consequence of the
definition of $\ufp(\cdot)$, which represents the \textit{largest}
integer power of two \textit{no greater} than a given real's magnitude
(see Definition~\ref{def:ufp-ulp}).
Property~\ref{prop:ufp-mag-bound-fp} is an analogous property specific
to non-zero numbers in $\mathbb{F}$.

\subsection{Properties of Floating-Point Rounding Modes}
\label{sec:sup-round}

\textbf{Properties of Faithful Rounding.} Applying the definitions of
$\fpred$ and $\fsucc$ to the numbers in $\F$ (see
Definition~\ref{def:pred-succ-fp}) derives the following relationships
between a real $r$ and its faithful rounding $x \in \F$.

\begin{property}\label{prop:faith-pred-succ}
  Let $r \in \mathbb{R}$ and $x \in \F$. $x$ is a faithful rounding of 
  $r$ if and only if $\fpred(x) < r < \fsucc(x)$.
\end{property}

\begin{property}\label{prop:faith-bounds}
  Let $r \in \mathbb{R}$ and $x, x_{1}, x_{2} \in \F$. If $x$ is a 
  faithful rounding of $r$ and $x_{1} \le r \le x_{2}$, then 
  $x_{1} \le x \le x_{2}$.
\end{property}

\begin{property}\label{prop:faith-sign}
  Let $r \in \mathbb{R}$ and $x \in \F$ be a faithful rounding of $r$. 
  Then, $r \times x \ge 0$.
\end{property}

\begin{property}\label{prop:faith-ufp-ulp}
  Let $r \in \mathbb{R}$ and $x \in \F$ be a faithful rounding of
  $r$. If $|r| \ge \alpha$, then $\ufp(x) \ge \ufp(r)$ and $\ulp(x)
  \ge \ulp(r)$.
\end{property}

Property~\ref{prop:faith-pred-succ} stems from the definition of
faithful rounding, which requires a real $r$ and its faithful rounding
$x \in \F$ to share \textit{at least one FP neighbor}. If $r = x$,
then $\fpred(r) = \fpred(x)$ and $\fsucc(r) = \fsucc(x)$ by default,
which then implies $\fpred(x) < r = x < \fsucc(x)$. Otherwise, if
$x_{1} < r < x_{2}$ for some $x_{1}, x_{2} \in \F$ where both $x_{1}$
and $x_{2}$ qualify as faithful roundings of $r$, it follows that
$\fpred(r) = \fpred(x_{2}) = x_{1}$ and $\fsucc(r) = \fsucc(x_{1}) =
x_{2}$. By combining the definitions of $\fpred$ and $\fsucc$ with the
inequality $x_{1} < r < x_{2}$, one can easily show that $x_{1}$ and
$x_{2}$ both satisfy Property~\ref{prop:faith-pred-succ}.

Property~\ref{prop:faith-bounds} signifies that any pair of FP numbers
(\eg, $x_{1}$ and $x_{2}$) that bound a real $r$ also bound $r$'s
faithful rounding. If $x$ is a faithful rounding of $r$, $x = r$ when
$r \in \F$ and $x \in \{ \fpred(r), \fsucc(r) \}$ otherwise.  If $x =
r$ and $x_{1} \le r \le x_{2}$, it immediately follows that $x_{1} \le
x \le x_{2}$. If $r \not\in \F$ (\ie, $x \in \{ \fpred(r), \fsucc(r)
\}$), $x_{1} \le r \le x_{2}$ and $x_{1}, x_{2} \in \F$ jointly imply
that $x_{1} < r < x_{2}$. If $x_{1} \in \F$, $x_{1} < r$, and $x =
\fpred(r)$, it must be the case that $x_{1} \le x$ since $\fpred(r)$
is the \textit{largest} FP number less than $r$.  Similarly, $r <
x_{2}$, $x_{2} \in \F$, and $x = \fsucc(r)$ induce $x \le x_{2}$.
Therefore, $x_{1} \le x \le x_{2}$ for all cases.
Property~\ref{prop:faith-bounds} induces
Property~\ref{prop:faith-sign}, which captures the sign-preserving
properties of faithful rounding. If $0 \le r$, then its faithful
rounding $x$ will satisfy $0 \le x$ due to
Property~\ref{prop:faith-bounds}. Likewise, $r \le 0$ and
Property~\ref{prop:faith-bounds} collectively ensure $x \le 0$.

Every positive or negative integer power of two with a magnitude no less than  
$\alpha$ is a number in $\F$. As $\sign(r) \cdot \ufp(r)$ is closer to 
$r$ than any $x \in \F$ such that $|x| < \ufp(r)$, 
Property~\ref{prop:faith-ufp-ulp} establishes that a faithful rounding 
operation never maps a real within the dynamic range (\ie, $|r| \ge \alpha$) to 
a \textit{lower binade}. Given 
Definitions~\ref{def:pred-succ-real},~\ref{def:ufp-ulp}, 
and~\ref{def:pred-succ-fp}, Property~\ref{prop:faith-ufp-ulp} derives the 
following bound on the distance between any real $r \not\in \F$ and 
its FP neighbors.

\begin{property}\label{prop:pred-succ-ulp}
  If $r \in \mathbb{R} \setminus \F$, then $|\fsucc(r) - \fpred(r)| 
  = \ulp(r)$ and $|\fsucc(r) - r|, |\fpred(r) - r| < \ulp(r)$.
\end{property}

\textbf{Properties of Faithfully Rounded Addition and Multiplication.} 
Using the notations $\oplus$ and $\otimes$, we present below key properties 
of FP arithmetic.

\begin{property}\label{prop:fp-add-factor-1}
    If $a, b \in \F$, then $a \oplus b \in \frac{1}{2}\ulp(a)\mathbb{Z}$ and 
    $a \oplus b \in \frac{1}{2}\ulp(b)\mathbb{Z}$.
\end{property}

\begin{property}\label{prop:fp-add-factor-2}
    If $a, b \in \F$, $k \in \mathbb{Z}$, $\sigma = 2^{k}$,   
    $a, b \in \sigma\mathbb{Z}$, and $\delta = a+b - (a\oplus b)$, 
    then $a+b, a \oplus b, \delta \in \sigma \mathbb{Z}$.
\end{property}

\begin{property}\label{prop:fp-mult-factor}
    If $a, b \in \F$,$k \in \mathbb{Z}$, $\sigma = 2^{k}$, 
    $a \times b \in \sigma\mathbb{Z}$ and $\delta = a \times b - (a\otimes b)$, 
    then $a \otimes b, \delta \in \sigma\mathbb{Z}$.
\end{property}

Property~\ref{prop:fp-add-factor-1} dictates that a faithfully rounded
sum is an integer multiple of $\frac{1}{2}\ulp$ of \textit{both its
  operands}.  Property~\ref{prop:fp-add-factor-2} presents a more
generalized guarantee: for $a, b \in \F$, the real sum, the faithfully
rounded sum, and the associated rounding error are integer multiples
of the addends' common binary factors. This property stems from
addition and subtraction preserving the common factors of their
operands. Property~\ref{prop:fp-mult-factor} provides a slightly
weaker guarantee for multiplication: both the FP product and the
associated rounding error preserve the binary factors of the real
product.

\begin{property}\label{prop:fp-add-err-ulp}
    If $a, b \in \F$ and $\delta = a+b - (a \oplus b)$, 
    then $|\delta| < \ulp(a+b)$.
\end{property}

\begin{property}\label{prop:fp-add-err-ufp}
    If $a, b \in \F$, $a+b \neq 0$, and $\delta = a+b - (a \oplus b)$, 
    then $|\delta| < 2u \cdot \ufp(a+b) \le \ulp(a+b)$.
\end{property}

\begin{property}\label{prop:fp-mult-err}
    If $a, b \in \F$ and $\delta = a \times b - (a \otimes b)$, 
    then $|\delta| < \ulp(a \times b)$.
\end{property}

If a real arithmetic result $r$ is exactly representable in
$\F$, then it is exactly equal to the faithfully rounded FP result
(\eg, $a + b = a \oplus b$), and there is no rounding error. Otherwise, the FP
result is one of $r$'s two FP neighbors, and
Property~\ref{prop:pred-succ-ulp} subsequently ensures that the
rounding error $\delta$ is bounded by $\ulp(r)$. 
Property~\ref{prop:fp-add-err-ulp} bounds the rounding error induced 
by FP addition. Property~\ref{prop:fp-add-err-ufp} provides an alternative 
bound for strictly non-zero sums. 
Property~\ref{prop:fp-mult-err} bounds the error induced by FP multiplication. 
Combining Properties~\ref{prop:fp-add-err-ulp},~\ref{prop:fp-add-err-ufp}, 
and~\ref{prop:fp-mult-err} with the definition of $\rne$ produces the following 
bounds for FP operations under $\rne$.

\begin{property}\label{prop:fp-add-err-rne}
    If $a, b \in \F$ and $\delta = a + b - \rne(a + b)$, 
    then $|\delta| \le u \cdot \ufp(a+b) \le \frac{1}{2}\ulp(a+b)$.
\end{property}

\begin{property}\label{prop:fp-mult-err-rne}
    If $a, b \in \F$ and $\delta = a \times b - \rne(a \times b)$, 
    then $|\delta| \le \frac{1}{2}\ulp(a \times b)$.
\end{property}

Through Property~\ref{prop:fp-faith-sum}, we extend the bounds of
faithfully rounded addition (\ie, Properties~\ref{prop:fp-add-err-ulp} 
and~\ref{prop:fp-add-err-ufp}) to faithfully rounded summation ---
addition over an arbitrary number of addends.  Given the bound on the
magnitude of each addend, Property~\ref{prop:fp-faith-sum} presents
the upper bound on the magnitude of a faithfully rounded sum over $n$
FP addends (\ie, $|\fl(\Sigma_{i} x_{i})|$) along with the bound on
the associated rounding error (\ie, $|\Sigma_{i} x_{i} -
\fl(\Sigma_{i} x_{i})|$). We note that the expression
$\fl(\Sigma_{i}x_{i})$ denotes the output of $n-1$ successive faithful
FP additions performed in \textit{any arbitrary order}.

\begin{property}\label{prop:fp-faith-sum}
  Let $n \in \mathbb{Z}_{\ge2}$, 
	$\forall_{1 \le i \le n}, x_{i} \in \F$, and $\sigma \in \F \setminus \{0\}$.
  Suppose $\sigma$ and each $x_{i}$ satisfy the following conditions.

  \begin{itemize}
    \item $\sigma = \ufp(\sigma)$ (\ie, $\sigma$ is an integer power of two)
    \item $\forall_{1 \le i \le n}, |x_{i}| \le \sigma$
    \item $n \cdot u \le 1$
  \end{itemize}
  
  Then, $|\fl(\Sigma_{i=1}^{n} x_{i})| \le n\sigma$ and 
  $|\Sigma_{i=1}^{n} x_{i} - \fl(\Sigma_{i=1}^{n} x_{i})|
  < n(n-1)u\sigma$.
\end{property}

\begin{proof}
	Suppose $\sigma < \alpha$. Because every FP number $x_{i}$ satisfies 
	$x_{i} \in \alpha\mathbb{Z}$ due to Property~\ref{prop:fp-bin-factor}, the 
	assumption $|x_{i}| \le \sigma$ implies $\forall_{1\le i \le n} x_{i} = 0$. 
	Thus, $|\fl(\Sigma_{i=1}^{n} x_{i})| \le n\sigma$ and 
	$|\Sigma_{i=1}^{n}x_{i} - \fl(\Sigma_{i=1}^{n} x_{i})| < n(n-1)u\sigma$ 
	trivially hold when $\sigma < \alpha$. We henceforth assume $\sigma \ge 
	\alpha$. If $\sigma \ge \alpha$, then $\sigma \in \alpha\mathbb{Z}$ and  
	$\sigma \in \max(\sigma, \alpha)\mathbb{Z}$ since both $\sigma$ and 
	$\alpha$ are integer powers of two.
	The condition $n \cdot u \le 1$ (\ie, $n \le u^{-1}$) in turn 
	induces $n \sigma \le u^{-1}\sigma$. By Property~\ref{prop:fp-exact}, 
	$\sigma \in \max(\sigma, \alpha)\mathbb{Z}$ and $n \sigma \le u^{-1}\sigma$ 
	ensure $n \sigma \in \mathbb{F}$. Using $n\sigma \in \mathbb{F}$, we prove 
	$|\fl(\Sigma_{i=1}^{n} x_{i})| \le n\sigma$ and $|\Sigma_{i=1}^{n} x_{i} - 
	\fl(\Sigma_{i=1}^{n} x_{i})| < n(n-1)u\sigma$ via induction.
	\begin{equation*}\label{prop:sm-faith-sum-1}
		\sigma = \ufp(\sigma), \forall_{1 \le i \le n}, |x_{i}| \le \sigma, 
		\ \text{and} \ n \cdot u \le 1 \Rightarrow
		|\fl(\Sigma_{i=1}^{n} x_{i})| \le n\sigma \tag{\ref{prop:fp-faith-sum}.1}
	\end{equation*}

	Base case: For the base case, we prove (\ref{prop:sm-faith-sum-1}) for 
	$n = 2$: $|\fl(\Sigma_{i=1}^{2}x_{i})| = |x_{1} \oplus x_{2}|\le2\sigma$.
	If $|x_{1}| \le \sigma$ and $|x_{2}| \le \sigma$, then  
	$|x_{1} + x_{2}| \le |x_{1}| + |x_{2}| \le 2\sigma$.
	Since $2\sigma \in \mathbb{F}$ and $x_{1}\oplus x_{2}$ is a faithful 
	rounding of $x_{1}+x_{2}$, $|x_{1} + x_{2}| \le 2\sigma$ derives 
	$|x_{1} \oplus x_{2}| \le 2\sigma$ via Property~\ref{prop:faith-bounds}.
	
	Inductive case: Let $x_{k}$ and $s_{k}$ denote the last addend and 
	$\fl(\Sigma_{i \neq k}^{n}x_{i})$ respectively. As such, 
	$\fl(\Sigma_{i=1}^{n}x_{i}) = s_{k} \oplus x_{k}$. 
	For the inductive hypothesis we assume $|s_{k}| \le (n-1)\sigma$. Given 
	$|x_{k}| \le \sigma$, the inductive hypothesis induces 
	$|s_{k} + x_{k}| \le |s_{k}| + |x_{k}| \le n\sigma$. 
	Because $\fl(\Sigma_{i=1}^{n}x_{i}) = s_{k} \oplus x_{k}$ is a 
	faithful rounding of $s_{k} + x_{k}$, $|s_{k} + x_{k}| \le n\sigma$ in 
	conjunction with Property~\ref{prop:faith-bounds} guarantees  
	$|\fl(\Sigma_{i=1}^{n}x_{i})| \le n\sigma$.
	\begin{equation*}\label{prop:sm-faith-sum-2}
		\sigma = \ufp(\sigma), \forall_{1 \le i \le n}, |x_{i}| \le \sigma, 
		\ \text{and} \ n \cdot u \le 1 \Rightarrow
		|\Sigma_{i=1}^{n} x_{i} - \fl(\Sigma_{i=1}^{n} x_{i})| < n(n-1)
		u\sigma \tag{\ref{prop:fp-faith-sum}.2}
	\end{equation*}

	Base case: For the base case, we prove (\ref{prop:sm-faith-sum-2}) for 
	$n = 2$: $|x_{1}+x_{2} - (x_{1} \oplus x_{2})| < 2u\sigma$. 
	From the assumption $|x_{1}|, |x_{2}| \le \sigma$, we derive 
	$|x_{1} + x_{2}| \le |x_{1}| + |x_{2}| \le 2\sigma$.
	If $|x_{1} + x_{2}| = 2\sigma$, then $2\sigma \in \mathbb{F}$ necessitates  
	$x_{1} \oplus x_{2} = 2\sigma$. It then follows that 
	$|x_{1}+x_{2} - (x_{1}\oplus x_{2})| = 0 < 2u\sigma$. 
	Since $0 \in \F$, $x_{1}+x_{2} = 0$ also implies 
	$x_{1} \oplus x_{2} = x_{1}+x_{2}$ and $|x_{1}+x_{2} - (x_{1}\oplus x_{2})| = 
	0 < 2u\sigma$.
	If $0 < |x_{1} + x_{2}| < 2\sigma$, then $\ufp(x_{1} + x_{2}) < 2\sigma$ 
	due to Property~\ref{prop:ufp-mag-bound}. Because $2\sigma$ is an integer 
	power of two, $\ufp(x_{1} + x_{2}) < 2\sigma$ implies $2\ufp(x_{1} + x_{2}) 
	\le 2\sigma$. Given $2\ufp(x_{1} + x_{2}) \le 2\sigma$, 
	Property~\ref{prop:fp-add-err-ufp} subsequently ensures $|x_{1} + x_{2} - 
	(x_{1} \oplus x_{2})| < 2u\cdot\ufp(x_{1} + x_{2}) \le 2u\sigma$. 

	Inductive case: Let $x_{k}$ and $s_{k}$ denote the last addend and 
	$\fl(\Sigma_{i \neq k}^{n} x_{i})$ respectively 
	(\ie, $\fl(\Sigma_{i=1}^{n}x_{i}) = s_{k} \oplus x_{k}$).
	For the inductive hypothesis we assume 
	$|\Sigma_{i \neq k}^{n} x_{i} - s_{k}| < (n-1)(n-2)u\sigma$. 
	From (\ref{prop:sm-faith-sum-1}), we derive $|s_{k}| \le (n-1)\sigma$. 
	Given $|x_{k}| \le \sigma$, it follows that $|s_{k} + x_{k}| \le 
	|s_{k}| + |x_{k}| \le n\sigma$.
	If $|s_{k} + x_{k}| = n\sigma$, then $\fl(\Sigma_{i=1}^{n}x_{i}) 
	= s_{k} \oplus x_{k} = s_{k} + x_{k}$ since $n\sigma \in \mathbb{F}$.
	Subsequently, $|\Sigma_{i=1}^{n}x_{i} - \fl(\Sigma_{i=1}^{n}x_{i})| 
	\le |\Sigma_{i\neq k}^{n}x_{i} - s_{k}| \le (n-1)(n-2)u\sigma < 
	n(n-1)u\sigma$ as was to be shown. Since $0 \in \F$,
	we derive the same bound when $s_{k}+x_{k} = 0$.
	For the remaining cases we assume $0 < |s_{k} + x_{k}| < n\sigma$. 
	Due to Property~\ref{prop:ufp-mag-bound}, 
	$|s_{k} + x_{k}| < n\sigma$ induces $\ufp(s_{k}+x_{k}) < n\sigma$. 
	Because $\ufp(s_{k}+x_{k})$ and $\sigma$ are integer powers of two and 
	$n > 2$, it must be the case that $\ufp(s_{k}+x_{k}) \le (n-1)\sigma$. 
	From $\ufp(s_{k}+x_{k}) \le (n-1)\sigma$ and the inductive hypothesis 
	$|\Sigma_{i \neq k}^{n} x_{i} - s_{k}| < (n-1)(n-2)u\sigma$, we derive the 
	expected bound for $|\Sigma_{i=1}^{n}x_{i} - \fl(\Sigma_{i=1}^{n} x_{i})|$ 
	as follows. 
	\begin{align*}
		|\Sigma_{i=1}^{n} x_{i} - \fl(\Sigma_{i=1}^{n} x_{i})| 
		&\le |s_{k}+x_{k} - \fl(\Sigma_{i=1}^{n} x_{i})| 
		+ |\Sigma_{i \neq k}^{n} x_{i}-s_{k}|\\
		&< 2u\cdot\ufp(s_{k}+x_{k})
		+ |\Sigma_{i \neq k}^{n}x_{i} - s_{k}|
		\ \ \ (\text{Property~\ref{prop:fp-add-err-ufp}})\\
		&< 2u\cdot\ufp(s_{k}+x_{k}) + (n-1)(n-2)u\sigma 
		\ \ \ (\text{Inductive hypothesis})\\
		&\le 2(n-1)u\sigma + (n-1)(n-2)u\sigma
		\ \ \ (\ufp(s_{k}+x_{k}) \le (n-1)\sigma)\\
		&= n(n-1)u\sigma
	\end{align*}
\end{proof}

\textbf{Properties of Round-to-Odd.}
Given our focus on \ro, we present properties of this rounding mode
most pertinent to our algorithms. First, we formally redefine \ro
rounding:

\begin{definition}\label{def:ro}
For $r \in \mathbb{R}$,
\begin{equation*}
  \ro(r) = \begin{cases}
    r &\text{if } r \in \F,\\
    \fsucc(r) &\text{if $\fsucc(r)$ has an odd significand},\\
    \fpred(r) &\text{otherwise}
  \end{cases}
\end{equation*}
\end{definition}

For any real $r \not \in \F$, $\fpred(r)$ and $\fsucc(r)$ are
consecutive numbers in $\F$.  Therefore, $\fsucc(r)$ having an
\textit{odd} significand (\ie, $\fsucc(r) = M_{\fsucc(r)} \times
2^{E_{\fsucc(r)}-p+1}$ such that $M_{\fsucc(r)}$ is an odd integer)
implies that $\fpred(r)$ has an \textit{even} significand, and vice
versa. Hence, $\ro$ enforces faithfulness by rounding any real $r \not
\in \F$ to its neighbor with an odd significand. In essence, $\ro$
performs rounding based on the \textit{parity} of FP numbers. Despite
not possessing round-to-nearest properties, $\ro$ is thus similar to
$\rne$ in that it can induce both positive and negative rounding
errors $\delta = r - \ro(r)$ for both positive and negative $r \in
\mathbb{R}$. Contraposition on Definition~\ref{def:ro} derives the
following property.

\begin{property}\label{prop:ro-even}
  Let $r \in \mathbb{R}$ and $x = \ro(r)$.
  If $x$ has an even significand, then $r \in \F$ and $r = x$. 
\end{property}

Due to Property~\ref{prop:faith-pred-succ}, Definition~\ref{def:ro} also 
induces the following rule for determining whether $x \in \F$ is the 
correct rounding of a real $r$ under $\ro$.

\begin{property}\label{prop:ro-pred-succ}
  Let $r \in \mathbb{R}$ and $x \in \F$. 
  If $\fpred(x) < r < \fsucc(x)$ and $x$ has an odd significand, then $x = \ro(r)$.
\end{property}

If $p \ge 2$ for $\F$, all integer 
powers of two in $\F$ that are greater than $\alpha$ have even 
significands. Due to the sign-based symmetry, the same property 
holds for the negatives of these numbers. Combined with the definition of 
$\ro$, these properties ensure $\ro(r)$ maintains the binary exponent of the 
corresponding $r \in \mathbb{R}$. In other words, $\ro$ never rounds across 
binades. Furthermore, $\alpha$ has an odd significand while its two 
FP neighbors $0$ and $2\alpha$ have even significands. Due to 
Property~\ref{prop:ro-pred-succ}, \ro thus rounds all $r \in \mathbb{R}$ 
such that $0 < |r| < 2\alpha$ to $\sign(r)\cdot\alpha$, which subsequently 
ensures $\ro$ never rounds non-zero reals to $0$.

\begin{property}\label{prop:ro-ufp}
    Let $r \in \mathbb{R}$ and $x \in \F$. 
    If $|r| \ge \alpha$ and $x = \ro(r)$, then $\ufp(x) = \ufp(r)$.
\end{property}

\begin{property}\label{prop:ro-underflow}
    Let $r \in \mathbb{R}$ and $x \in \F$. If $0 < |r| < 2\alpha$ and $x = \ro(r)$, then $|x| = \alpha$.
\end{property}

\subsection{Error-Free Transformations for Scalar Addition and Multiplication}
\label{sec:scalar-eft}

\begin{figure}[t]
  \small
  \begin{subfigure}[b]{0.3\textwidth}\centering
    \begin{align*}
    \texttt{\small Tw}&\texttt{\small oProd}(a, b)\text{\small :}\\
      &x = a \otimes b\\
      &y = \text{fma}(a, b, -x) \\
      &\text{\small return } x, y
    \end{align*}
    \caption{\centering}
    \label{fig:tp-supp}
  \end{subfigure}
  \begin{subfigure}[b]{0.3\textwidth}\centering
    \begin{align*}
    \texttt{\small Fas}&\texttt{\small tTwoSum}(a, b)\text{\small :}\\
      &x = a \oplus b\\
      &z = x \ominus a\\
      &y = b \ominus z\\
      &\text{\small return } x, y
    \end{align*}
    \caption{\centering}
    \label{fig:fts-supp}
  \end{subfigure}
  \begin{subfigure}[b]{0.3\textwidth}\centering
    \begin{align*}
    \texttt{\small Ext}&\texttt{\small ractScalar}(\sigma, x)\text{\small :}\\
      &\sigma' = \sigma \oplus x\\
      &x^{(1)} = \sigma' \ominus \sigma\\
      &x^{(2)} = x \ominus x^{(1)}\\
      &\text{\small return } x^{(1)}, x^{(2)}
    \end{align*}
    \caption{\centering}
    \label{fig:es-supp}
  \end{subfigure}
  \caption{
  (a) The \tp algorithm. Fused multiply-add ($\text{fma}$) performs both 
  multiplication and addition with one instance of rounding 
  (\ie, $y = \circ(a \times b - x)$). If the rounding error 
  $\delta = a \times b - x$ incurred by the first operation is exactly 
  representable in $\F$, \tp guarantees $x + y = a \times b$.
  (b) The \fts algorithm. If the rounding error 
  $\delta = a + b - x$ incurred by the first operation is exactly 
  representable in $\F$ and the second operation is exact 
  (\ie, $z = x \ominus a = x- a$), \fts guarantees $x + y = a + b$.
  (c) The \es algorithm. If $|x| \le \sigma$ and all operations are performed 
  using round-to-nearest, \es guarantees $x = x^{(1)} + x^{(2)}$.
  }
\end{figure}

\textbf{EFT for FP Multiplication using TwoProd.} Our dot product
algorithm requires handling the intermediate rounding errors emanating
from pairwise products and their summation. For the pairwise products,
we apply \tp (see Figure~\ref{fig:tp-supp}).  Given two operands $a, b
\in \F$, \tp produces two outputs: $x$, the FP product $\circ(a \times
b)$ under the rounding mode $\circ$, and $y$, an approximation of the
associated rounding error $\delta = a \times b - x$. Through
Lemma~\ref{lemma:tp-eft-sup}, we establish the conditions under which \tp
is an EFT for FP multiplication (\ie, $x, y \coloneq \tp(a, b)$
satisfies $x + y = a \times b$). Lemma~\ref{lemma:tp-eft-sup} corresponds to 
Lemma~\ref{lemma:tp-eft} in the main paper.

\begin{lemma}\label{lemma:tp-eft-sup}
Let $a, b \in \F$ and $\circ \in \faith$.  Let $x = \circ(a \times b)$
and $y = \circ(a \times b - x)$.  If $a \times b \in
\alpha\mathbb{Z}$, then $x + y = a \times b$.
\end{lemma}

\begin{proof}
    Let $\delta = a \times b - x$. Given $y = \circ(a \times b - x) = 
    \circ(\delta)$ is a faithful rounding of $\delta$, proving 
    $\delta \in \F$ is sufficient to establish $y = \delta$ and 
    $x + y = a \times b$. If $a = 0$ or $b = 0$, then $\circ(a \times b) = 
    a \times b = 0$ and $\delta = 0 \in \F$. We thus disregard 
    such cases. We prove that $\delta \in \F$ by analyzing 
    two cases: $|a \times b| \le 2^{E_{min}+1}$ and $|a \times b| 
    > 2^{E_{min}+1}$. 

    \textbf{Case 1: \bm{$|a \times b| \le 2^{E_{min}+1}}$.} Given 
    $\alpha = 2^{E_{min} -p + 1} = u \cdot 2^{E_{min}+1}$, it follows that 
    $2^{E_{min} + 1} = u^{-1}\alpha$. Therefore, 
    $|a \times b| \le 2^{E_{min}+1}$ implies $|a \times b|
    \le u^{-1}\alpha$. By Property~\ref{prop:fp-exact},  $|a \times b|
    \le u^{-1}\alpha$ and the condition $a \times b \in \alpha\mathbb{Z}$ 
    ensure $a \times b \in \F$. Consequently, 
    $x = \circ(a \times b) = a \times b$ for $\circ \in \faith$. 
    Hence, $\delta = a \times b - x = 0 \in \F$.

    \textbf{Case 2: \bm{$|a \times b| > 2^{E_{min}+1}}$.} 
    Due to Property~\ref{prop:fp-bin-factor}, $a, b \in \F$ 
    satisfy $a \in 2u \cdot \ufp(a)\mathbb{Z}$ and 
    $b \in 2u \cdot \ufp(b)\mathbb{Z}$, which implies 
    $a \times b \in 4u^{2} \cdot \ufp(a)\ufp(b)\mathbb{Z}$. 
    The condition $a \times b \in \alpha\mathbb{Z}$ thus 
    guarantees $a \times b \in \max(4u^{2} \cdot \ufp(a)\ufp(b), 
    \alpha)\mathbb{Z}$. It then follows from 
    Property~\ref{prop:fp-mult-factor} that $x, \delta \in \max(4u^{2} \cdot 
    \ufp(a)\ufp(b), \alpha)\mathbb{Z}$. 
    When $|a \times b| > 2^{E_{min}+1}$, Definition~\ref{def:ufp-ulp} 
    derives $\ulp(a \times b) = 2u \cdot \ufp(a \times b)$.
    Property~\ref{prop:fp-mult-err} then induces $|\delta| = |a \times b - x| < 
    2u \cdot \ufp(a \times b) \le 4u \cdot \ufp(a)\ufp(b)$. 
    Because $\delta \in \max(4u^{2} \cdot \ufp(a)\ufp(b), 
    \alpha)\mathbb{Z}$ and $|\delta| < 4u \cdot \ufp(a)\ufp(b)$, 
    Property~\ref{prop:fp-exact} subsequently guarantees 
    $\delta \in \F$.
\end{proof}

\textbf{EFT for FP Addition using FastTwoSum.} \fts (see
Figure~\ref{fig:fts-supp}) produces two outputs: $x$, the FP sum
$\circ(a + b)$ under the rounding mode $\circ$, and $y$, an
approximation of the associated rounding error $\delta = a + b -
x$. As discussed in Section~\ref{sec:background}, two properties can
jointly ensure that \fts is an EFT for FP addition (\ie, $x + y =
a+b$). First, suppose $x - a$ is exactly representable in $\F$. Under
faithful rounding, \fts's second operation then satisfies $z = x -
a$. As a result, $y = \circ(b - z) = \circ(a + b - x)$, which is a
faithful rounding of $\delta = a + b - x$. Subsequently, the
additional condition that $\delta$ is exactly representable as an FP
number guarantees $y = \delta$ and $x + y = a + b$.

\begin{lemma}\label{lemma:fts-eft-cond}
Let $a, b \in \F$ and $\circ \in \faith$. 
Let $x = \circ(a + b)$, $z = \circ(x - a)$,  
$y = \circ(b - z)$, and $\delta = a + b - x$. If $x-a, \delta \in \F$,  
then $x + y = a + b$.
\end{lemma}

In their analysis of \fts, Jeannerod and Zimmermann establish that the
condition $a \in \ulp(b)\mathbb{Z}$ ensures $x - a \in \F$ for all
faithfully rounded sums $x =
\circ(a+b)$~\cite{jeannerod:fts-revisited:arith:2025}.  Dekker has
shown that if $x$ is the FP number \textit{nearest} to $a + b$ (\eg,
$x = \rne(a+b)$), the rounding error $\delta$ is exactly representable
in $\F$~\cite{dekker:fts:1971}. We summarize these findings through
Lemmas~\ref{lemma:fts-second-exact} and~\ref{lemma:fts-delta-exact}
below.  Lemmas~\ref{lemma:fts-eft-cond}
through~\ref{lemma:fts-delta-exact} derive the EFT guarantees for \fts
detailed in Lemma~\ref{lemma:fts-eft}.

\begin{lemma}\label{lemma:fts-second-exact}
Let $a, b \in \F$ and  $x = \circ(a + b)$ for $\circ \in \faith$. 
If $a \in \ulp(b)\mathbb{Z}$, then $x - a \in \F$.
\end{lemma}

\begin{lemma}\label{lemma:fts-delta-exact}
Let $a, b \in \F$. If $x = \rne(a + b)$, then 
$\delta = a + b - x \in \F$. 
\end{lemma}

\begin{lemma}\label{lemma:fts-eft}
Let $a, b \in \F$, $x = \rne(a + b)$, $z = \rne(x - a)$, and 
$y = \rne(b - z)$. If $a \in \ulp(b)\mathbb{Z}$, then 
$x + y = a + b$.
\end{lemma}

Unlike the EFT condition for \tp in Lemma~\ref{lemma:tp-eft-sup}, which is
applicable under all faithful rounding modes,
Lemma~\ref{lemma:fts-eft} only pertains to $\rne$ due to
Lemma~\ref{lemma:fts-delta-exact}. This is because the rounding error
$\delta$ is not guaranteed to be exactly representable when the
faithfully rounded sum is not the FP number \textit{nearest} to the
real sum~\cite{boldo:correcting-terms:arith:2003}. Specifically,
faithful rounding alone may be insufficient to ensure $\delta \in \F$
when the operands have a large difference in magnitudes.  For example,
consider the operands $a = 2^{p}$ and $b = 2^{-p}$, where the exponent
difference is twice the working precision $p$.  Under $\ro$, $s =
\ro(a + b) = 2^{p} + 2$. The corresponding rounding error $\delta =
a+b - s = 2^{-p} - 2$ is not exactly representable in $p$ bits, and
thus $\delta \not\in \F$. As evidenced by this example, ensuring
$\delta \in \F$ under non-round-to-nearest rounding modes requires
additional conditions.  For $\ro$, Linnainmaa has proven $\delta \in
\F$ \textit{if the larger magnitude operand has an odd
  significand}~\cite{linnainmaa:fp-analysis:1974}.  Utilizing this
property, Park \etal have shown that \fts is an EFT under $\ro$ if (i)
$a \in \ulp(b)\mathbb{Z}$ and (ii) $a$ has an odd
significand~\cite{park:odd-fts:2026}.

\begin{lemma}\label{lemma:fts-delta-exact-ro}
Let $a, b \in \F$ and $x = \ro(a+b)$. If $\max(|a|, |b|)$ 
has an odd significand, then $\delta = a + b - x \in \F$.
\end{lemma}

\begin{lemma}\label{lemma:fts-eft-ro}
Let $a, b \in \F$, $x = \ro(a + b)$, $z = \ro(x - a)$, and 
$y = \ro(b - z)$. If $a \in \ulp(b)\mathbb{Z}$ and $a$ has 
an odd significand, then $x + y = a + b$.
\end{lemma}

\subsection{Splitting Algorithms using FastTwoSum (\esro)}
\label{sec:sup-esro}

As an EFT for FP addition, \fts can enable FP splitting algorithms
that decompose a given FP number across multiple FP values. As
previously explained, $x - a \in \F$ ensures $z = x - a$ (see line 2
in Figure~\ref{fig:fts-supp}). Similarly, the representability of
$\delta = a+b-x$ as an FP number ensures $y = \delta = a + b - x$.  The
conditions that ensure \fts is an EFT thus also guarantee that $b = z
+ y$, where $z$ and $y$ correspond to $b$'s higher-order and 
lower-order bits respectively. Through its EFT guarantees, \fts can thus
decompose its second input $b$ across two FP values without any loss
of information.

\es is an FP splitting algorithm that applies \fts.  As shown in
Figure~\ref{fig:es-supp}, \es performs \fts on inputs $\sigma$ and $x$
where $\sigma$ is expected to be an integer power of two (\ie, $\sigma
= 2^{k}$ for some $k \in \mathbb{Z}$) such that $|x| \le \sigma$.
Given such conditions, $\sigma$ functions as a mask that captures the
\textit{higher-order bits of $x$} through the FP operations $\sigma' =
\sigma \oplus x$ and $x^{(1)} = \sigma' \ominus \sigma$.

In their original introduction of the algorithm, Rump \etal prove that \es 
performed under $\rne$ satisfies the following properties: 
(i) $x^{(1)} \in \frac{1}{2}\ulp(\sigma)\mathbb{Z}$ and 
(ii) $x = x^{(1)} + x^{(2)}$~\cite[Lemma 3.3]{rump:accsum-1:siam:2008}. If 
$x^{(1)} \neq 0$, the property $x^{(1)} \in \frac{1}{2}\ulp(\sigma)\mathbb{Z}$ 
indicates that the lower-order bits of $x^{(1)}$ corresponding to exponents 
smaller than $\frac{1}{2}\ulp(\sigma)$ must be zero. The number of effective 
bits in $x^{(1)}$, which is the available precision minus the number of 
trailing zeros in its significand, is therefore determined by the exponent of 
$\sigma$: a larger difference in exponents between $\sigma$ and $x$ reduces the 
number of effective bits in $x^{(1)}$. The second property 
$x = x^{(1)} + x^{(2)}$ indicates that \es is an EFT that achieves an 
\textit{exact splitting} of $x$. 
Hence, \es can extract the higher-order bits of $x$ (\ie, $x^{(1)}$) while 
computing its exact residual (\ie, $x^{(2)}$). These 
properties collectively indicate that $\sigma$ and its exponent can be 
configured to adjustably distribute $x$ across \es's outputs.

Under its original conditions, however, \es only guarantees 
$x = x^{(1)} + x^{(2)}$ under round-to-nearest rounding modes. 
This limitation stems from the properties of \fts.
The requirement that $|x| \le \sigma$ ensures $\ulp(x) \le \ulp(\sigma)$, 
which subsequently implies $\sigma \in \ulp(x)\mathbb{Z}$.
Due to Lemma~\ref{lemma:fts-second-exact}, it follows that 
$x^{(1)} = \sigma' \ominus \sigma = \sigma' - \sigma$ and  
$x^{(2)} = x \ominus x^{(1)} = \circ(x - x^{(1)}) = 
\circ(\sigma + x - \sigma')$. For $x^{(2)}$ to satisfy 
$x^{(2)} = \sigma + x - \sigma' = x - x^{(1)}$, the 
rounding error $\delta = x + \sigma - \sigma' = x - x^{(1)}$ must be an element 
of $\F$. As previously noted, however, $\delta \in \F$ 
is not guaranteed under $\ro$ when $|x|$ is significantly smaller than $\sigma$.

Although the number of effective bits in $x^{(1)}$ is influenced by $\sigma$'s 
exponent, it is largely independent of $\sigma$'s significand. 
Naturally, the parity of $\sigma$'s significand does not restrict \es's 
splitting behavior. In an FP format with at least 2 bits of available 
precision, all integer powers of two greater than $\alpha$ have even 
significands while their FP successors have odd significands. 
If $\sigma$ is the successor of a power of two $2^{k}$ such that 
$\alpha < 2^{k}$ and $|x| \le 2^{k}$, $\sigma$ must have an 
odd significand while still satisfying $|x| \le \sigma$. 
Lemma~\ref{lemma:fts-delta-exact-ro} then ensures  
$\sigma + x - \sigma' \in \F$ for $\sigma' = 
\ro(\sigma+x)$. It then follows from Lemma~\ref{lemma:fts-eft-ro} that 
$\sigma + x = \sigma' + x^{(2)}$, which implies $x = \sigma' - \sigma + 
x^{(2)} = x^{(1)} + x^{(2)}$. 

Leveraging the properties observed for $\ro$, Park~\etal establish that \es 
under $\ro$ is an EFT if $\sigma$ is an FP successor of an appropriate 
power of two~\cite[Theorem 4]{park:odd-fts:2026}. We henceforth refer to the 
version of \es that applies \ro operations using the additional conditions on 
$\sigma$ as \esro (see Algorithm~\ref{alg:esvro}). We summarize Park~\etal's 
findings on \esro in Lemma~\ref{lemma:esro-1}.

\begin{lemma}\label{lemma:esro-1}
Let $\sigma, x \in \F$, $\sigma' = \ro(\sigma + x)$, 
$x^{(1)} = \ro(\sigma' - \sigma)$, and $x^{(2)} = \ro(x - x^{(1)})$. Suppose 
the following conditions hold.

\begin{itemize}
    \item $k \in \mathbb{Z}$ such that $2^{k} > \alpha$
    \item $\sigma = \fsucc(2^{k})$
    \item $|x| \le 2^{k}$
\end{itemize}

Then, $x = x^{(1)} + x^{(2)}$ and $x^{(1)} \in 
\frac{1}{2}\ulp(\sigma)\mathbb{Z}$.
\end{lemma}

Lemma~\ref{lemma:esro-1} signifies that an odd $\sigma$ value sufficiently 
larger than $x$ can ensure \esro performs an exact splitting. Notably, 
Lemma~\ref{lemma:esro-1} does not enforce a \textit{lower bound} on $x$:
\esro remains an EFT even when $\sigma$ is significantly larger than $|x|$.
We later leverage this property in Section~\ref{sec:vector-eft} 
to develop an EFT for FP summation under $\ro$.

In addition to the properties in Lemma~\ref{lemma:esro-1}, \esro can 
provide additional guarantees for its outputs by further restricting  
$\sigma$. Specifically, if $\sigma$ has a strictly larger exponent than $x$, 
the exponent difference between $\sigma$ and $x^{(1)}$ will be bounded by the 
exponent difference between $\sigma$ and $x$. The same condition also 
guarantees that $x^{(2)}$ has a magnitude strictly less 
than $\ulp(\sigma)$. 

\begin{lemma}\label{lemma:esro-2}
Let $\sigma, x \in \F$, $\sigma' = \ro(\sigma + x)$, 
$x^{(1)} = \ro(\sigma' - \sigma)$, and $x^{(2)} = \ro(x - x^{(1)})$. Suppose 
the following conditions hold.

\begin{itemize}
    \item $k \in \mathbb{Z}$ such that $2^{k} > \alpha$
    \item $\sigma = \fsucc(2^{k})$
    \item $M \in \mathbb{Z}$ such that $M \ge 1$
    \item $|x| \le 2^{-M}\ufp(\sigma)$
\end{itemize}

Then, $|x^{(1)}| \le 2^{-M}\ufp(\sigma)$ and $|x^{(2)}| < \ulp(\sigma)$.
\end{lemma}

Prior to proving $|x^{(1)}| \le 2^{-M}\ufp(\sigma)$ and 
$|x^{(2)}| < \ulp(\sigma)$, we first establish the properties 
relevant to both proofs. When $p \ge 2$ (\ie, $\F$ has at least two bits of 
available precision) and $2^{k} > \alpha$ (\ie, $2^{k} \ge 2\alpha$), 
$\ufp(\cdot)$ and $\ulp(\cdot)$ as defined in Definition~\ref{def:ufp-ulp} 
ensure $\ulp(2^{k}) \le 2^{-1}\ufp(2^{k}) = 2^{k-1}$. 
Given $\sigma = \fsucc(2^{k}) = 2^{k} + \ulp(2^{k})$ 
(see Definition~\ref{def:pred-succ-fp}), $\ulp(2^{k}) \le 2^{k-1}$ induces 
$\sigma \le 2^{k} + 2^{k-1}$. Furthermore, $\sigma = \fsucc(2^{k})$ implies 
$\ufp(\sigma) = 2^{k}$ when $2^{k} > \alpha$. If $M \ge 1$, it then 
follows that $\sigma + 2^{-M}\ufp(\sigma) \le 2^{k} + 2^{k-1} + 2^{k-1} 
\le 2^{k+1} \le 2\ufp(\sigma)$.

The conditions $M \ge 1$ and $|x| \le 2^{-M}\ufp(\sigma)$ ensure 
$|x| < \sigma$, and by extension, $\ulp(x) \le \ulp(\sigma)$. 
Property~\ref{prop:fp-bin-factor} enforces $\sigma \in \ulp(\sigma)\mathbb{Z}$. 
Since both $\ulp(x)$ and $\ulp(\sigma)$ are integer powers of two, 
$\ulp(x) \le \ulp(\sigma)$ subsequently implies $\sigma \in \ulp(x)\mathbb{Z}$. 
Hence, $\sigma$ and $x$ satisfy the conditions of 
Lemma~\ref{lemma:fts-second-exact}, which guarantees that 
$\sigma' - \sigma \in \F$ and $x^{(1)} = \ro(\sigma' - \sigma) 
= \sigma' - \sigma$. Because $\sigma \in \ulp(x)\mathbb{Z}$ and $\sigma$ 
has an odd significand, Lemma~\ref{lemma:fts-eft-ro} in turn guarantees  
$\sigma + x = \sigma' + x^{(2)}$, or alternatively, $x^{(2)} = \sigma 
+ x - \sigma'$. We summarize below the properties derived thus far.

\begin{center}
    \begin{minipage}{.3\textwidth}
    \begin{equation*}
      \sigma + 2^{-M}\ufp(\sigma) \le 2\ufp(\sigma)
    \end{equation*}
    \end{minipage}
    \begin{minipage}{.3\textwidth}
    \begin{equation*}
      x^{(1)} = \ro(\sigma' - \sigma) = \sigma' - \sigma
    \end{equation*}
    \end{minipage}
\end{center}
\begin{center}
    \begin{equation*}
      x^{(2)} = \ro(x - x^{(1)}) =  
      \sigma + x - \sigma' 
    \end{equation*}
\end{center}

\begin{proof}[Proof of $|x^{(1)}| \le 2^{-M}\ufp(\sigma)$]
  First, we consider the case where $2^{-M}\ufp(\sigma) \ge
  \ulp(\sigma)$.  Because $\ulp(\sigma)$ and $2^{-M}\ufp(\sigma)$ are
  both integer powers of two, $2^{-M}\ufp(\sigma) \ge \ulp(\sigma)$
  implies $2^{-M}\ufp(\sigma) \in
  \ulp(\sigma)\mathbb{Z}$. Property~\ref{prop:fp-add-factor-2} then
  induces $\sigma \pm 2^{-M}\ufp(\sigma) \in \ulp(\sigma)\mathbb{Z}$.
  Since $\ulp(\sigma) \ge \alpha$ (see Definition~\ref{def:ufp-ulp}),
  it follows that $\ulp(\sigma) = \max(\ulp(\sigma), \alpha)$ and
  $\sigma \pm 2^{-M}\ufp(\sigma) \in \max(\ulp(\sigma),
  \alpha)\mathbb{Z}$.  Definition~\ref{def:ufp-ulp} also ensures
  $2\ufp(\sigma) \le u^{-1}\ulp(\sigma)$. As $\sigma \pm
  2^{-M}\ufp(\sigma) \le 2\ufp(\sigma) \le u^{-1}\ulp(\sigma)$,
  $\sigma \pm 2^{-M}\ufp(\sigma) \in \max(\ulp(\sigma),
  \alpha)\mathbb{Z}$ in conjunction with Property~\ref{prop:fp-exact}
  guarantees $\sigma \pm 2^{-M}\ufp(\sigma) \in \F$.
  \begin{align*}
    2^{-M}\ufp(\sigma) \ge \ulp(\sigma) 
    &\Rightarrow \sigma \pm 2^{-M}\ufp(\sigma) \in  
    \max(\ulp(\sigma), \alpha)\mathbb{Z} \ \text{ and } \ 
    \sigma \pm 2^{-M}\ufp(\sigma) \le u^{-1}\ulp(\sigma) \\
    &\Rightarrow \sigma \pm 2^{-M}\ufp(\sigma) \in \F
  \end{align*}

  The condition $|x| \le 2^{-M}\ufp(\sigma)$ induces 
  $\sigma - 2^{-M}\ufp(\sigma) \le \sigma +x \le \sigma + 2^{-M}\ufp(\sigma)$. 
  Because $\sigma'$ is a faithful rounding of $\sigma + x$ and 
  $\sigma \pm 2^{-M}\ufp(\sigma) \in \F$, Property~\ref{prop:faith-bounds} 
  produces $\sigma -2^{-M}\ufp(\sigma) \le \sigma' \le 
  \sigma + 2^{-M}\ufp(\sigma)$. Consequently, $|x^{(1)}| = |\sigma' - \sigma| 
  \le 2^{-M}\ufp(\sigma)$ as was to be shown. 

  Next, we consider the case where $2^{-M}\ufp(\sigma) < \ulp(\sigma)$.
  By Definition~\ref{def:pred-succ-fp}, $\fpred(\sigma) = 
  \sigma - \ulp(\sigma)$ and $\fsucc(\sigma) = \sigma +\ulp(\sigma)$. 
  The assumptions $|x|\le 2^{-M}\ufp(\sigma)$ and 
  $2^{-M}\ufp(\sigma) < \ulp(\sigma)$ thus imply 
  $\fpred(\sigma) < \sigma + x  < \fsucc(\sigma)$. 
  Because $\sigma$ has an odd significand, 
  Property~\ref{prop:ro-pred-succ} subsequently ensures 
  $\sigma' = \ro(\sigma + x) = \sigma$.
  It then follows that $x^{(1)} = \sigma' - \sigma = 0$ and 
  $|x^{(1)}| \le 2^{-M}\ufp(\sigma)$.
\end{proof}

\begin{proof}[Proof of $|x^{(2)}| < \ulp(\sigma)$]
  As $|x| < \sigma$, it follows that $|\sigma+x| = \sigma+x$.
  Given $\sigma + x \le \sigma + 2^{-M}\ufp(\sigma) \le 2\ufp(\sigma)$, 
  we first consider the case where $|\sigma + x| = \sigma+x = 2\ufp(\sigma)$. 
  Since $2\ufp(\sigma)$ is an integer power of two (\ie, representable with 
  one bit of precision), it immediately follows that $2\ufp(\sigma) \in 
  \F$. Hence, $\sigma + x = 2\ufp(\sigma)$ derives 
  $\sigma' = \ro(\sigma + x)  = \sigma + x$. Subsequently, 
  $|x^{(2)}| = |\sigma + x - \sigma'| = 0 < \ulp(\sigma)$. 
  If $|\sigma + x| = \sigma+x < 2\ufp(\sigma)$, 
  Property~\ref{prop:ufp-mag-bound} dictates that 
  $\ufp(\sigma + x) < 2\ufp(\sigma)$, which then derives 
  $\ufp(\sigma + x) \le \ufp(\sigma)$ and $\ulp(\sigma + x) \le \ulp(\sigma)$. 
  Because $\sigma' = \ro(\sigma + x)$ is a faithful rounding of $\sigma + x$, 
  Property~\ref{prop:fp-add-err-ufp} guarantees $|x^{(2)}| = |\sigma + x - \sigma'| 
  < \ulp(\sigma + x)$. The bounds $|x^{(2)}| < \ulp(\sigma + x)$ and 
  $\ulp(\sigma + x) \le \ulp(\sigma)$ collectively induce 
  $|x^{(2)}| < \ulp(\sigma)$.
\end{proof}

Lemma~\ref{lemma:esro-2} signifies that \esro can additionally bound 
its outputs $x^{(1)}$ and $x^{(2)}$ through $\sigma$. 
In Section~\ref{sec:vector-eft}, we apply Lemma~\ref{lemma:esro-2} 
to perform error-free summation over numbers extracted via \esro.

\subsection{Error-Free Transformations for Vector Summation (\evro)}
\label{sec:vector-eft}

Given a scalar mask $\sigma$ and an $n$-length FP vector $v$, \evro
(see Algorithm~\ref{alg:evro}) produces two outputs: (i) an FP scalar
$\tau$ and (ii) an $n$-length FP vector $v'$. Akin to \esro, \evro's
objective is twofold.  First, the output $\tau$ must capture the
\textit{sum of the higher-order bits of the larger magnitude elements
  in $v$}. Additionally, \evro's second output $v'$ must
\textit{exactly preserve the bits in the elements of $v$ not captured
  by $\tau$}. When $v'$ satisfies this expectation, \evro guarantees
an EFT in the form of $\Sigma_{i}v_{i} = \tau + \Sigma_{i}v'_{i}$.

\evro applies \esro element-wise to split each $v_{i} \in v$ across 
two scalars $q_{i}$ and $v'_{i}$ (see line 4). Through a properly configured 
$\sigma$, each invocation of \esro can perform an extraction while producing 
the exact residual (\ie, $v'_{i} = v_{i} - q_{i}$). Furthermore, \esro can 
enforce a bound on the magnitudes of the residuals 
(\eg, $|v'_{i}| < \ulp(\sigma)$). Through Lemma~\ref{lemma:ev-ro-1-sup}, we 
show that configuring $\sigma$ relative to the maximum magnitude in $v$ is 
sufficient to induce the desired behavior. Lemma~\ref{lemma:ev-ro-1-sup} 
corresponds to Lemma~\ref{lemma:evro-1} in the main paper.

\begin{lemma}\label{lemma:ev-ro-1-sup}
Let $v \in \F^{n}$ and $\sigma \in \F$.  
Let $\sigma'_{i} = \ro(\sigma + v_{i})$, $q_{i} = \ro(\sigma'_{i} - \sigma)$, 
and $v'_{i} = \ro(v_{i} - q_{i})$ for all $1 \le i \le n$.
Let $\tau^{(0)} = 0$ and $\tau^{(i)} = \ro(\tau^{(i-1)} + q_{i})$ 
for all $1 \le i \le n$. Suppose $\sigma$ and $v$ satisfy the following 
conditions.

\begin{itemize}
    \item $k \in \mathbb{Z}$ such that $2^{k} > \alpha$
    \item $\sigma = \fsucc(2^{k})$
    \item $M \in \mathbb{Z}$ such that $M \ge 1$
    \item $\max_{i}|v_{i}| \le 2^{-M}\ufp(\sigma)$
\end{itemize}

Then, $\forall_{i}, v_{i} = q_{i} + v'_{i}$ and $|v'_{i}| < \ulp(\sigma)$.
\end{lemma}

\begin{proof}
  If $\max_{i}|v_{i}| \le 2^{-M}\ufp(\sigma)$, then $\forall_{i}, 
  |v_{i}| \le 2^{-M}\ufp(\sigma)$. For every element $v_{i}$, 
  $\sigma$ thus satisfies the conditions in 
  Lemmas~\ref{lemma:esro-1} and~\ref{lemma:esro-2}, which induce 
  $\forall_{i}, v_{i} = q_{i} + v'_{i}$ and $|v'_{i}| < \ulp(\sigma)$ 
  respectively.
\end{proof}

When satisfying the conditions in Lemma~\ref{lemma:ev-ro-1-sup}, 
the element-wise $\esro$ operations generate  
two $n$-length vectors $q$ and $v'$ such that 
$\Sigma_{i}v_{i} = \Sigma_{i}q_{i} + \Sigma_{i}v'_{i}$. 
Through the \esro operations, \evro therefore achieves an exact \textit{FP 
vector splitting}.

\evro performs multiple iterations of \esro using a 
\textit{singular mask} $\sigma$. As a collection of \esro's first outputs, 
$q$ represents the higher-order bits of the larger magnitude elements in $v$.
For the smaller magnitude $v_{i} \in v$, however, it is possible that 
no bits are extracted (\ie, $q_{i} = 0$) and $v'_{i} = v_{i}$.
Due to the limitations of \fts under \ro 
discussed in the previous section, a mask with an even significand could not 
have ensured an EFT (\ie, $q_{i} = 0$ and $v'_{i} = v_{i}$) for elements 
with significantly smaller magnitudes than $\sigma$. If $\sigma$ is configured 
relative to $\max_{i}|v_{i}|$, an exact vector splitting under $\ro$ with a 
singular, even FP number $\sigma$ would not be possible when the elements in 
$v$ cover a wide exponent range (\eg, $\min_{i}|v_{i}| \ll \max_{i}|v_{i}|$). 
The oddness of $\sigma$ is therefore critical to ensuring the correctness of 
\evro without restricting the range of the input vector or 
assigning a separate mask to each element.

Using the $q_{i}$ values extracted from 
each element, \evro iteratively updates the running sum $\tau^{(i)}$ via 
FP addition under $\ro$ (see line 5). To ensure that the final sum 
$\tau = \tau^{(n)}$ satisfies $\Sigma_{i}v_{i} = \tau + \Sigma_{i}v'_{i}$, 
\evro must also enforce $\tau = \tau^{(n)} = \Sigma_{i}q_{i}$.
By extension, \evro requires every update to $\tau$ to 
be exact (\ie, $\forall_{i}, \tau^{(i)} = \ro(\tau^{(i-1)} + q_{i})
= \tau^{(i-1)} + q_{i}$). For this purpose, we once again apply the properties 
of \esro. Using Lemmas~\ref{lemma:esro-1} and~\ref{lemma:esro-2}, we 
establish the sufficient conditions for the 
invariant $\forall_{i}, \tau^{(i)} = \tau^{(i-1)} + q_{i}$. 
The resulting Lemma~\ref{lemma:ev-ro-2-sup} 
corresponds to Lemma~\ref{lemma:evro-2} in the main paper.

\begin{lemma}\label{lemma:ev-ro-2-sup}
Let $v \in \F^{n}$ and $\sigma \in \F$.  
Let $\sigma'_{i} = \ro(\sigma + v_{i})$, $q_{i} = \ro(\sigma'_{i} - \sigma)$, 
and $v'_{i} = \ro(v_{i} - q_{i})$ for all $1 \le i \le n$.
Let $\tau^{(0)} = 0$ and $\tau^{(i)} = \ro(\tau^{(i-1)} + q_{i})$ 
for all $1 \le i \le n$. Suppose $\sigma$ and $v$ satisfy the following 
conditions.

\begin{itemize}
    \item $k \in \mathbb{Z}$ such that $2^{k} > \alpha$
    \item $\sigma = \fsucc(2^{k})$
    \item $M \in \mathbb{Z}$ such that $M \ge 1$
    \item $\max_{i}|v_{i}| \le 2^{-M}\ufp(\sigma)$
    \item $n < 2^{M}$
\end{itemize}

Then, the following properties hold.

\begin{center}
\begin{minipage}{.4\linewidth}
\begin{equation}\label{prop:ev-ro-1}
	\forall_{1 \le i \le n}, \tau^{(i)} \in \frac{1}{2}\ulp(\sigma)\mathbb{Z} 
  \tag{\ref{lemma:ev-ro-2-sup}.1}
\end{equation}
\end{minipage}
\begin{minipage}{.5\linewidth}
\begin{equation}\label{prop:ev-ro-2}
  \forall_{1 \le i \le n}, \tau^{(i)} = \Sigma_{j=1}^{i}q_{j} 
  \tag{\ref{lemma:ev-ro-2-sup}.2}  
\end{equation}
\end{minipage}
\end{center}
\begin{center}
\begin{minipage}{.6\linewidth}
\begin{equation}\label{prop:ev-ro-3}
  \forall_{1 \le i \le n}, |\tau^{(i)}| \le i \cdot 2^{-M}\ufp(\sigma)
  < \ufp(\sigma) \tag{\ref{lemma:ev-ro-2-sup}.3} 
\end{equation}
\end{minipage}
\end{center}
\end{lemma}

\begin{proof}[Proof of (\ref{prop:ev-ro-1})]
  For all iterations $i$, $\sigma$ and $v_{i}$ satisfy the conditions of 
  Lemma~\ref{lemma:esro-1}, which guarantees 
  $\forall_{i}, q_{i} \in \frac{1}{2}\ulp(\sigma)\mathbb{Z}$. Since 
  $\tau^{(0)} = 0 \in \frac{1}{2}\ulp(\sigma)\mathbb{Z}$ and 
  $\tau^{(i)} = \ro(\tau^{(i-1)} + q_{i})$ is a faithful rounding of 
  $\tau^{(i-1)} + q_{i}$, Property~\ref{prop:fp-add-factor-2} subsequently 
  assures $\forall_{i}, \tau^{(i)} \in \frac{1}{2}\ulp(\sigma)\mathbb{Z}$.
\end{proof}

\begin{proof}[Proof of (\ref{prop:ev-ro-2}) and (\ref{prop:ev-ro-3})]
  We prove (\ref{prop:ev-ro-2}) and (\ref{prop:ev-ro-3}) via induction.

  \noindent Base case: By definition, $\tau^{(1)} = \ro(\tau^{(0)} + q_{1}) 
  = \ro(q_{1}) = q_{1}$. Because $q_{1}$ is the first output of 
  $\esro(\sigma, v_{1})$ and $|v_{1}| \le \max_{i} |v_{i}| \le 
  2^{-M}\ufp(\sigma)$, Lemma~\ref{lemma:esro-2} ensures 
  $|q_{1}| \le 2^{-M}\ufp(\sigma) < \ufp(\sigma)$. It then follows that 
  $|\tau^{(1)}| = |q_{1}| \le 2^{-M}\ufp(\sigma) < \ufp(\sigma)$.

  \noindent Inductive case: For the inductive hypothesis, we assume that 
  $\forall_{1 \le i \le n-1}, \tau^{(i)} = \Sigma_{j=1}^{i} q_{j}$ 
  and $|\tau^{(i)}| \le i \cdot 2^{-M}\ufp(\sigma) < \ufp(\sigma)$. 
  The latter assumption implies $|\tau^{(n-1)}| \le (n-1)\cdot 
  2^{-M}\ufp(\sigma)$. As $q_{n}$ is the first output of 
  $\esro(\sigma, v_{n})$, Lemma~\ref{lemma:esro-2} guarantees 
  $|q_{n}| \le 2^{-M}\ufp(\sigma)$. Therefore, 
  $|\tau^{(n-1)} + q_{n}| \le |\tau^{(n-1)}| + |q_{n}| \le 
  n \cdot 2^{-M}\ufp(\sigma)$. Given that $n < 2^{M}$, 
  it then follows that $|\tau^{(n-1)} + q_{n}| \le n \cdot 2^{-M}\ufp(\sigma)
  < \ufp(\sigma)$. Because $\ufp(\sigma) \le \frac{u^{-1}}{2}\ulp(\sigma)$, 
  we derive $|\tau^{(n-1)} + q_{n}| < \frac{u^{-1}}{2}\ulp(\sigma)$.
  
  Lemma~\ref{lemma:esro-1} ensures $q_{i} \in 
  \frac{1}{2}\ulp(\sigma)\mathbb{Z}$. Since $\tau^{(n-1)}$ 
  is also an integer multiple of $\frac{1}{2}\ulp(\sigma)$ 
  (see (\ref{prop:ev-ro-1})), Property~\ref{prop:fp-add-factor-2} 
  guarantees $\tau^{(n-1)} + q_{n} \in \frac{1}{2}\ulp(\sigma)\mathbb{Z}$. 
  Since $\sigma \in \alpha\mathbb{Z}$ and $\forall_{i}, v_{i} \in 
  \alpha\mathbb{Z}$ (see Property~\ref{prop:fp-bin-factor}), 
  Property~\ref{prop:fp-add-factor-2} also ensures $q_{n} \in \alpha\mathbb{Z}$ 
  and $\forall_{i}, \tau^{(i)} \in \alpha\mathbb{Z}$. Hence, 
  $\tau^{(n-1)} + q_{n} \in \frac{1}{2}\ulp(\sigma)\mathbb{Z}$ naturally 
  implies $\tau^{(n-1)} + q_{n} \in 
  \max(\frac{1}{2}\ulp(\sigma), \alpha)\mathbb{Z}$.
  Due to Property~\ref{prop:fp-exact}, $\tau^{(n-1)} + q_{n} \in 
  \max(\frac{1}{2}\ulp(\sigma), \alpha)\mathbb{Z}$ and the previously derived 
  bound $|\tau^{(n-1)} + q_{n}| < \frac{u^{-1}}{2}\ulp(\sigma)$ 
  collectively derive $\tau^{(n-1)} + q_{n} \in \F$.
  As $\tau^{(n)} = \ro(\tau^{(n-1)} + q_{n})$ is a faithful rounding of 
  $\tau^{(n-1)} + q_{n}$, it immediately follows that 
  $\tau^{(n)} = \tau^{(n-1)} + q_{n}$.
    \begin{align*}
      &\tau^{(n-1)} + q_{n} \in \max(\frac{1}{2}\ulp(\sigma), \alpha)\mathbb{Z}
      \ \text{and} \ 
      |\tau^{(n-1)} + q_{n}| < \frac{u^{-1}}{2}\ulp(\sigma) \\
      &\Rightarrow \tau^{(n-1)} + q_{n} \in \F \ 
      (\text{see Property~\ref{prop:fp-exact}})\\ &\Rightarrow \tau^{(n)} = 
      \ro(\tau^{(n-1)} + q_{n}) = \tau^{(n-1)} + q_{n}
    \end{align*}
  
  The inductive hypothesis $\forall_{1 \le i \le n-1}, 
  \tau^{(i)} = \Sigma_{j=1}^{i} q_{j}$ derives $\tau^{(n)} =  
  \tau^{(n-1)} + q_{n} = \Sigma_{i=1}^{n-1}q_{i} + q_{n} = 
  \Sigma_{i=1}^{n}q_{i}$ as was to be shown for (\ref{prop:ev-ro-2}).
  Lastly, since $|\tau^{(n-1)} + q_{n}| \le n \cdot 2^{-M}\ufp(\sigma)
  < \ufp(\sigma)$, we conclude $|\tau^{(n)}| = |\tau^{(n-1)} + q_{n}| 
  \le n \cdot 2^{-M}\ufp(\sigma) < \ufp(\sigma)$ in accordance 
  with (\ref{prop:ev-ro-3}). 
\end{proof}

We apply Lemmas~\ref{lemma:ev-ro-1-sup} and~\ref{lemma:ev-ro-2-sup} to 
establish that $\evro(\sigma, v)$ achieves the desired transformation 
$\Sigma_{i}v_{i} = \tau + \Sigma_{i}v'_{i}$ while guaranteeing additional 
bounds on $\tau$ and $\max_{i}|v'_{i}|$. The following theorem 
corresponds to Theorem~\ref{theorem:ev-ro} in the main paper. 

\begin{theorem}\label{theorem:ev-ro-sup}
Let $v \in \F^{n}$ and $\sigma \in \F$. Suppose $\sigma$ and $v$ satisfy the 
following conditions.

\begin{itemize}
    \item $k \in \mathbb{Z}$ such that $2^{k} > \alpha$
    \item $\sigma = \fsucc(2^{k})$
    \item $M \in \mathbb{Z}$ such that $M \ge 1$
    \item $\max_{i}|v_{i}| \le 2^{-M}\ufp(\sigma)$
    \item $n < 2^{M}$
\end{itemize}

If $\tau, v' = \evro(\sigma, v)$, then $\tau$ and $v'$ satisfy the following 
properties.

\begin{center}
\begin{minipage}{.45\linewidth}
\begin{equation}\label{prop:ev-ro-4}
	\max_{i}|v'_{i}| < \ulp(\sigma) 
  \tag{\ref{theorem:ev-ro-sup}.1}
\end{equation}
\end{minipage}
\begin{minipage}{.45\linewidth}
\begin{equation}\label{prop:ev-ro-5}
  \tau \in \frac{1}{2}\ulp(\sigma)\mathbb{Z}
  \tag{\ref{theorem:ev-ro-sup}.2}
\end{equation}
\end{minipage}
\end{center}
\begin{center}
\begin{minipage}{.45\linewidth}
\begin{equation}\label{prop:ev-ro-6}
  |\tau| \le n \cdot 2^{-M}\ufp(\sigma) < \ufp(\sigma)
  \tag{\ref{theorem:ev-ro-sup}.3}
\end{equation}
\end{minipage}
\begin{minipage}{.45\linewidth}
\begin{equation}\label{prop:ev-ro-7}
  \Sigma_{i}v_{i} = \tau + \Sigma_{i}v'_{i}
  \tag{\ref{theorem:ev-ro-sup}.4}
\end{equation}
\end{minipage}
\end{center}
\end{theorem}

\begin{proof} 
As $\sigma$ and $v$ satisfy the conditions of Lemma~\ref{lemma:ev-ro-1-sup}, 
it follows that $\max_{i}|v'_{i}| < \ulp(\sigma)$. 
Similarly, Lemma~\ref{lemma:ev-ro-2-sup} ensures 
$\tau \in \frac{1}{2}\ulp(\sigma)\mathbb{Z}$ 
and $|\tau| \le n \cdot 2^{-M}\ufp(\sigma) < \ufp(\sigma)$.
Lemmas~\ref{lemma:ev-ro-1-sup} and~\ref{lemma:ev-ro-2-sup} induce   
$\forall_{i}, v_{i} = q_{i} + v'_{i}$ and $\tau = \Sigma_{i}q_{i}$ 
respectively, which implies $\Sigma_{i}v_{i} = 
\Sigma_{i} q_{i} + \Sigma_{i}v'_{i} = \tau + \Sigma_{i}v'_{i}$.
\end{proof}

$\evro(\sigma, v)$'s first output $\tau$ is the exact sum over $q$, which 
consists of the higher-order bits of the larger magnitude elements in $v$. 
Because the incremental updates to $\tau$ do not introduce any rounding error 
(see (\ref{prop:ev-ro-2}) in Lemma~\ref{lemma:ev-ro-2-sup}), 
$\evro(\sigma, v)$ is immune to catastrophic cancellation. In other words, 
any cancellation between the elements of $q$ is benign as it does not amplify 
any prior errors. Nevertheless, cancellation can still restrict $\tau$'s 
precision. When cancellation occurs during the summation over $q_{i}$, $\tau$ 
can have fewer effective bits than what is available under the working 
precision $p$. Therefore, $\tau$ is not guaranteed to be the correctly 
rounded result, or even a faithful rounding of $\Sigma_{i}v_{i}$. In fact, 
when all the elements in $q$ cancel each other, it is possible that 
$\tau = 0$ while $\Sigma_{i}v_{i} \neq 0$. A sum with sufficient 
precision subsequently requires the elements of $v'$, the residual bits in $v$ 
not included in $\tau$.

\subsection{Simulating \rne Addition With \ro Operations (\rorneadd)}
\label{sec:supp-rorneadd}

\begin{algorithm}
  \DontPrintSemicolon
  \caption{\small The \rorneadd algorithm, which computes $\rne(a+b)$
    for $a, b \in \F$ using \ro operations.}
    \label{alg:ro-rne-add}
    \SetKwProg{generate}{Function \emph{\rorneadd($a$, $b$)}}{}{end}
    \generate{}{
      $x = \ro(a + b)$\;
      $z = \ro(x - a)$\;
      $y = \ro(b - z)$\;
      $x' = \ro(x + 2y)$\;
      $x'' = x'$\;
      \If{$|x'| > |x|$}{
        \If{$x > 0$}{
          $x'' = \fsucc(x)$
        }
        \Else{
          $x'' = \fpred(x)$ 
        }
      }
      \ElseIf{$|x'| < |x|$}{
        \If{$x > 0$}{
          $x'' = \fpred(x)$
        }
        \Else{
          $x'' = \fsucc(x)$ 
        }
      }
      return $x''$
    }
\end{algorithm}

Both \transformro and \transformkro rely on \rne addition in select
steps. Since our setting assumes only \ro operations, we emulate \rne
addition using \rorneadd (see Algorithm~\ref{alg:ro-rne-add}). The
tighter error bound of \rne addition compared with \ro addition is
essential in establishing the error bounds of both algorithms. 

For a given real $r$, whether $\ro(r) \neq \rne(r)$ is
determinable by the rounding error $\delta = r - \ro(r)$. If $|\delta|
< \frac{1}{2}\ulp(r)$, then $\ro(r)$ is either $r$ itself (\ie, when
$r \in \F$ and $\delta = 0$) or the FP neighbor nearest to $r$, so
$\ro(r) = \rne(r)$. If $|\delta| \ge \frac{1}{2}\ulp(r)$, $\ro(r)$ is
either not the FP number nearest to $r$ (\ie, when $|\delta| >
\frac{1}{2}\ulp(r)$) or does not have an even significand (\ie, when
$|\delta| = \frac{1}{2}\ulp(r)$), and thus $\ro(r) \neq
\rne(r)$. Nevertheless, when $\ro(r) \neq \rne(r)$, faithful rounding
still ensures $\ro(r)$ and $\rne(r)$ are consecutive numbers in
$\F$. Whether $\rne(r) = \fpred(\ro(r))$ (\ie, $\rne(r) < r < \ro(r)$)
or $\rne(r) = \fsucc(\ro(r))$ (\ie, $\ro(r) < r < \rne(r)$) is then
contingent upon the sign of $\delta$. Distinguishing these cases
requires computing an approximation of $\delta$, which $\rorneadd$
accomplishes by performing $\fts$ (see lines 2 through 4 in
Algorithm~\ref{alg:ro-rne-add}). The following lemma asserts that
$\rorneadd$ appropriately handles FP addition error to emulate $\rne$
addition.

\begin{lemma}\label{lemma:ro-rne-add}
  Let $a, b \in \F$ and $x'' = \rorneadd(a, b)$.  If $a \in
  \ulp(b)\mathbb{Z}$, then $x'' = \rne(a+b)$.
\end{lemma}

\begin{proof} 
  Let $x = \ro(a+b)$, $z = \ro(x - a)$, and $y = \ro(b - z)$ as shown
  in Algorithm~\ref{alg:ro-rne-add}. Let $\delta = a+b - x$.  We
  define below $\rne(a+b)$ relative to $\ro(a+b)$ under various cases.
  \begin{equation*}\label{prop:ro-rne-add-case-1} 
    |\delta| < \frac{1}{2}\ulp(a+b) 
    \Rightarrow \rne(a+b) = x 
    \tag{\ref{lemma:ro-rne-add}.1}
  \end{equation*}
  \begin{equation*}\label{prop:ro-rne-add-case-2}
    |\delta| \ge \frac{1}{2}\ulp(a+b)  \ \text{ and } \ x < a+b
    \Rightarrow \rne(a+b) = \fsucc(x) 
    \tag{\ref{lemma:ro-rne-add}.2}
  \end{equation*}
  \begin{equation*}\label{prop:ro-rne-add-case-3}
    |\delta| \ge \frac{1}{2}\ulp(a+b) \ \text{ and } \ x > a+b
    \Rightarrow \rne(a+b) = \fpred(x) 
    \tag{\ref{lemma:ro-rne-add}.3}
  \end{equation*}

  By Lemma~\ref{lemma:fts-second-exact}, the condition 
  $a \in \ulp(b)\mathbb{Z}$ guarantees $z = x -a$, and thus 
  $y = \ro(a+b - x)$. Subsequently, $y$ is the $\ro$ 
  rounding of the rounding error $\delta$. Using  
  $y = \ro(\delta)$, we prove that $x''$ as defined in 
  Algorithm~\ref{alg:ro-rne-add} matches the definition of $\rne(a+b)$ for  
  all three cases detailed above.

  \noindent Case (\ref{prop:ro-rne-add-case-1}):
  We first show that if $\delta = 0$, which by default satisfies 
  $|\delta| < \frac{1}{2}\ulp(a+b)$, then $x'' = x$.
  Since $y = \ro(\delta)$, $\delta = 0$ implies $y = 0$. 
  It then follows that $x' = \ro(x + 2y) = \ro(x) = x$, 
  so $x'' = x' = x$. 
  
  If $|a+b| < 2^{E_{min}+1}$, it follows from Property~\ref{prop:fp-add-err-ufp} 
  that $|\delta| = |a+b - x| < \ulp(a+b) = \alpha$. 
  Properties~\ref{prop:fp-bin-factor} and~\ref{prop:fp-add-factor-2} 
  derive $\delta \in \alpha\mathbb{Z}$, which in conjunction with $|\delta| < 
  \alpha$ implies $\delta = 0$. Assuming $|\delta| < \frac{1}{2}\ulp(a+b)$, 
  $\ulp(a+b) = 2\alpha$ also derives $|\delta| < \alpha$, which as 
  previously noted implies $\delta = 0$ due to the property 
  $\delta \in \alpha\mathbb{Z}$. As both cases derive $\delta = 0$, 
  we conclude $x'' = x$ when $|a+b| < 2^{E_{min}+1}$ or $\ulp(a+b) = 2\alpha$.
  
  We henceforth assume for Case (\ref{prop:ro-rne-add-case-1}) that 
  $|a+b| \ge 2^{E_{min}+1}$, $\ulp(a+b) > 2\alpha$, 
  and $\delta \neq 0$. From $\ulp(a+b) > 2\alpha$, we derive 
  $\frac{1}{2}\ulp(a+b) \ge 2\alpha$. Since $\frac{1}{2}\ulp(a+b)$ is an 
  integer power of two greater than $\alpha$, it must be the case that (i) 
  $\frac{1}{2}\ulp(a+b) \in \F$ and (ii) $\frac{1}{2}\ulp(a+b)$ has an 
  \textit{even significand}. Therefore, 
  $|y| = |\ro(\delta)| = \frac{1}{2}\ulp(a+b)$ is possible if and only if 
  $|\delta| = \frac{1}{2}\ulp(a+b)$. As such, $|\delta| < 
  \frac{1}{2}\ulp(a+b)$ must imply $|y| < \frac{1}{2}\ulp(a+b)$. 
  
  By the contrapositive of Property~\ref{prop:ro-even}, $\delta \neq 0$ 
  requires that $x$ has an odd significand. Definition~\ref{def:pred-succ-fp} 
  then induces $\fpred(x) = x - \ulp(x)$ and $\fsucc(x) = x + \ulp(x)$.
  Given $|a+b| \ge 2^{E_{min} + 1}$, Property~\ref{prop:ro-ufp} also 
  ensures $\ulp(x) = \ulp(a+b)$.
  Collectively, $\fpred(x) = x - \ulp(x)$, $\fsucc(x) = x + \ulp(x)$, 
  $\ulp(x) = \ulp(a+b)$, and $|y| < \frac{1}{2}\ulp(a+b)$ derive 
  $\fpred(x) < x + 2y < \fsucc(x)$. Property~\ref{prop:ro-pred-succ} then 
  guarantees $x' = \ro(x+2y) = x$, thus $x'' = x' = x$ as was to be shown.

  For the remaining cases (\ref{prop:ro-rne-add-case-2}) and 
  (\ref{prop:ro-rne-add-case-3}) where $|\delta| \ge \frac{1}{2}\ulp(a+b)$, 
  we maintain the assumptions  $|a+b| \ge 2^{E_{min}+1}$ and $\delta \neq 0$ as 
  $|\delta| = |0| < \frac{1}{2}\ulp(a+b)$ otherwise. 
  We also assume the derivative properties of 
  $|a+b| \ge 2^{E_{min}+1}$ and $\delta \neq 0$, namely  
  $\fpred(x) = x - \ulp(x)$, $\fsucc(x) = x + \ulp(x)$, and 
  $\ulp(x) = \ulp(a+b)$.

  \noindent Case (\ref{prop:ro-rne-add-case-2}):
  If $|\delta| \ge \frac{1}{2}\ulp(a+b) = \frac{1}{2}\ulp(x)$, 
  $y =\ro(\delta)$ satisfies $|y| \ge \ufp(y) \ge \frac{1}{2}\ulp(x)$ 
  due to Property~\ref{prop:ro-ufp}.
  Given $\delta = a+b - x$, $x < a+b$ implies $\delta > 0$ and 
  $y = \ro(\delta) > 0$. Consequently, $|y| \ge \frac{1}{2}\ulp(x)$ derives  
  $x + 2y \ge \fsucc(x) = x + \ulp(x)$ and $x' = \ro(x+2y) \ge \fsucc(x)$. 
  If $x > 0$, then $|x'| > |x|$ and $x'' = \fsucc(x)$ (see line 9). 
  If $x < 0$, then $|x'| < |x|$, and it once again follows that 
  $x'' = \fsucc(x)$ (see line 20). Therefore, $x'' = \fsucc(x)$ as expected 
  when $|\delta| \ge \frac{1}{2}\ulp(a+b)$ and $x < a+b$.

  \noindent Case (\ref{prop:ro-rne-add-case-3}):
  The proof for Case (\ref{prop:ro-rne-add-case-3}) largely mirrors that 
  of Case (\ref{prop:ro-rne-add-case-2}).
  From $x > a+b$ we derive $\delta = a+b - x < 0$ and $y = \ro(\delta) < 0$, 
  which in conjunction with $|y| \ge \frac{1}{2}\ulp(x)$ imply $x + 2y \le 
  \fpred(x) = x - \ulp(x)$ and $x' = \ro(x+2y) \le \fpred(x)$. 
  If $x > 0$, then $|x'| < |x|$ and $x'' = \fpred(x)$ (see line 17). 
  If $x < 0$, then $|x'| > |x|$ and $x'' = \fpred(x)$ (see line 12). 
  Hence, $x'' = \fpred(x)$ as expected when $|\delta| \ge \frac{1}{2}
  \ulp(a+b)$ and $x > a+b$.
\end{proof}

\subsection{Intermediate Summation via Iterative Splitting (\transformro)}
\label{sec:sup-transformro}

Given an FP vector $v = v^{(0)}$ and an offset $\rho$, $\transformro(v,
\rho)$ (see Algorithm~\ref{alg:transform-ro-new}) returns two scalars
$\tau_{1}$ and $\tau_{2}$ as well as a vector $v' = v^{(m)}$ such that
$\rho + \Sigma_{i}v_{i} = \tau_{1} + \tau_{2} + \Sigma_{i}v'_{i}$.
When $\rho = 0$, $\transformro$ ensures $\Sigma_{i}v_{i} = \tau_{1} +
\tau_{2} + \Sigma_{i}v'_{i}$: an EFT of the sum over $v$. As its core
operation, $\transformro$ iteratively applies $\evro$ on a vector
$v^{(m-1)}$ and a scalar mask $\sigma_{m-1}$ (see line 12). Each
instance of $\evro$ produces a sum over the leading bits in the input
vector (\ie, $\tau^{(m)}$) and a new residual vector (\ie,
$v^{(m)}$). The residual vector then becomes the input vector
$v^{(m-1)}$ to the subsequent iteration (see lines 11-12). We
henceforth refer to $v^{(m-1)}$ as the running residual vector and its
corresponding $\sigma_{m-1}$ as the running mask.

Through the $m$ invocations of $\evro$, $\transformro$ produces a series of 
extracted sums $\tau^{(i)}$. If every instance of $\evro$ is an EFT
(\eg, $\forall_{1 \le i \le m}, \Sigma_{j=1}^{n}v^{(i-1)}_{j} = \tau^{(i)} + 
\Sigma_{j=1}^{n}v^{(i)}_{j}$), $\Sigma_{i=1}^{m}\tau^{(i)} = \Sigma_{i=1}^{m} 
\Sigma_{j=1}^{n}(v^{(i-1)}_{j} - v^{(i)}_{j})$ forms an $m$-term approximation 
of $\Sigma_{j}v_{j}$. Across the multiple invocations of $\evro$, 
$\transformro$ therefore effectively simulates \textit{$m$ times the working 
precision $p$}. $\transformro$ aggregates the series of extracted sums via FP 
addition using the running accumulator $t^{(m-1)}$ (see line 13), which is 
initialized to the offset $\rho$ (see line 9). 

$\transformro$ intermittently applies $\evro$ and updates its running
accumulator until (i) the running residual is a zero vector or (ii)
the latest update to the running accumulator may require more than
$p$ bits of precision. $\transformro$ evaluates these criteria through
the guards $\sigma_{m-1} < u^{-1}\alpha$ and $|t^{(m)}| \ge \ro(\phi
\times \sigma_{m-1})$ respectively (see line 14), where $\phi =
2^{2M+2}u$.  Both criteria signify that $\transformro$ has
sufficiently accounted for the cancellation between $\rho$ and the
higher-order bits in $v$ to ensure that $t^{(m-1)} + \tau^{(m)}$ is an
accurate approximation of $\rho + \Sigma_{i}v_{i}$. Through later
lemmas and theorems, we provide the conditions on $\phi$ that
guarantee the loop conditions enforce their expected behavior.

To achieve the desired transformations, $\transformro$ must ensure
that the running mask $\sigma_{m-1}$ is properly configured for each
invocation of $\evro$. Moreover, $\sigma_{m-1}$'s magnitude must
decrease consistently as it will otherwise be too large to extract any
bits from its corresponding residual vector; a static mask could cause
$v^{(m-1)}$ to saturate. For this purpose, $\transformro$ decreases
the exponent of the running mask at the end of each iteration (see
line 17).  Given the break condition $\sigma_{m-1} < u^{-1}\alpha$,
which enforces a minimum threshold for the mask, decreasing
$\sigma_{m-1}$ also ensures
termination. Lemma~\ref{lemma:transformro-inv-1-sup} provides the
conditions that guarantee that the running mask is monotonically
decreasing.

\begin{lemma}\label{lemma:transformro-inv-1-sup}
Let $v^{(0)} \in \F^{n}$, $\mu = \max_{i}|v^{(0)}_{i}|$, and 
$M = \lceil \log_{2}(n+2) \rceil$ for $n \ge 2$. 
Let $\sigma' = 2^{M + \lceil \log_{2}(\mu)\rceil}$ and 
$\sigma_{0} = \ro(\sigma' + \ro(2u \times \sigma'))$. 
Suppose \transformro enters its while loop at iteration $m \ge 2$. 
If $\phi \le 2^{2M+2}u \le 1$, then $\ufp(\sigma_{m-1}) < \ufp(\sigma_{m-2})$.
\end{lemma}
\begin{proof}
  We assume $m \ge 2$ (\ie, $\transformro$ completed at least one iteration of 
  its loop), which implies $\sigma_{m-1} = \ro(2^{M+1}u \times \sigma_{m-2})$ 
  (\ie, the running mask has been updated at least once).
  If $m \ge 2$, then $\sigma_{m-2} \ge u^{-1}\alpha$ as the loop would have 
  otherwise exited after the previous iteration. 
  Since $M = \lceil \log_{2}(n+2) \rceil$ for $n \ge 2$, 
  we derive $M \ge 2$ and $2^{M+1}u \times \sigma_{m-2} \ge 2^{3}\alpha$.
  By Property~\ref{prop:ro-ufp}, 
  $\sigma_{m-1} = \ro(2^{M+1}u \times \sigma_{m-2})$ then implies 
  $\ufp(\sigma_{m-1}) = \ufp(2^{M+1}u \times \sigma_{m-2}) 
  = 2^{M+1}u \cdot \ufp(\sigma_{m-2})$.
  The assumption $2^{2M+2}u \le 1$, which implies 
  $2^{M+1}u \le 2^{-M-1} \le 2^{-3}$ when $n \ge 2$, 
  then derives $\ufp(\sigma_{m-1}) \le 2^{-3}\ufp(\sigma_{m-2}) 
  < \ufp(\sigma_{m-2})$.
\end{proof}

In addition to decreasing the running mask, 
$\transformro$ must also ensure $\sigma_{m-1}$ satisfies   
the EFT conditions for $\evro$ (see Theorem~\ref{theorem:ev-ro-sup}) across all 
iterations: every $\sigma_{m-1}$ must have (i) an odd significand 
(\ie, $\sigma_{m-1}$ is a successor of an integer power of two) 
and (ii) a sufficiently larger exponent than $\max_{i}|v^{(m-1)}_{i}|$.

\begin{lemma}\label{lemma:transformro-inv-2-sup}
Let $v^{(0)} \in \F^{n}$, $\mu = \max_{i}|v^{(0)}_{i}|$, and 
$M = \lceil \log_{2}(n+2) \rceil$ for $n \ge 2$. 
Let $\sigma' = 2^{M + \lceil \log_{2}(\mu)\rceil}$ and 
$\sigma_{0} = \ro(\sigma' + \ro(2u \times \sigma'))$. 
Suppose \transformro enters its while loop at iteration $m \ge 1$. 
If $\phi \le 2^{2M+2}u \le 1$, then the following properties hold.

\begin{center}
\begin{minipage}{.35\linewidth}
\begin{equation}\label{prop:transform-ro-1}
  \ufp(\sigma_{0}) = \ufp(\sigma')
  \tag{\ref{lemma:transformro-inv-2-sup}.1}
\end{equation}
\end{minipage}
\begin{minipage}{.5\linewidth}
\begin{equation}\label{prop:transform-ro-2}
  \sigma_{0} = \fsucc(\sigma') < 2\ufp(\sigma')
  \tag{\ref{lemma:transformro-inv-2-sup}.2}
\end{equation}
\end{minipage}
\begin{minipage}{.35\linewidth}
\begin{equation}\label{prop:transform-ro-3}
	\ufp(\sigma_{m-1}) > \alpha 
  \tag{\ref{lemma:transformro-inv-2-sup}.3}
\end{equation}
\end{minipage}
\begin{minipage}{.5\linewidth}
\begin{equation}\label{prop:transform-ro-4}
  \sigma_{m-1} = \fsucc(\ufp(\sigma_{m-1})) < 2\ufp(\sigma_{m-1})
  \tag{\ref{lemma:transformro-inv-2-sup}.4}
\end{equation}
\end{minipage}
\end{center}
\begin{center}
\begin{minipage}{.45\linewidth}
\begin{equation}\label{prop:transform-ro-5}
  \max_{i}|v^{(m-1)}_{i}| \le 2^{-M}\ufp(\sigma_{m-1}) 
  \tag{\ref{lemma:transformro-inv-2-sup}.5}  
\end{equation}
\end{minipage}
\end{center}
\end{lemma}

\begin{proof}
Given the exit condition in line 4 of Algorithm~\ref{alg:transform-ro-new}, we 
only consider cases where $\mu = \max_{i}|v^{(0)}_{i}| \neq 0$ 
(\ie, $\mu = \max_{i}|v^{(0)}_{i}| \ge \alpha$). If $\mu \ge \alpha$, it follows that $\log_{2}(\mu) 
\ge E_{min} - p + 1$. By definition, $\sigma' = 2^{M+\lceil 
\log_{2}(\mu) \rceil}$ is an integer power of two and thus 
$\sigma' = \ufp(\sigma')$. Because $M = \lceil \log_{2}(n+2) \rceil$, $n 
\ge 2$ implies $M \ge 2$ and $\sigma' = \ufp(\sigma') = 
2^{M+\lceil \log_{2}(\mu) \rceil} \ge 2^{2 + E_{min}-p+1} \ge 4\alpha > \alpha$.
The condition $2^{2M+2}u \le 1$ also necessitates 
$u \le 2^{-2M-2} \le 2^{-6}$ (\ie, $\mathbb{F}$ must have precision $p \ge 6$).

If $\sigma' < 2^{E_{min}+1} = u^{-1}\cdot\alpha$, then $2u 
\cdot \sigma' < 2\alpha$ and $\ro(2u \cdot \sigma') = \alpha$ due to 
Property~\ref{prop:ro-underflow}, and thus $\sigma' + \ro(2u \cdot \sigma') 
= \sigma' + \alpha$. Because $\sigma' < u^{-1}\cdot \alpha$ implies 
$\sigma' \le \fpred(u^{-1}\cdot \alpha) = u^{-1}\cdot\alpha - 
\alpha$, we infer $\sigma' + \alpha \le u^{-1}\alpha$. 
Properties~\ref{prop:fp-bin-factor} and~\ref{prop:fp-add-factor-2} 
induce $\sigma' \in \alpha\mathbb{Z}$ and 
$\sigma' + \alpha \in \alpha\mathbb{Z}$. By Property~\ref{prop:fp-exact}, 
$\sigma' + \alpha \in \mathbb{F}$, so 
$\sigma_{0} = \ro(\sigma' + \ro(2u \times \sigma')) = \ro(\sigma' + \alpha) 
= \sigma' + \alpha$. Due to Definition~\ref{def:pred-succ-fp}, 
$\sigma' = \ufp(\sigma') < 2^{E_{min}+1}$ implies $\sigma_{0} = \fsucc(\sigma') 
= \fsucc(\ufp(\sigma')) < 2\ufp(\sigma')$ and $\ufp(\sigma_{0}) 
= \ufp(\sigma')$.

If $\sigma' \ge 2^{E_{min}+1} = u^{-1}\cdot\alpha$, then $2u 
\cdot \sigma' \ge 2\alpha$ and $\ro(2u \times \sigma') = 2u \cdot \sigma'$. 
Subsequently, $\sigma' + \ro(2u \times \sigma') 
= (1+2u)\sigma' < u^{-1}\ufp(\sigma')$.  
Since $(1+2u)\sigma' \in 2u \cdot \ufp(\sigma')\mathbb{Z}$ and 
$(1+2u)\sigma' < u^{-1}\ufp(\sigma')$, 
Property~\ref{prop:fp-exact} guarantees $\sigma_{0} = \ro(\sigma' + \ro(2u 
\cdot \sigma')) = \ro((1+2u)\sigma') = (1+2u)\sigma'$. 
From $\sigma' = \ufp(\sigma') \ge 2^{E_{min}+1}$, 
Definition~\ref{def:pred-succ-fp} derives  
$\sigma_{0} = \fsucc(\sigma') = \fsucc(\ufp(\sigma'))<2\ufp(\sigma')$  
and $\ufp(\sigma_{0}) = \ufp(\sigma')$. Therefore, 
(\ref{prop:transform-ro-1}) and (\ref{prop:transform-ro-2}) hold for all cases.

We prove the remaining properties via induction.

Base case ($m = 1$):  
From $\sigma' = \ufp(\sigma') > \alpha$, (\ref{prop:transform-ro-1}), 
and (\ref{prop:transform-ro-2}), we infer $\ufp(\sigma_{0}) > \alpha$ and 
$\sigma_{0} = \fsucc(\ufp(\sigma_{0})) < 2\ufp(\sigma_{0})$ as was to be shown 
for (\ref{prop:transform-ro-3}) and (\ref{prop:transform-ro-4}).
Because $\ufp(\sigma_{0}) = \ufp(\sigma') = 2^{M+\lceil \log_{2}(\mu) \rceil} 
\ge 2^{M}\mu$, it follows that $\mu = \max_{i}|v^{(0)}_{i}| 
\le 2^{-M}\ufp(\sigma_{0})$ as stated in (\ref{prop:transform-ro-5}).

Inductive case ($m \ge 2$): We assume 
$\ufp(\sigma_{m-2}) > \alpha$, $\sigma_{m-2} = \fsucc(\ufp(\sigma_{m-2})) 
< 2\ufp(\sigma_{m-2})$, and $\max_{i}|v^{(m-2)}_{i}| \le 
2^{-M}\ufp(\sigma_{m-2})$ as our inductive hypotheses.
Given $m \ge 2$ (\ie, $\transformro$ completed at least one iteration of its 
while loop), we also assume $\sigma_{m-2} > \ufp(\sigma_{m-2}) \ge u^{-1}\alpha 
= 2^{E_{min}+1}$ as the loop would have otherwise terminated at the previous 
iteration (see line 14). 

From $\ufp(\sigma_{m-2}) \ge u^{-1}\alpha$, 
the inductive hypothesis $\sigma_{m-2} = \fsucc(\ufp(\sigma_{m-2}))$, 
and Definition~\ref{def:pred-succ-fp}, we derive 
$\sigma_{m-2} = \ufp(\sigma_{m-2}) + 2u \cdot \ufp(\sigma_{m-2})$ and 
$2^{M+1}u \times \sigma_{m-2} = 2^{M+1}u \cdot \ufp(\sigma_{m-2}) 
+ 2^{M+2}u^{2} \cdot \ufp(\sigma_{m-2})$.
Because $2^{M} \ge 2^{2}$ when $n \ge 2$, $\ufp(\sigma_{m-2}) \ge u^{-1}\alpha$ 
also derives $2^{M+1}u \cdot \ufp(\sigma_{m-2}) \ge 2^{3}\alpha > \alpha$.
\begin{align*}
&\ufp(\sigma_{m-2}) \ge u^{-1}\alpha \ \text{and} \ \sigma_{m-2} = 
\fsucc(\ufp(\sigma_{m-2})) \\
&\Rightarrow \sigma_{m-2} = \ufp(\sigma_{m-2}) + 2u \cdot \ufp(\sigma_{m-2})\\ 
&\Rightarrow 2^{M+1}u \cdot \sigma_{m-2} = 2^{M+1}u \cdot \ufp(\sigma_{m-2}) 
+ 2^{M+2}u^{2} \cdot \ufp(\sigma_{m-2})
\tag{\ref{lemma:transformro-inv-2-sup}.6}
\end{align*}
\begin{align*}
\ufp(\sigma_{m-2}) \ge u^{-1}\alpha, 2^{M} = 2^{\lceil \log_{2}(n+2) \rceil}, 
\ \text{and} \ n \ge 2 \Rightarrow 2^{M+1}u \cdot \ufp(\sigma_{m-2}) > \alpha
\tag{\ref{lemma:transformro-inv-2-sup}.7}
\end{align*}

To prove (\ref{prop:transform-ro-3}) and (\ref{prop:transform-ro-4}), we 
consider the following cases: $2^{M+1}u \cdot \ufp(\sigma_{m-2}) \ge u^{-1}
\alpha$ and $2^{M+1}u \cdot \ufp(\sigma_{m-2}) < u^{-1}\alpha$.
If $2^{M+1}u \cdot \ufp(\sigma_{m-2}) \ge u^{-1}\alpha$, then 
$2^{M+1}u \cdot \sigma_{m-2} = 2^{M+1}u \cdot \ufp(\sigma_{m-2}) 
+ 2^{M+2}u^{2} \cdot \ufp(\sigma_{m-2}) = \fsucc(2^{M+1}u\cdot
\ufp(\sigma_{m-2}))$
by Definition~\ref{def:pred-succ-fp}. It then follows that 
$\ufp(\sigma_{m-1}) = 2^{M+1}u \cdot \ufp(\sigma_{m-2})$ and 
$\sigma_{m-1} = \ro(2^{M+1}u \cdot \sigma_{m-2}) 
= \fsucc(2^{M+1}u \cdot \ufp(\sigma_{m-2}))$.

If $2^{M+1}u \cdot \ufp(\sigma_{m-2}) < u^{-1}\alpha$, then 
$2^{M+2}u^{2} \cdot \ufp(\sigma_{m-2}) < 2\alpha$. 
It then follows that $2^{M+1}u \cdot \sigma_{m-2} 
= 2^{M+1}u \cdot \ufp(\sigma_{m-2}) + 2^{M+2}u^{2} \cdot \ufp(\sigma_{m-2})
< 2^{M+1}u \cdot \ufp(\sigma_{m-2}) + 2\alpha$. 
From $ 2^{M+1}u \cdot \sigma_{m-2} < 2^{M+1}u \cdot \ufp(\sigma_{m-2}) + 
2\alpha$ and Definition~\ref{def:pred-succ-fp}, we derive 
$\fpred(2^{M+1}u \cdot \ufp(\sigma_{m-2}) + \alpha) < 2^{M+1}u 
\cdot \sigma_{m-2} < \fsucc(2^{M+1}u \cdot \ufp(\sigma_{m-2}) + \alpha)$.
\begin{align*}
\fpred(2^{M+1}u \cdot \ufp(\sigma_{m-2}) + \alpha) 
&= 2^{M+1}u \cdot \ufp(\sigma_{m-2}) \\
&< 2^{M+1}u \cdot \sigma_{m-2} \\
&< 2^{M+1}u \cdot \ufp(\sigma_{m-2}) + 2\alpha \\ 
&= \fsucc(2^{M+1}u \cdot \ufp(\sigma_{m-2}) + \alpha)
\tag{\ref{lemma:transformro-inv-2-sup}.8}
\end{align*}

If $2^{M+1}u \cdot \ufp(\sigma_{m-2}) > \alpha$, 
$2^{M+1}u \cdot \ufp(\sigma_{m-2}) + \alpha$ has an odd significand. 
Property~\ref{prop:ro-pred-succ} thus induces $\sigma_{m-1} = 
\ro(2^{M+1}u \cdot \sigma_{m-2}) = 2^{M+1}u\cdot\ufp(\sigma_{m-2}) + \alpha$.
When $2^{M+1}u \cdot \ufp(\sigma_{m-2}) < u^{-1}\alpha$, 
$\sigma_{m-1} = 2^{M+1}u \cdot \ufp(\sigma_{m-2}) + \alpha$ also  
satisfies $\sigma_{m-1} = \fsucc(2^{M+1}u \cdot \ufp(\sigma_{m-2}))$ 
by Definition~\ref{def:pred-succ-fp}. Therefore, 
$\ufp(\sigma_{m-1}) = 2^{M+1}u \cdot \ufp(\sigma_{m-2})$ and
$\sigma_{m-1} = \fsucc(2^{M+1}u \cdot \ufp(\sigma_{m-2}))$  
for all cases.

From $\ufp(\sigma_{m-1}) = 2^{M+1}u \cdot \ufp(\sigma_{m-2})$ and 
$2^{M+1}u \cdot \ufp(\sigma_{m-2}) > \alpha$, 
we infer (\ref{prop:transform-ro-3}). From 
$\sigma_{m-1} = \fsucc(2^{M+1}u \cdot \ufp(\sigma_{m-2}))$ and
$\ufp(\sigma_{m-1}) = 2^{M+1}u \cdot \ufp(\sigma_{m-2})$, 
we derive (\ref{prop:transform-ro-4}).
Given the inductive hypotheses $\ufp(\sigma_{m-2}) > \alpha$, 
$\sigma_{m-2} = \fsucc(\ufp(\sigma_{m-2}))$, and $\max_{i}|v^{(m-2)}_{i}| \le 
2^{-M}\ufp(\sigma_{m-2})$, Theorem~\ref{theorem:ev-ro-sup} thereby ensures 
$\max_{i}|v^{(m-1)}_{i}| < \ulp(\sigma_{m-2})$. 
By Definition~\ref{def:ufp-ulp}, $\max_{i}|v^{(m-1)}_{i}| < \ulp(\sigma_{m-2})$ 
induces $\max_{i}|v^{(m-1)}_{i}| < 2u \cdot \ufp(\sigma_{m-2})$ when 
$\sigma_{m-2} > 2^{E_{min}+1}$ 
(\ie, $\ulp(\sigma_{m-2}) = 2u \cdot \ufp(\sigma_{m-2})$). 
Collectively, $\ufp(\sigma_{m-1}) = 2^{M+1}u \cdot \ufp(\sigma_{m-2})$ and 
$\max_{i}|v^{(m-1)}_{i}| < 2u \cdot \ufp(\sigma_{m-2})$ 
induce $2^{-M}\ufp(\sigma_{m-1}) = 2^{-M} \cdot 2^{M+1}u \cdot 
\ufp(\sigma_{m-2}) = 2u \cdot \ufp(\sigma_{m-2}) > 
\max_{i}|v^{(m-1)}_{i}|$ as was to be shown for (\ref{prop:transform-ro-5}).
\end{proof}

Through (\ref{prop:transform-ro-3}) and (\ref{prop:transform-ro-4}), 
Lemma~\ref{lemma:transformro-inv-2-sup}'s conditions ensure 
all instances of $\sigma_{m-1}$ have odd significands. 
It also guarantees via (\ref{prop:transform-ro-5}) that the exponent 
difference between $\sigma_{m-1}$ and $\max_{i}|v^{(m-1)}_{i}|$ (\ie, the 
maximum magnitude in the running residual) is always at least 
$M = \lceil \log_{2}(n+2) \rceil$. Because $n \ge 2$, $M \ge 2$, and 
$2^{M} \ge n+2 > n$ (\ie, $M$ and $n$ satisfy the third and fifth conditions in 
Theorem~\ref{theorem:ev-ro-sup}), (\ref{prop:transform-ro-3}) through 
(\ref{prop:transform-ro-5}) collectively ensure $\sigma_{m-1}$ and $v^{(m-1)}$ 
satisfy all EFT conditions for $\evro$ required by Theorem~\ref{theorem:ev-ro-sup}.
$\transformro$'s running mask and residual vector thus suffice for 
$\evro$ to be an EFT across all iterations: 
$\forall_{m \ge 1}, \Sigma_{i}v^{(m-1)}_{i} = \tau^{(m)} 
+ \Sigma_{i}v^{(m)}_{i}$. Lemma~\ref{lemma:transformro-inv-2-sup} also 
guarantees that $\sigma_{m-1}$ and $v^{(m-1)}$ are sufficient to invoke the 
other post-conditions of $\evro$ that bound $\tau^{(m)}$ and $v^{(m)}$.
Lemma~\ref{lemma:transformro-inv-3-sup} below corresponds to 
Lemma~\ref{lemma:transformro-inv-3} in the main paper. 

\begin{lemma}\label{lemma:transformro-inv-3-sup}
Let $v^{(0)} \in \F^{n}$, $\mu = \max_{i}|v^{(0)}_{i}|$, and 
$M = \lceil \log_{2}(n+2) \rceil$ for $n \ge 2$. 
Let $\sigma' = 2^{M + \lceil \log_{2}(\mu)\rceil}$ and 
$\sigma_{0} = \ro(\sigma' + \ro(2u \times \sigma'))$. 
Suppose \transformro enters its while loop at iteration $m \ge 1$. 
If $\phi \le 2^{2M+2}u \le 1$, then the following properties hold.

\begin{center}
\begin{minipage}{.45\linewidth}
\begin{equation}\label{prop:transform-ro-6}
	\max_{i}|v^{(m)}_{i}| < \ulp(\sigma_{m-1}) 
  \tag{\ref{lemma:transformro-inv-3-sup}.1}
\end{equation}
\end{minipage}
\begin{minipage}{.45\linewidth}
\begin{equation}\label{prop:transform-ro-7}
  \tau^{(m)} \in \frac{1}{2}\ulp(\sigma_{m-1})\mathbb{Z}
  \tag{\ref{lemma:transformro-inv-3-sup}.2}
\end{equation}
\end{minipage}
\end{center}
\begin{center}
\begin{minipage}{.55\linewidth}
\begin{equation}\label{prop:transform-ro-8}
  |\tau^{(m)}| \le (1 - 2^{-M+1})\ufp(\sigma_{m-1}) < \ufp(\sigma_{m-1}) 
  \tag{\ref{lemma:transformro-inv-3-sup}.3}
\end{equation}
\end{minipage}
\begin{minipage}{.35\linewidth}
\begin{equation}\label{prop:transform-ro-9} 
  \Sigma_{i}v^{(m-1)}_{i} = \tau^{(m)} + \Sigma_{i}v^{(m)}_{i}
  \tag{\ref{lemma:transformro-inv-3-sup}.4}
\end{equation}
\end{minipage}
\end{center}
\end{lemma}

\begin{proof}
  If $M = \lceil\log_{2}(n+2)\rceil$ and $n \ge 2$, 
  then $M \ge 2$ and $n < 2^{M}$.
  Due to Lemma~\ref{lemma:transformro-inv-2-sup}, which ensures 
  $\max_{i}|v^{(m-1)}_{i}| \le 2^{-M}\ufp(\sigma_{m-1})$,
  $v^{(m-1)}$ and $\sigma_{m-1}$ satisfy the conditions of 
  Theorem~\ref{theorem:ev-ro-sup}. Theorem~\ref{theorem:ev-ro-sup} subsequently 
  guarantees (\ref{prop:transform-ro-6}), (\ref{prop:transform-ro-7}), and
  (\ref{prop:transform-ro-9}). Theorem~\ref{theorem:ev-ro-sup} also 
  enforces $|\tau^{(m)}| \le n \cdot 2^{-M}\ufp(\sigma_{m-1}) < 
  \ufp(\sigma_{m-1})$. From $M = \lceil \log_{2}(n+2) \rceil$, 
  we derive $n \le 2^{M} - 2$ and $|\tau^{(m)}| \le 
  (2^{M} - 2)2^{-M}\ufp(\sigma_{m-1}) = (1 - 2^{-M+1})\ufp(\sigma_{m-1}) 
  < \ufp(\sigma_{m-1})$.
\end{proof}

While extracting sums of leading bits by applying $\evro$, 
$\transformro$ intermittently updates the running accumulator 
$t$ via FP addition. As previously noted, $\transformro$ repeats 
this process until the update to the accumulator (see line 13) is no longer 
guaranteed to be exact (\ie, $t^{(m)} = \ro(t^{(m-1)} + \tau^{(m)}) 
\neq t^{(m-1)} + \tau^{(m)}$). $\transformro$ evaluates $t^{(m)}$'s 
exactness through the second break condition 
$|t^{(m)}| \ge \ro(\phi \times \sigma_{m-1})$ (see line 14).
A key invariant for $\transformro$ is that all updates to $t$ that 
\textit{do not trigger the second break condition} are exact. 
Alternatively, if $\transformro$ performs at least two iterations 
(\ie, $t$ has been updated at least once), all incoming 
accumulator values $t^{(m-1)}$ at the start of the iteration 
\textit{must be error-free}.
Through Lemma~\ref{lemma:transformro-inv-4-sup}, we prove that 
$|t^{(m)}| < \ro(\phi \times \sigma_{m-1})$ (\ie, the negation 
of the second break condition) is sufficient to ensure this invariant when  
$\phi \le 2^{2M+2}u \le 1$ and $t^{(0)} = \rho \in \frac{1}{2}\ulp(\sigma_{0})
\mathbb{Z}$. Lemma~\ref{lemma:transformro-inv-4-sup} corresponds to 
Lemma~\ref{lemma:transformro-inv-4} in the main paper. 

\begin{lemma}\label{lemma:transformro-inv-4-sup}
Let $v^{(0)} \in \F^{n}$, $\mu = \max_{i}|v^{(0)}_{i}|$, and 
$M = \lceil \log_{2}(n+2) \rceil$ for $n \ge 2$. 
Let $\sigma' = 2^{M + \lceil \log_{2}(\mu)\rceil}$ and 
$\sigma_{0} = \ro(\sigma' + \ro(2u \times \sigma'))$. 
Suppose \transformro enters its while loop at iteration $m \ge 2$. 
If $\phi \le 2^{2M+2}u \le 1$ and $\rho \in 
\frac{1}{2}\ulp(\sigma_{0})\mathbb{Z}$, then the following properties hold.

\begin{center}
\begin{minipage}{.55\linewidth}
\begin{equation}\label{prop:transform-ro-10} 
  t^{(m-1)} = t^{(m-2)} + \tau^{(m-1)} = 
  \rho + \Sigma_{i=1}^{m-1} \tau^{(i)} 
  \tag{\ref{lemma:transformro-inv-4-sup}.1}
\end{equation}
\end{minipage}
\begin{minipage}{.35\linewidth}
\begin{equation}\label{prop:transform-ro-11}
  t^{(m-1)} \in \frac{1}{2}\ulp(\sigma_{m-1})\mathbb{Z} 
  \tag{\ref{lemma:transformro-inv-4-sup}.2}
\end{equation}
\end{minipage}
\end{center}
\end{lemma}

\begin{proof}
We first establish that when $m \ge 2$, $\ro(2^{2M+2}u \times \sigma_{m-2}) = 
\fsucc(2^{2M+2}u\cdot \ufp(\sigma_{m-2}))$. From 
Lemma~\ref{lemma:transformro-inv-2-sup} we derive 
$\sigma_{m-2} = \fsucc(\ufp(\sigma_{m-2})) > \ufp(\sigma_{m-2})$. 
If $m \ge 2$, it must be the case that $\sigma_{m-2} > \ufp(\sigma_{m-2}) 
\ge u^{-1}\alpha$ as the loop would have otherwise terminated earlier due to 
its  first break condition. If $\ufp(\sigma_{m-2}) \ge u^{-1}\alpha$, it 
follows that $\ulp(\sigma_{m-2}) = 2u \cdot \ufp(\sigma_{m-2})$ and 
$\sigma_{m-2} = \fsucc(\ufp(\sigma_{m-2})) = \ufp(\sigma_{m-2}) 
+ 2u \cdot \ufp(\sigma_{m-2})$ due to Definitions~\ref{def:ufp-ulp} 
and~\ref{def:pred-succ-fp}. Using $\sigma_{m-2} = \ufp(\sigma_{m-2}) 
+ 2u \cdot \ufp(\sigma_{m-2})$, we certify $\ro(2^{2M+2}u \times \sigma_{m-2}) 
= \fsucc(2^{2M+2}u\cdot \ufp(\sigma_{m-2}))$ for two cases: 
$2^{2M+2}u \cdot \ufp(\sigma_{m-2}) \ge u^{-1}\alpha$ and 
$2^{2M+2}u \cdot \ufp(\sigma_{m-2}) < u^{-1}\alpha$.

If $2^{2M+2}u \cdot \ufp(\sigma_{m-2}) \ge u^{-1}\alpha$, then 
$2^{2M+2}u \times \sigma_{m-2} = 2^{2M+2}u \times (\ufp(\sigma_{m-2}) 
+ 2u \cdot \ufp(\sigma_{m-2})) = \fsucc(2^{2M+2}u \cdot \ufp(\sigma_{m-2}))$ 
by Definitions~\ref{def:ufp-ulp} and~\ref{def:pred-succ-fp}. Thus,  
$\ro(2^{2M+2}u \times \sigma_{m-2}) 
= \ro(\fsucc(2^{2M+2}u\cdot\ufp(\sigma_{m-2})))
= \fsucc(2^{2M+2}u\cdot\ufp(\sigma_{m-2}))$ as was to be shown.
Alternatively, $2^{2M+2}u \cdot \ufp(\sigma_{m-2}) < u^{-1}\alpha$ derives  
the following bounds for $2^{2M+2}u \times \sigma_{m-2} = 2^{2M+2}u \times 
(\ufp(\sigma_{m-2}) + 2u \cdot \ufp(\sigma_{m-2}))$.
\begin{equation*}
  2^{2M+2}u \times \ufp(\sigma_{m-2}) < 2^{2M+2}u \times \sigma_{m-2} 
  < 2^{2M+2}u \cdot \ufp(\sigma_{m-2}) + 2\alpha
\end{equation*}

When $2^{2M+2}u \cdot \ufp(\sigma_{m-2}) < u^{-1}\alpha$, 
$\fsucc(2^{2M+2}u \cdot \ufp(\sigma_{m-2})) = 2^{2M+2}u \cdot\ufp(\sigma_{m-2}) 
+ \alpha$ by Definition~\ref{def:pred-succ-fp}.
Definition~\ref{def:pred-succ-fp} also induces $2^{2M+2}u \cdot 
\ufp(\sigma_{m-2}) = \fpred(2^{2M+2}u \cdot \ufp(\sigma_{m-2})+ \alpha)$
and $2^{2M+2}u \cdot \ufp(\sigma_{m-2}) + 2\alpha 
= \fsucc(2^{2M+2}u \cdot \ufp(\sigma_{m-2})+ \alpha)$.
While $2^{2M+2}u \cdot \ufp(\sigma_{m-2})$ and $2^{2M+2}u \cdot 
\ufp(\sigma_{m-2}) + 2\alpha$ have even significands, 
$2^{2M+2}u \cdot \ufp(\sigma_{m-2}) + \alpha$ has an odd significand.
By Property~\ref{prop:ro-pred-succ}, it follows that 
$\ro(2^{2M+2}u \times \sigma_{m-2}) = 2^{2M+2}u \cdot \ufp(\sigma_{m-2}) 
+ \alpha = \fsucc(2^{2M+2}u\cdot \ufp(\sigma_{m-2}))$. 
\begin{align*}
  &\sigma_{m-2} \ge u^{-1}\alpha \ \text{and} \ \sigma_{m-2} 
  = \fsucc(\ufp(\sigma_{m-2})) \\
  &\Rightarrow \sigma_{m-2} = \ufp(\sigma_{m-2}) + 2u\cdot\ufp(\sigma_{m-2}) \\
  &\Rightarrow \ro(2^{2M+2}u \times \sigma_{m-2}) = \fsucc(2^{2M+2}u \cdot \ufp(\sigma_{m-2}))
\end{align*}

If $m \ge 2$, it follows that $|t^{(m-1)}| < \ro(\phi \times \sigma_{m-2})$
as the loop would have exited earlier otherwise. 
Property~\ref{prop:faith-bounds} subsequently derives 
$|t^{(m-1)}| <  \ro(\phi \times \sigma_{m-2}) \le 
\ro(2^{2M+2}u \times \sigma_{m-2}) 
= \fsucc(2^{2M+2}u \cdot \ufp(\sigma_{m-2}))$. 
From the bound $|t^{(m-1)}| < \fsucc(2^{2M+2}u \cdot 
\ufp(\sigma_{m-2}))$, we derive $|t^{(m-1)}| \le 2^{2M+2}u \cdot 
\ufp(\sigma_{m-2})$. Given $\ufp(\sigma_{m-2}) \ge u^{-1}\alpha$ and 
$2^{2M+2} \ge 2^{6}$, it follows that $2^{2M+2}u \cdot \ufp(\sigma_{m-2}) 
> \alpha$. Therefore, $2^{2M+2}u \cdot \ufp(\sigma_{m-2})$ must have 
an even significand while $\fsucc(2^{2M+2}u \cdot \ufp(\sigma_{m-2}))$ has an 
odd significand. Subsequently, $|t^{(m-1)}| = |\ro(t^{(m-2)} + \tau^{(m-1)})| 
\le 2^{2M+2}u \cdot \ufp(\sigma_{m-2})$ leads to a contradiction 
when $|t^{(m-2)} + \tau^{(m-1)}| > 2^{2M+2}u \cdot \ufp(\sigma_{m-2})$.
We thus derive from $|t^{(m-1)}| < \ro(2^{2M+2}u \times \sigma_{m-2})$ 
that $|t^{(m-2)} + \tau^{(m-1)}| \le 2^{2M+2}u \cdot \ufp(\sigma_{m-2})$.
Given the condition $2^{2M+2}u \le 1$, it follows that 
$|t^{(m-2)} + \tau^{(m-1)}| \le \ufp(\sigma_{m-2})$.
\begin{align*}
  &\ro(2^{2M+2}u \times \sigma_{m-2}) = \fsucc(2^{2M+2}u \cdot 
  \ufp(\sigma_{m-2})) \\
  &\Rightarrow \forall_{m \ge 2}, 
  |t^{(m-2)} + \tau^{(m-1)}| \le \ufp(\sigma_{m-2})
\end{align*}

Lemma~\ref{lemma:transformro-inv-3-sup} ensures $\tau^{(m-1)} \in 
\frac{1}{2}\ulp(\sigma_{m-2})\mathbb{Z}$ for $m \ge 2$. 
Given $t^{(0)} = \rho \in \frac{1}{2}\ulp(\sigma_{0})\mathbb{Z}$, $t^{(m-2)}$ 
satisfies $t^{(m-2)} \in \frac{1}{2}\ulp(\sigma_{m-2})\mathbb{Z}$ for $m = 2$. 
Inductively applying (\ref{prop:transform-ro-11}) using $m-1$ 
derives $t^{(m-2)} \in \frac{1}{2}\ulp(\sigma_{m-2})\mathbb{Z}$ for $m \ge 3$.
\begin{align*}
  \forall_{m \ge 2}, t^{(m-2)}, \tau^{(m-1)} \in \frac{1}{2}\ulp(\sigma_{m-2})\mathbb{Z}
\end{align*}

If $t^{(m-2)}, \tau^{(m-1)} \in \frac{1}{2}\ulp(\sigma_{m-2})\mathbb{Z}$, 
it follows from $\ulp(\sigma_{m-2}) \ge 2u \cdot \ufp(\sigma_{m-2})$
(see Definition~\ref{def:ufp-ulp}) that $t^{(m-2)}, \tau^{(m-1)} \in 
u \cdot \ufp(\sigma_{m-2})\mathbb{Z}$.
Since $t^{(m-2)}, \tau^{(m-1)} \in \F$, Property~\ref{prop:fp-bin-factor} 
guarantees $t^{(m-2)}, \tau^{(m-1)} \in \alpha\mathbb{Z}$, 
and therefore $t^{(m-2)}, \tau^{(m-1)} \in 
\max(u \cdot \ufp(\sigma_{m-2}), \alpha)\mathbb{Z}$.
Property~\ref{prop:fp-add-factor-2} then derives $t^{(m-2)} + \tau^{(m-1)} 
\in \max(u \cdot \ufp(\sigma_{m-2}), \alpha)\mathbb{Z}$. 
By Property~\ref{prop:fp-exact}, $t^{(m-2)} + \tau^{(m-1)} \in 
\max(u \cdot \ufp(\sigma_{m-2}), \alpha)\mathbb{Z}$ and the previously derived 
$|t^{(m-2)} + \tau^{(m-1)}| \le \ufp(\sigma_{m-2})$ collectively 
induce $t^{(m-2)} + \tau^{(m-1)} \in \F$. If $t^{(m-2)} + \tau^{(m-1)} \in \F$, 
then $t^{(m-1)} = \ro(t^{(m-2)} + \tau^{(m-1)}) = t^{(m-2)} + \tau^{(m-1)}$.
We thus conclude $\forall_{m \ge 2}, t^{(m-1)} = t^{(m-2)} + \tau^{(m-1)} 
= t^{(0)} + \Sigma_{i=1}^{m-1}\tau^{(i)} = \rho + \Sigma_{i=1}^{m-1}\tau^{(i)}$ 
in accordance with (\ref{prop:transform-ro-10}).

If $t^{(m-2)}, \tau^{(m-1)} \in \frac{1}{2}\ulp(\sigma_{m-2})\mathbb{Z}$, 
Property~\ref{prop:fp-add-factor-2} also derives $t^{(m-1)} 
= \ro(t^{(m-2)} + \tau^{(m-1)}) \in \frac{1}{2}\ulp(\sigma_{m-2})\mathbb{Z}$. 
From Lemma~\ref{lemma:transformro-inv-1-sup}, which asserts 
$\ufp(\sigma_{m-1}) < \ufp(\sigma_{m-2})$, it follows that 
$\ulp(\sigma_{m-1}) \le \ulp(\sigma_{m-2})$ and 
$t^{(m-1)} \in \frac{1}{2}\ulp(\sigma_{m-1})\mathbb{Z}$ 
as stated in (\ref{prop:transform-ro-11}).
\end{proof}

When its conditions are satisfied, Lemma~\ref{lemma:transformro-inv-4-sup} 
guarantees that all incoming accumulator values $t^{(m-1)}$ at the start of 
$\transformro$'s loop are exact. Using this lemma, we prove that for all 
iterations, $\transformro$ maintains the invariant 
$\rho + \Sigma_{i}v_{i} = t^{(m-1)} + \tau^{(m)} + \Sigma_{i}v^{(m)}_{i}$. 
We express this invariant through the lemma below, which corresponds to 
Lemma~\ref{lemma:transformro-inv-5} in the main paper. 

\begin{lemma}\label{lemma:transformro-inv-5-sup}
Let $v^{(0)} \in \F^{n}$, $\mu = \max_{i}|v^{(0)}_{i}|$, and 
$M = \lceil \log_{2}(n+2) \rceil$ for $n \ge 2$. 
Let $\sigma' = 2^{M + \lceil \log_{2}(\mu)\rceil}$ and 
$\sigma_{0} = \ro(\sigma' + \ro(2u \times \sigma'))$. 
Suppose \transformro enters its while loop at iteration $m \ge 1$. 
If $\phi \le 2^{2M+2}u  \le 1$ and $\rho \in 
\frac{1}{2}\ulp(\sigma_{0})\mathbb{Z}$, then 
$\rho + \Sigma_{i}v^{(0)}_{i} = t^{(m-1)} + \tau^{(m)} + \Sigma_{i}v^{(m)}_{i}$.
\end{lemma}

\begin{proof}
We prove this lemma by induction.

\noindent Base case ($m = 1$). If $m = 1$, then $t^{(0)} = \rho$. 
Lemma~\ref{lemma:transformro-inv-3-sup} derives 
$\Sigma_{i}v^{(0)}_{i} = \tau^{(1)} + \Sigma_{i}v^{(1)}_{i}$, and thus 
$\rho + \Sigma_{i}v^{(0)}_{i} = t^{(0)} + \tau^{(1)} + \Sigma_{i}v^{(1)}_{i}$.

\noindent Inductive case ($m \ge 2$). By the inductive hypothesis, 
$\rho + \Sigma_{i}v^{(0)}_{i} = 
t^{(m-2)} + \tau^{(m-1)} + \Sigma_{i}v^{(m-1)}_{i}$. 
Using Lemmas~\ref{lemma:transformro-inv-3-sup} and~\ref{lemma:transformro-inv-4-sup}, 
we derive $\rho + \Sigma_{i}v^{(0)}_{i} = t^{(m-1)} + \tau^{(m)} + 
\Sigma_{i}v^{(m)}_{i}$ as shown below.
\begin{align*}
\rho + \Sigma_{i}v^{(0)}_{i} 
&= t^{(m-2)} + \tau^{(m-1)} + \Sigma_{i}v^{(m-1)}_{i} \\
&= t^{(m-2)} + \tau^{(m-1)} + \tau^{(m)} + \Sigma_{i}v^{(m)}_{i} 
\ \text{(Lemma~\ref{lemma:transformro-inv-3-sup})} \\
&= t^{(m-1)} + \tau^{(m)} + \Sigma_{i}v^{(m)}_{i} 
\ \text{(Lemma~\ref{lemma:transformro-inv-4-sup})}
\end{align*}

\end{proof}

Lemma~\ref{lemma:transformro-inv-5-sup} highlights that both the 
iterative invocations of $\evro$ and the updates to the 
running accumulator \textit{collectively} produce an error-free 
transformation of the target sum $\rho + \Sigma_{i}v_{i}$. 
$\transformro$ updates the accumulator $t$ via FP addition while maintaining 
this invariant until $\max_{i}|v^{(m)}_{i}| = 0$ (\ie, no bits are left to 
extract from the running residual) or $t^{(m-1)} + \tau^{(m)}$ requires more 
than $p$ bits to represent (\ie, $t^{(m-1)} + \tau^{(m)} \not\in \F$). 
As previously noted, $\transformro$ performs this evaluation through the guard 
$|t^{(m)}| = |\ro(t^{(m-1)} + \tau^{(m)})| \ge \ro(2^{2M+2}u \times  
\sigma_{m-1})$. If $t^{(m-1)} + \tau^{(m)} \not\in \F$,
performing this addition exactly requires an EFT.

To obtain the exact sum of $t^{(m-1)}$ and $\tau^{(m)}$,
$\transformro$ performs $\fts$ on $t^{(m-1)}$ and $\tau^{(m)}$ upon
exiting its loop (lines 19-20). To ensure the magnitude of
$\transformro$'s second output $\tau_{2}$ is restricted properly,
$\transformro$ uses $\rorneadd$ to perform the first operation of
$\fts$ (line 19). The bound on $\tau_{2}$ is relevant for
computing a faithful rounding of $\rho + \Sigma_{i}v_{i}$ using
$\transformro$'s outputs, which we discuss in the
subsequent section.

We proceed by proving that 
$\tau_{1} = \rorneadd(t^{(m-1)}, \tau^{(m)}) = \rne(t^{(m-1)}+\tau^{(m)})$ and
that $\transformro$'s application of $\fts$ guarantees the EFT
$\tau_{1} + \tau_{2} = t^{(m-1)} + \tau^{(m)}$. Leveraging the
relationship $\tau_{1} = \rne(t^{(m-1)}+\tau^{(m)})$, we also
establish bounds on $\tau_{1}$ and $\tau_{2}$.

\begin{lemma}\label{lemma:transformro-inv-6-sup}
Let $v^{(0)} \in \F^{n}$, $\mu = \max_{i}|v^{(0)}_{i}|$, and 
$M = \lceil \log_{2}(n+2) \rceil$ for $n \ge 2$. 
Let $\sigma' = 2^{M + \lceil \log_{2}(\mu)\rceil}$ and 
$\sigma_{0} = \ro(\sigma' + \ro(2u \times \sigma'))$. 
Suppose \transformro exits its while loop at iteration $m \ge 1$. 
If $\phi \le 2^{2M+2}u \le 1$ and $\rho \in 
\frac{1}{2}\ulp(\sigma_{0})\mathbb{Z}$, then the following properties hold.

\begin{center}
\begin{minipage}{.45\linewidth}
\begin{equation}\label{prop:transform-ro-12} 
  \tau_{1} = \rne(t^{(m-1)} + \tau^{(m)}) 
  \tag{\ref{lemma:transformro-inv-6-sup}.1}
\end{equation}
\end{minipage}
\begin{minipage}{.45\linewidth}
\begin{equation}\label{prop:transform-ro-13}
  \tau_{1} + \tau_{2} = t^{(m-1)} + \tau^{(m)} 
  \tag{\ref{lemma:transformro-inv-6-sup}.2}  
\end{equation}
\end{minipage}
\begin{minipage}{.45\linewidth}
\begin{equation}\label{prop:transform-ro-14}
  \tau_{1}, \tau_{2} \in \frac{1}{2}\ulp(\sigma_{m-1})\mathbb{Z} 
  \tag{\ref{lemma:transformro-inv-6-sup}.3}
\end{equation}
\end{minipage}
\begin{minipage}{.45\linewidth}
\begin{equation}\label{prop:transform-ro-15}
  |\tau_{2}| \le u\cdot\ufp(\tau_{1}) \le \frac{1}{2}\ulp(\tau_{1}) 
  \tag{\ref{lemma:transformro-inv-6-sup}.4}  
\end{equation}
\end{minipage}
\end{center}
\end{lemma}

\begin{proof}
  We first show that $t^{(m-1)}$ and $\tau^{(m)}$ satisfy 
  Lemma~\ref{lemma:ro-rne-add}'s condition $t^{(m-1)} \in 
  \ulp(\tau^{(m)})\mathbb{Z}$.
  Because $t^{(0)} = \rho \in \frac{1}{2}\ulp(\sigma_{0})\mathbb{Z}$, 
  Lemma~\ref{lemma:transformro-inv-4-sup} derives $\forall_{m}, 
  t^{(m-1)} \in \frac{1}{2}\ulp(\sigma_{m-1})\mathbb{Z}$. 
  Lemma~\ref{lemma:transformro-inv-3-sup} guarantees  
  $|\tau^{(m)}| < \ufp(\sigma_{m-1})$, or alternatively, 
  $\ufp(\tau^{(m)}) \le \frac{1}{2}\ufp(\sigma_{m-1})$. 
  If $\ufp(\sigma_{m-1}) \le 2^{E_{min}}$,  
  then $\ufp(\tau^{(m)}) \le \frac{1}{2}\ufp(\sigma_{m-1})$ implies 
  $\ulp(\sigma_{m-1}) = \ulp(\tau^{(m)}) = \alpha$. 
  Since $t^{(m-1)} \in \alpha\mathbb{Z}$ by Property~\ref{prop:fp-bin-factor}, 
  $\ulp(\tau^{(m)}) = \alpha$ derives 
  $t^{(m-1)} \in \ulp(\tau^{(m)})\mathbb{Z}$. 
  If $\ufp(\sigma_{m-1}) > 2^{E_{min}}$, 
  then $\ufp(\tau^{(m)}) \le \frac{1}{2}\ufp(\sigma_{m-1})$ implies  
  $\ulp(\tau^{(m)}) \le \frac{1}{2}\ulp(\sigma_{m-1})$. It then follows 
  from $t^{(m-1)} \in \frac{1}{2}\ulp(\sigma_{m-1})\mathbb{Z}$ 
  (see (\ref{prop:transform-ro-11}) in Lemma~\ref{lemma:transformro-inv-4-sup})
  that $t^{(m-1)} \in \ulp(\tau^{(m)})\mathbb{Z}$.
  
  By Lemma~\ref{lemma:ro-rne-add}, we conclude $\tau_{1} = \rorneadd(t^{(m-1)}, 
  \tau^{(m)}) = \rne(t^{(m-1)} + \tau^{(m)})$. 
  Given $t^{(m-1)} \in 
  \ulp(\tau^{(m)})\mathbb{Z}$ and $\tau_{1} = \rne(t^{(m-1)}+\tau^{(m)})$, 
  Lemmas~\ref{lemma:fts-eft-cond},~\ref{lemma:fts-second-exact}, 
  and~\ref{lemma:fts-delta-exact} collectively ensure 
  $\tau_{1} + \tau_{2} = t^{(m-1)} + \tau^{(m)}$. 
  As previously mentioned, $t^{(m-1)} \in 
  \frac{1}{2}\ulp(\sigma_{m-1})\mathbb{Z}$ 
  due to Lemma~\ref{lemma:transformro-inv-4-sup}. 
  Lemma~\ref{lemma:transformro-inv-3-sup} in turn 
  guarantees $\tau^{(m)} \in \frac{1}{2}\ulp(\sigma_{m-1})\mathbb{Z}$. 
  When $\tau_{1} = \rne(t^{(m-1)} + \tau^{(m)})$,  
  $\tau_{2} = t^{(m-1)} + \tau^{(m)} - \tau_{1}$, 
  and $t^{(m-1)}, \tau^{(m)} \in \frac{1}{2}\ulp(\sigma_{m-1})\mathbb{Z}$, 
  Property~\ref{prop:fp-add-factor-2} induces 
  $\tau_{1}, \tau_{2} \in \frac{1}{2}\ulp(\sigma_{m-1})\mathbb{Z}$.
  Lastly, if $\tau_{1} = \rne(t^{(m-1)} + \tau^{(m)})$  and 
  $\tau_{2} = t^{(m-1)} + \tau^{(m)} - \tau_{1}$, 
  Properties~\ref{prop:faith-ufp-ulp} and~\ref{prop:fp-add-err-rne} derive 
  $u \cdot \ufp(\tau_{1}) \ge u \cdot \ufp(t^{(m-1)} + \tau^{(m)}) 
  \ge |\tau_{2}|$.
\end{proof}

Lemma~\ref{lemma:transformro-inv-6-sup}, which corresponds to 
Lemma~\ref{lemma:transformro-inv-6} in the main paper, signifies that 
$\transformro$ preserves the sum $t^{(m-1)} + \tau^{(m)}$ 
upon exiting its loop. Specifically, the terms 
$\tau_{1}, \tau_{2} \in \mathbb{F}$ form a \textit{two-term expansion} of the 
target sum such that $\tau_{1} + \tau_{2} = t^{(m-1)} + \tau^{(m)}$ under real 
arithmetic. The bound $|\tau_{2}| \le \frac{1}{2}\ulp(\tau_{1})$ in turn 
signifies that $\tau_{1}$ is the higher-order term in the expansion.
Moreover, Lemma~\ref{lemma:transformro-inv-4-sup} implies 
$t^{(m-1)} + \tau^{(m)} = \rho + \Sigma_{i=1}^{m-1}\tau^{(i)} 
+ \tau^{(m)} = \rho + \Sigma_{i=1}^{m} \tau^{(i)}$. 
It thus follows that $\tau_{1} + \tau_{2} = \rho + 
\Sigma_{i=1}^{m}\tau^{(i)}$: $\tau_{1}+\tau_{2}$ is the sum of the offset 
$\rho$ and the sequence $\tau^{(i)}$ extracted from the input vector $v^{(0)}$. 
By combining these properties with $\transformro$'s loop invariant, 
we confirm that $\tau_{1}, \tau_{2}, v', \sigma, M = \transformro(v, \rho)$ 
produces the transformation $\rho + \Sigma_{i}v_{i} = \tau_{1} + \tau_{2} + 
\Sigma_{i}v'_{i}$.

\begin{theorem}\label{theorem:transformro-sup}
Let $v \in \F^{n}$ for $n \ge 2$ and $\mu = \max_{i}|v_{i}|$. 
Let $\tau_{1}, \tau_{2}, v', \sigma, M = \transformro(v, \rho)$.
If either (i) $\mu = 0$ or (ii) $\phi \le 2^{2M+2}u  \le 1$, 
$\sigma' = 2^{M + \lceil \log_{2}(\mu)\rceil}$, 
$\sigma_{0} = \ro(\sigma' + \ro(2u \times \sigma'))$, and 
$\rho \in \frac{1}{2}\ulp(\sigma_{0})\mathbb{Z}$, then $\tau_{1} + \tau_{2} 
+ \Sigma_{i}v'_{i} = \rho + \Sigma_{i}v_{i}$.
\end{theorem}

\begin{proof}
	If $\mu = 0$, then $\tau_{1} = \rho$, 
	$\tau_{2} = 0$, and $v' = v$. It immediately follows that 
	$\tau_{1} +\tau_{2} + \Sigma_i v'_i = \rho + \Sigma_i v_i$. For cases where 
	$\mu \neq 0$, let $m$ denote the last iteration count of $\transformro$'s 
	while loop. Assuming $v^{(0)} = v$ and $v' = v^{(m)}$,
  Lemmas~\ref{lemma:transformro-inv-5-sup} and~\ref{lemma:transformro-inv-6-sup}
  guarantee $t^{(m-1)} + \tau^{(m)} + \Sigma_{i}v'_{i} 
  = \rho + \Sigma_{i}v_{i}$ and $\tau_{1}+\tau_{2} = t^{(m-1)}+\tau^{(m)}$
  respectively. These equalities collectively derive 
  $\tau_{1} + \tau_{2} + \Sigma_{i}v'_{i} = \rho + \Sigma_{i}v_{i}$.
\end{proof}

Theorem~\ref{theorem:transformro-sup} certifies that $\transformro$'s outputs 
$\tau_{1}, \tau_{2} \in \mathbb{F}$ and $v' \in \mathbb{F}^{n}$ 
form a \textit{multi-term expansion of} the real sum  
$\rho + \Sigma_{i}v_{i}$. The theorem corresponds to 
Theorem~\ref{theorem:transformro} in the main paper.
When $\max_{i}|v_i| \neq 0$ (\ie, \transformro's loop iterates at least once), 
the equality $\tau_{1} + \tau_{2} = \rho + \Sigma_{i=1}^{m}\tau^{(i)}$  
ensures that $v'$ is the exact residual that satisfies 
$\Sigma_{i=1}^{n}v'_{i} = \Sigma_{i=1}^{n}v_{i}-\Sigma_{i=1}^{m}\tau^{(i)}$. 
The above theorem also guarantees the target transformation 
irrespective of which condition invoked $\transformro$'s loop break.
Nonetheless, whether $\sigma < u^{-1}\alpha$ is satisfied by $\transformro$'s 
last iteration is pertinent to the expected magnitude of the final outputs. 
Through the subsequent lemma, we show that $\sigma < u^{-1}\alpha$ implies 
$\max_{i}|v'_{i}| = 0$, or that $\transformro$ extracted all bits present in 
the input vector $v$. We also establish that if $\sigma \ge u^{-1}\alpha$, 
$\transformro$'s first output $\tau_{1}$ satisfies $\ufp(\tau_{1}) \ge 
2^{2M+2}u \cdot \ufp(\sigma)$ for $M = \lceil \log_{2}(n+2) \rceil$ and 
$n = \text{length}(v)$.

\begin{lemma}\label{lemma:transformro-inv-7-sup}
Let $v \in \F^{n}$ for $n \ge 2$ and $\mu = \max_{i}|v_{i}|$.  
Let $\tau_{1}, \tau_{2}, v', \sigma, M = \transformro(v, \rho)$.
Suppose \transformro exits its while loop at iteration $m \ge 1$. 
If $\phi \le 2^{2M+2}u  \le 1$, $\sigma' = 2^{M + \lceil \log_{2}(\mu)\rceil}$, 
$\sigma_{0} = \ro(\sigma' + \ro(2u \times \sigma'))$, and $\rho \in 
\frac{1}{2}\ulp(\sigma_{0})\mathbb{Z}$, then the following properties hold.

\begin{center}
\begin{minipage}{.35\linewidth}
\begin{equation}\label{prop:transform-ro-16}
  \sigma < u^{-1}\alpha \Rightarrow \max_{i}|v'_{i}| = 0 
  \tag{\ref{lemma:transformro-inv-7-sup}.1}
\end{equation}
\end{minipage}
\begin{minipage}{.65\linewidth}
\begin{equation}\label{prop:transform-ro-17}
  \sigma \ge u^{-1}\alpha \text{ and } \phi = 2^{2M+2}u
	\Rightarrow \ufp(\tau_{1}) \ge 
  2^{2M+2}u \cdot \ufp(\sigma) 
  \tag{\ref{lemma:transformro-inv-7-sup}.2}  
\end{equation}
\end{minipage}
\end{center}
\end{lemma}

\begin{proof}
	Note that the assumption $m \ge 1$ (\ie, \transformro's loop iterates at 
	least once) requires $\mu \neq 0$.
  Since $\sigma = \sigma_{m-1}$ where $m$ is the index of 
  $\transformro$'s last iteration, Lemma~\ref{lemma:transformro-inv-3-sup} 
  ensures $\max_{i}|v'_{i}| = \max_{i}|v^{(m)}_{i}| < \ulp(\sigma_{m-1}) 
  = \ulp(\sigma)$. If $\sigma < u^{-1}\alpha$, then $\max_{i}|v'_{i}| < 
  \ulp(\sigma) = \alpha$. Because $\max_{i}|v'_{i}| \in \alpha\mathbb{Z}$ due 
  to Property~\ref{prop:fp-bin-factor}, the bound $\max_{i}|v'_{i}| < \alpha$ 
  derived from $\sigma < u^{-1}\alpha$ guarantees $\max_{i}|v'_{i}| = 0$ 
  as was to be shown for (\ref{prop:transform-ro-16}). 
  
  Alternatively, $\sigma \ge u^{-1}\alpha$ signifies that $\transformro$'s loop 
  completed due to the condition $|t^{(m)}| \ge \ro(\phi \times \sigma)$, 
  which implies $\ufp(t^{(m)}) \ge \phi \cdot \ufp(\sigma)$. 
  Given $\tau_{1} = \rne(t^{(m-1)} + \tau^{(m)})$ 
  (see (\ref{prop:transform-ro-12}) in Lemma~\ref{lemma:transformro-inv-6-sup}) 
  and $t^{(m)} = \ro(t^{(m-1)} + \tau^{(m)})$, 
  Properties~\ref{prop:faith-ufp-ulp} and ~\ref{prop:ro-ufp} along with 
	$\phi = 2^{2M+2}u$ then induce $\ufp(\tau_{1}) \ge \ufp(t^{(m-1)} + 
	\tau^{(m)}) = \ufp(t^{(m)}) \ge 
	2^{2M+2}u \cdot \ufp(\sigma)$ as required by (\ref{prop:transform-ro-17}).
\end{proof}

In the following section, we apply the guarantees of $\transformro$  
to complete our correctly rounded summation and dot product algorithms. As a 
prerequisite, we prove that summation over $\transformro$'s outputs in the 
working precision is sufficient for the faithfully rounded sum of its inputs. 
We also present additional EFTs that enable the correctly rounded result. 

\subsection{Faithfully Rounded Summation (\transformkro)}
\label{sec:sup-transformkro}

For $n$ addends $v \in \mathbb{F}^{n}$, $\transformkro$ 
(see Algorithm~\ref{alg:transformk-ro-new}) produces outputs 
$s', \rho \in \mathbb{F}$ and $v' \in \mathbb{F}^{n}$ such that 
$\Sigma_{i}v_{i} = s' + (\rho + \Sigma_{i}v'_{i})$. Specifically, 
$s'$ is a \textit{faithful rounding of $\Sigma_{i}v_{i}$}. 
Consequently, $\rho$ and $v'$ collectively form the error present in $s'$ 
(\ie, $\rho + \Sigma_{i}v'_{i} = \Sigma_{i}v_{i} - s'$). As its initial 
operation, $\transformkro$ invokes $\transformro$ on $v$ with the offset $0$ 
(see line 2). As established in the previous section, $\tau_{1}, \tau_{2} , v', 
\sigma, M = \transformro(v, 0)$ form a multi-term expansion such that 
$\Sigma_{i}v_{i} = \tau_{1}+\tau_{2}+\Sigma_{i}v'_{i}$. The expansion's highest 
order term $\tau_{1}$, however, may not be a faithful rounding of 
$\tau_{1}+\tau_{2}+\Sigma_{i}v'_{i}$. 
It is possible that the higher-order bits of $\tau_{2}+\Sigma_{i}v'_{i}$ 
overlap with the lower-order bits of $\tau_{1}$ 
(\ie, $\ulp(\tau_{1}) \le \ufp(\tau_{2} + \Sigma_{i}v'_{i})$), which  
implies that $\tau_{1}$ is not an FP neighbor of 
$\tau_{1}+\tau_{2}+ \Sigma_{i}v'_{i}$. A faithfully rounded result  
thus requires the sum of both $\tau_{1}$ and $\tau_{2} + \Sigma_{i}v'_{i}$. 

To obtain a faithful rounding of $\Sigma_{i}v_{i}$, $\transformkro$ aggregates 
the outputs of $\transformro$ starting from the residual term $v'$. 
Naive FP summation under $\ro$ (see line 3) produces $\tau_{3}$---an FP 
approximation of $\Sigma_{i}v'_{i}$. Emulating RNE addition, $\transformkro$ 
generates $\tau'_{2}$ and $s'$ (see lines 4-5), which are FP approximations 
of $\tau_{2}+\Sigma_{i}v'_{i}$ and $\tau_{1}+(\tau_{2}+\Sigma_{i}v'_{i})$ 
respectively. As FP approximations, the terms $\tau_{3}$, $\tau'_{2}$, and 
$s'$ inherently carry rounding errors. As demonstrated in later proofs, 
round-to-nearest is critical to restricting the aggregated errors such that 
$s'$ is a faithful rounding of $\tau_{1}+(\tau_{2}+\Sigma_{i}v'_{i})$. We must 
therefore ensure that $\rorneadd$ successfully performs $\rne$ addition on its 
operands.

\begin{lemma}\label{lemma:transformkro-def-1}
Let $v \in \F^{n}$ for $n \ge 2$. 
Let $\tau_{1}, \tau_{2}, v', \sigma, M = \transformro(v, 0)$, $\tau_{3} 
= \fl(\Sigma_{i}v'_{i})$, $\tau'_{2} = \rorneadd(\tau_{2}, \tau_{3})$, 
and $s' = \rorneadd(\tau_{1}, \tau'_{2})$. If $2^{2M+2}u \le 1$, then 
$\tau'_{2}$ and $s'$ satisfy the following properties.

\begin{center}
\begin{minipage}{.45\linewidth}
\begin{equation}\label{prop:transformk-ro-1}
  \tau'_{2} = \rne(\tau_{2} + \tau_{3}) 
	\tag{\ref{lemma:transformkro-def-1}.1}
\end{equation}
\end{minipage}
\begin{minipage}{.45\linewidth}
\begin{equation}\label{prop:transformk-ro-2}
  s' = \rne(\tau_{1} + \tau'_{2}) 
	\tag{\ref{lemma:transformkro-def-1}.2}
\end{equation}
\end{minipage}
\end{center}
\end{lemma}

\begin{proof}
	By Lemma~\ref{lemma:ro-rne-add}, $\tau_{2} \in \ulp(\tau_{3})\mathbb{Z}$ is 
	sufficient to ensure (\ref{prop:transformk-ro-1}). 
	If $\mu = \max_i|v_i| = 0$, then $\tau_{2} = 0$ 
	(see line 5 in Algorithm~\ref{alg:transform-ro-new}), so 
	$\tau_{2} \in \ulp(\tau_{3})\mathbb{Z}$. 
	If $\mu \neq 0$ and $\sigma < u^{-1}\alpha$, then 
	Lemma~\ref{lemma:transformro-inv-7-sup}
	induces $\max_{i}|v'_{i}| = 0$, $\tau_{3} 
	= \fl(\Sigma_{i}v'_{i}) = 0$, and $\ulp(\tau_{3}) = \alpha$. 
	Given $\tau_{2} \in \alpha\mathbb{Z}$ 
	(see Property~\ref{prop:fp-bin-factor}), it immediately follows that 
	$\tau_{2} \in \ulp(\tau_{3})\mathbb{Z}$. 
	If $\mu \neq 0$ and $\sigma \ge u^{-1}\alpha$, then 
	$\ulp(\sigma) = 2u \cdot \ufp(\sigma)$ 
	due to Definition~\ref{def:ufp-ulp}. Since $v' = v^{(m)}$ and 
	$\sigma = \sigma_{m-1}$, where $m$ denotes the index of the last 
	iteration of $\transformro$, Lemma~\ref{lemma:transformro-inv-3-sup} 
	ensures $\max_{i}|v'_{i}| < \ulp(\sigma) = 2u \cdot \ufp(\sigma)$. 
	Using Properties~\ref{prop:ufp-mag-bound} and~\ref{prop:fp-faith-sum}, 
	we derive $\ufp(\tau_{3}) \le |\tau_{3}| \le 2nu \cdot \ufp(\sigma)$. 
	When $n \ge 2$, $M = \lceil \log_{2}(n+2) \rceil$, and $2^{2M+2}u \le 1$, 
	it follows that $n < 2^{M} < \frac{u^{-1}}{2}$. Hence, we derive 
	$\ufp(\tau_{3}) \le 2nu \cdot \ufp(\sigma) < \ufp(\sigma)$, and thus 
	$\ulp(\tau_{3}) \le \frac{1}{2}\ulp(\sigma)$. 
	Because $\tau_{2} \in \frac{1}{2}\ulp(\sigma)\mathbb{Z}$ due to 
	Lemma~\ref{lemma:transformro-inv-6-sup}, we conclude $\tau_{2} \in 
	\ulp(\tau_{3})\mathbb{Z}$ for all cases.

	As is the case for (\ref{prop:transformk-ro-1}), proving $\tau_{1} \in 
	\ulp(\tau'_{2})\mathbb{Z}$ suffices for (\ref{prop:transformk-ro-2}). 
	If $\mu = \max_i |v_i| = 0$, then $\tau_1 = 0$ and 
	$\tau_{1} \in \ulp(\tau'_{2})\mathbb{Z}$.
	As previously noted, $\mu \neq 0$ and 
	$\sigma < u^{-1}\alpha$ imply $\tau_{3} = 0$, 
	which subsequently implies $\tau'_{2} = \rne(\tau_{2} + \tau_{3}) 
	= \tau_{2}$. From Lemma~\ref{lemma:transformro-inv-6-sup}, which 
	guarantees $|\tau_{2}| \le \frac{1}{2}\ulp(\tau_{1})$, 
	we derive $\ulp(\tau_{2}) \le \ulp(\tau_{1})$. 
	Property~\ref{prop:fp-bin-factor}, which ensures $\tau_{1} \in 
	\ulp(\tau_{1})\mathbb{Z}$, then derives 
	$\tau_{1} \in \ulp(\tau_{2})\mathbb{Z}$.
	If $\mu \neq 0$ and $\sigma \ge u^{-1}\alpha$, 
	then $2^{2M+2}u \cdot \ufp(\sigma) 
	\le \ufp(\tau_{1})$ and $2^{M+1}u \cdot \ufp(\sigma) \le 
	2^{-M-1}\ufp(\tau_{1})$ due to Lemma~\ref{lemma:transformro-inv-7-sup}. 
	Since $M = \lceil \log_{2}(n+2) \rceil$ for $n \ge 2$ (\ie, $M \ge 2$), 
	it follows that $2^{M+1}u \cdot \ufp(\sigma) \le 2^{-M-1}\ufp(\tau_{1}) \le 
	\frac{1}{8}\ufp(\tau_{1})$. We also recall from the proof for 
	(\ref{prop:transformk-ro-1}) that $|\tau_{3}| \le 2nu\cdot\ufp(\sigma)$ 
	when $\sigma \ge u^{-1}\alpha$. Using $\tau'_{2} = \rne(\tau_{2}+\tau_{3})$,
	$|\tau_{3}| \le 2nu \cdot \ufp(\sigma)$, and 
	$2^{M+1}u \cdot \ufp(\sigma) \le \frac{1}{8}\ufp(\tau_{1})$, 
	we derive $|\tau'_{2}| < 2\ufp(\tau_{1})$. 
	\begin{align*}\label{prop:sign-tau2p-bound-1}
		|\tau'_{2}| &= |\rne(\tau_{2} + \tau_{3})| \\
		&\le (1+u)|\tau_{2}+\tau_{3}| 
		\quad (\text{see Properties~\ref{prop:ufp-mag-bound} 
		and~\ref{prop:fp-add-err-rne}})\\
		&\le (1+u)|u \cdot \ufp(\tau_{1}) + 2nu\cdot\ufp(\sigma)| 
		\quad (\text{see (\ref{prop:transform-ro-15}) in 
		Lemma~\ref{lemma:transformro-inv-6-sup}})\\
		&< (1+u)|u \cdot \ufp(\tau_{1}) + 2^{M+1}u\cdot\ufp(\sigma)| 
		\quad (n < 2^{\lceil \log_{2}(n+2) \rceil} = 2^{M})\\
		&\le (1+u)|u \cdot \ufp(\tau_{1}) + \frac{1}{8}\ufp(\tau_{1})| 
		< 2\ufp(\tau_{1})\tag{\ref{lemma:transformkro-def-1}.3}
	\end{align*}

	If $|\tau'_{2}| < 2\ufp(\tau_{1})$, then $\ufp(\tau'_{2}) \le 
	\ufp(\tau_{1})$ and $\ulp(\tau'_{2}) \le \ulp(\tau_{1})$. 
	By Property~\ref{prop:fp-bin-factor}, which guarantees $\tau_{1} \in 
	\ulp(\tau_{1})\mathbb{Z}$, we conclude $\tau_{1} \in 
	\ulp(\tau'_{2})\mathbb{Z}$ for all cases as was to be shown 
	for (\ref{prop:transformk-ro-2}).
\end{proof}

Utilizing Lemma~\ref{lemma:transformkro-def-1}, we formally define below  
$\transformkro$'s intermediate results. We denote by $\delta_{1}$, 
$\delta_{2}$, and $\delta_{3}$ the errors associated with $s'$, 
$\tau'_{2}$, and $\tau_{3}$ respectively. 

\begin{center}
	\begin{minipage}{.3\linewidth}
	\begin{align*}
		\tau_{3} &= \fl(\Sigma_{i}v'_{i})\\
		&= \Sigma_{i}v'_{i} - \delta_{3}
	\end{align*}
	\end{minipage}
	\begin{minipage}{.3\linewidth}
	\begin{align*}
		\tau'_{2} &= \rne(\tau_{2}+\tau_{3})\\
		&= \tau_{2} + \tau_{3} - \delta_{2}\\
		&= \tau_{2} + \Sigma_{i}v'_{i} - \delta_{2} - \delta_{3}
	\end{align*}
	\end{minipage}
	\begin{minipage}{.3\linewidth}
	\begin{align*}
		s' &= \rne(\tau_{1}+\tau'_{2})\\
		&= \rne(\tau_{1} + (\tau_{2} + \Sigma_{i}v'_{i}) -\delta_{2} - \delta_{3})\\
		&= \tau_{1} + (\tau_{2} + \Sigma_{i}v'_{i}) - \delta_{1} 
		- \delta_{2} - \delta_{3}
	\end{align*}
	\end{minipage}
\end{center}

For $s'$ to be a faithfully rounded result, the magnitude of the total accrued 
error must be small enough for $s'$ to be an FP neighbor of $\tau_{1} + 
(\tau_{2} + \Sigma_{i}v'_{i})$. By the rules of faithful rounding enforced by 
Property~\ref{prop:faith-pred-succ}, $\tau_{1} + (\tau_{2} + \Sigma_{i}v'_{i})$ 
must also be a value between $\fpred(s')$ and $\fsucc(s')$.
\begin{align*}
	s' \ \text{is a faithful roun}&\text{ding of} \ \tau_{1} 
	+ (\tau_{2} + \Sigma_{i}v'_{i})\\
	&\Leftrightarrow\\
	\fpred(s') < \tau_{1} + (\tau_{2} + \Sigma_{i}v'_{i}) 
	&= s' + \delta_{1} + \delta_{2} + \delta_{3}  < \fsucc(s')
\end{align*}

Of note, $\delta_{2}$ and $\delta_{3}$ are \textit{input rounding 
errors} to $s' = \rne(\tau_{1}+\tau'_{2})$. As a prerequisite to confirming 
$\fpred(s') < s' + \delta_{1} + \delta_{2} + \delta_{3} < \fsucc(s')$, 
we first bound $\delta_{2}+\delta_{3}$ relative to $s'$. As we explain  
later when proving the faithfulness of $s'$, $\sigma < u^{-1}\alpha$ 
implies $\delta_{2} = \delta_{3} = 0$ due to 
Lemma~\ref{lemma:transformro-inv-7-sup}. We thus focus on the cases where 
$\sigma \ge u^{-1}\alpha$.

\begin{lemma}\label{lemma:transformkro-def-2}
Let $v \in \F^{n}$ for $n \ge 2$. 
Let $\tau_{1}, \tau_{2}, v', \sigma, M = \transformro(v, 0)$, $\tau_{3} = 
\fl(\Sigma_{i}v'_{i})$, $\tau'_{2} = \rorneadd(\tau_{2}, \tau_{3})$, 
$s' = \rorneadd(\tau_{1}, \tau'_{2})$, $\delta_{2} = \tau_{2}+\tau_{3} - 
\tau'_{2}$, and $\delta_{3} = \Sigma_{i}v'_{i} - \tau_{3}$. 
If $2^{2M+2}u \le 1$ and $\sigma \ge u^{-1}\alpha$, then 
$2u^{-1}|\delta_{2}+\delta_{3}| < (1-2^{-M})|s'| < |s'|$.
\end{lemma}

\begin{proof}
  Let $\delta = \delta_{2} + \delta_{3}$. Verifying 
	$2u^{-1}|\delta_{2}+\delta_{3}| = 2u^{-1}|\delta| < |s'|$ 
	requires the respective upper bounds on $|\delta_{2}|$ and $|\delta_{3}|$.
	If $\sigma \ge u^{-1}\alpha = 2^{E_{min}+1}$, $\ulp(\sigma) = 
	2u\cdot\ufp(\sigma)$ by Definition~\ref{def:ufp-ulp}. 
	From (\ref{prop:transform-ro-6}) in 
	Lemma~\ref{lemma:transformro-inv-3-sup}, which ensures $\max_{i}|v'_{i}| < 
	\ulp(\sigma) = 2u\cdot\ufp(\sigma)$, we derive $|\tau_{3}| \le 
	2nu\cdot\ufp(\sigma)$ and $|\delta_{3}| < 
	2n(n-1)u^{2}\ufp(\sigma)$ via Property~\ref{prop:fp-faith-sum}. 
	
	\begin{minipage}{.45\linewidth}
		\begin{equation*}\label{prop:tau3-bound}
			|\tau_{3}| \le 2nu\cdot\ufp(\sigma) 
		\tag{\ref{lemma:transformkro-def-2}.1}
		\end{equation*}
	\end{minipage}
	\begin{minipage}{.45\linewidth}
		\begin{equation*}\label{prop:delta3-bound}
			|\delta_{3}| < 2n(n-1)u^{2}\ufp(\sigma) 
			\tag{\ref{lemma:transformkro-def-2}.2}
		\end{equation*}
	\end{minipage}

	We obtain an upper bound for $\delta_{2} = \tau_{2} + \tau_{3} - \tau'_{2}$
	by applying $\tau'_{2} = \rne(\tau_{2}+\tau_{3})$ from 
	Lemma~\ref{lemma:transformkro-def-1}. 
    \begin{align*}\label{prop:delta2-bound}
			|\delta_{2}| 
			&= |\tau_{2}+\tau_{3} - \tau'_{2}| \\
			&= |\tau_{2}+\tau_{3} - \rne(\tau_{2} + \tau_{3})| 
			\quad  (\text{see (\ref{prop:transformk-ro-1}) in 
			Lemma~\ref{lemma:transformkro-def-1}})\\
			&\le u|\tau_{2}+\tau_{3}| 
			\quad (\text{see Properties~\ref{prop:ufp-mag-bound} 
			and~\ref{prop:fp-add-err-rne}})\\
			&\le u(u \cdot \ufp(\tau_{1}) + 2nu\cdot\ufp(\sigma)) 
			\quad (\text{see (\ref{prop:transform-ro-15}) in 
			Lemma~\ref{lemma:transformro-inv-6-sup} and (\ref{prop:tau3-bound})})\\
			&= u^{2}(\ufp(\tau_{1}) + 2n\cdot\ufp(\sigma))
			\tag{\ref{lemma:transformkro-def-2}.3}
    \end{align*}
	
	Consequently, $\delta_{2}$ and $\delta_{3}$ induce the following bound 
	on $\delta$.
	\begin{align*}\label{prop:delta-bound}
		|\delta| \le |\delta_{2}| + |\delta_{3}| 
		&\le u^{2}(\ufp(\tau_{1}) + 2n\ufp(\sigma)) 
		+ 2n(n-1)u^{2}\ufp(\sigma)\\
		&= u^{2}(\ufp(\tau_{1}) + 2n^{2}\ufp(\sigma))
		\tag{\ref{lemma:transformkro-def-2}.4}
	\end{align*}

	The bounds on the error terms also imply the following for  
	$|\tau_{1} + \tau'_{2}|$.
		\begin{align*}\label{prop:real-sum-bound}
			|\tau_{1} + \tau'_{2}| &= |\tau_{1} + \tau_{2} + \tau_{3} - \delta_{2}|\\
			&\ge |\tau_{1}| - |\tau_{2}| - |\tau_{3}| - |\delta_{2}|\\
			&\ge |\tau_{1}| -u\cdot\ufp(\tau_{1}) - 2nu\cdot\ufp(\sigma) 
			- (u^{2}(\ufp(\tau_{1}) + 2n\ufp(\sigma))) \quad  
			(\text{see Lemma~\ref{lemma:transformro-inv-6-sup}})\\
			&\ge |\tau_{1}| -u|\tau_{1}| - 2nu\cdot\ufp(\sigma) 
			- (u^{2}(|\tau_{1}| + 2n\ufp(\sigma))) \quad 
			(\text{see Property~\ref{prop:ufp-mag-bound}})\\
			&\ge (1 - u - u^{2})|\tau_{1}| - 2nu(1+u)\ufp(\sigma) 
			\tag{\ref{lemma:transformkro-def-2}.5}
		\end{align*}

	To derive $2u^{-1}|\delta| < |s'|$ from the upper bound on $|\delta|$, 
	we require a corresponding lower bound on $|s'|$. We recall from
	Lemma~\ref{lemma:transformkro-def-1} that $s' = \rne(\tau_{1}+\tau'_{2})$.	

	\begin{minipage}{.9\linewidth}
		\begin{flalign*}\label{prop:fp-sum-bound}
			|s'| &= |\rne(\tau_{1} + \tau'_{2})| \quad 
			(\text{see (\ref{prop:transformk-ro-2}) in 
				Lemma~\ref{lemma:transformkro-def-1}})\\
			&\ge (1-u)|\tau_{1}+\tau'_{2}| \quad 
			(\text{see Properties~\ref{prop:ufp-mag-bound} 
			and~\ref{prop:fp-add-err-rne}})\\
			&\ge (1-u)((1-u-u^{2})|\tau_{1}| - 2nu(1+u)\ufp(\sigma)) \quad 
			(\text{see (\ref{prop:real-sum-bound})})\\
			&= (1-2u+u^{3})|\tau_{1}| - 2nu(1-u^{2})\ufp(\sigma)\\
			&> (1-2u)|\tau_{1}| - 2nu\cdot\ufp(\sigma)\\
			&\ge (1-2u)\ufp(\tau_{1}) - 2nu \cdot \ufp(\sigma)
			\tag{\ref{lemma:transformkro-def-2}.6}
		\end{flalign*}
	\end{minipage}
 
	Given $n \ge 2$ and $M = \lceil \log_{2}(n+2)\rceil$, it follows that  
	$2^{M} \ge 2^{2}$. The condition $2^{2M+2}u \le 1$ subsequently induces 
	$2^{-M} \ge 2^{M+2}u \ge 2^{4}u > 4u$. Additionally, $\sigma \ge u^{-1}
	\alpha$  guarantees $2^{2M+2}u\cdot\ufp(\sigma)\le\ufp(\tau_{1})$ 
	due to (\ref{prop:transform-ro-17}) in Lemma~\ref{lemma:transformro-inv-7-sup}. 
	We apply $2^{-M} > 4u$ and $2^{2M+2}u\cdot\ufp(\sigma) \le \ufp(\tau_{1})$ 
	in conjunction with the bounds on $\delta$ and $s'$ to derive 
	$2u^{-1}|\delta| < (1-2^{-M})|s'| < |s'|$.
		\begin{align*}\label{prop:delta-fp-sum-bound}
			2u^{-1}|\delta| 
			&\le 2u \cdot \ufp(\tau_{1}) + 4n^{2}u \cdot \ufp(\sigma) 
			\quad (\text{see (\ref{prop:delta-bound})}) \\
			&= 2u \cdot \ufp(\tau_{1}) + 4n(n+2)u \cdot \ufp(\sigma) 
			- 8nu\cdot\ufp(\sigma)\\
			&\le 2u \cdot \ufp(\tau_{1}) + 2^{M+2}(2^{M}-2)u\cdot\ufp(\sigma) 
			- 8nu\cdot\ufp(\sigma)\\
			&= 2u \cdot \ufp(\tau_{1}) + (1-2^{-M+1})\cdot 2^{2M+2}u \cdot 
			\ufp(\sigma) - 8nu \cdot \ufp(\sigma)\\
			&\le 2u \cdot \ufp(\tau_{1}) + (1-2^{-M+1})\ufp(\tau_{1}) 
			- 8nu \cdot \ufp(\sigma) 
			\quad (\text{see Lemma~\ref{lemma:transformro-inv-7-sup}}) \\
			&= (1+2u-2^{-M+1})\ufp(\tau_{1}) - 8nu\cdot\ufp(\sigma)\\
			&< (1-2u-2^{-M})\ufp(\tau_{1}) - 2nu\cdot\ufp(\sigma) 
			\quad (2^{-M} > 4u)\\
			&< (1-2^{-M})(1-2u)\ufp(\tau_{1}) - (1-2^{-M})2nu\cdot\ufp(\sigma)\\
			&< (1-2^{-M})|s'| < |s'|  \quad (\text{see (\ref{prop:fp-sum-bound})})
			\tag{\ref{lemma:transformkro-def-2}.7}
		\end{align*}
\end{proof}

Recall that the operation $\tau_{1}, \tau_{2}, v', \sigma, M 
= \transformro(v, 0)$ ensures $\Sigma_{i}v_{i} = \tau_{1} + 
(\tau_{2} + \Sigma_{i}v'_{i})$. We apply  
Lemma~\ref{lemma:transformkro-def-2} to certify that $s', \rho, v', \tau_{3}, 
\sigma, M = \transformkro(v)$ produces a faithful rounding of $\Sigma_{i}v_{i}$ 
(see Theorem~\ref{theorem:faith-sum} in the main paper).

\begin{theorem}\label{theorem:faith-sum-sup}
Let $v \in \F^{n}$ for $n \ge 2$. 
Let $s', \rho, v', \tau_{3}, \sigma, M = \transformkro(v)$. 
If $2^{2M+2}u \le 1$, then $s'$ is a faithful rounding of $\Sigma_{i}v_{i}$.
\end{theorem}

\begin{proof}
	We denote by $s$ the real sum $\Sigma_{i}v_{i}$. 
	If $\mu = \max_i |v_i| = 0$ (\ie, $s = 0$), then $\tau_1 = \tau_2 = 0$ and 
	$\tau_3 = \fl(\Sigma_{i}v'_{i}) = 0$. By 
	Lemma~\ref{lemma:transformkro-def-1}, it follows that $s' = 0$ as expected 
	when $s = 0$. For the remainder of the proof we assume $\mu \neq 0$.
	Given $\tau_{3} = \fl(\Sigma_{i}v'_{i}) = \Sigma_{i}v'_{i} - \delta_{3}$, 
	$\tau'_{2} = \rorneadd(\tau_{2}, \tau_{3}) = 
	\tau_{2} + \tau_{3} - \delta_{2}$, $\delta = \delta_{2} + \delta_{3}$, 
	and $s' = \rorneadd(\tau_{1}, \tau'_{2})$, we rewrite $s$ as follows.
		\begin{equation*}\label{prop:s-def}
			s = \tau_{1} + \tau_{2} + \Sigma_{i}v'_{i}
			= \tau_{1} + \tau'_{2} + \delta_{2} + \delta_{3}
			= \tau_{1} + \tau'_{2} + \delta
			= s' + (\tau_{1} + \tau'_{2} - s') + \delta 
			\tag{\ref{theorem:faith-sum-sup}.1}
		\end{equation*}
	
	Using (\ref{prop:s-def}), we confirm $s'$ is a faithful rounding of $s$ for 
	four separate cases: (i) $\sigma < u^{-1}\alpha$, (ii) $\sigma \ge u^{-1}
	\alpha$ and $|s'| \le 2^{E_{min}}$, (iii) $\sigma \ge u^{-1}\alpha$, 
	$|s'| > 2^{E_{min}}$, and $|s'| > \ufp(s')$, and (iv) $\sigma \ge u^{-1}
	\alpha$, $|s'| > 2^{E_{min}}$, and $|s'| = \ufp(s')$. 
	
	Case 1: $\sigma < u^{-1}\alpha$. If $\sigma < u^{-1}\alpha$, then 
	$\max_{i}|v'_{i}| = 0$ due to Lemma~\ref{lemma:transformro-inv-7-sup}.  
	As a result, $\tau_{3} = \fl(\Sigma_{i}v'_{i}) = 0$ and 
	$\delta_{3} = \Sigma_{i}v'_{i} - \tau_{3} = 0$. 
	Lemma~\ref{lemma:transformkro-def-1} thereby induces 
	$\tau'_{2} = \rne(\tau_{2}+\tau_{3}) = \tau_{2}$, $\delta_{2} = \tau_{2} 
	+ \tau_{3} - \tau'_{2} = 0$, $\delta = \delta_{2} + \delta_{3} = 0$, 
	and $s = \tau_{1} + \tau'_{2} + \delta = \tau_{1} + \tau'_{2}$. 
	We thus derive $s' = \rne(\tau_{1} + \tau'_{2}) = \rne(s)$, 
	and it immediately follows that $s'$ is a faithful rounding of $s$.
	
	For the remaining cases where $\sigma \ge u^{-1}\alpha$, 
	we derive $\fpred(s') < s < \fsucc(s')$, which 
	suffices to show $s'$ is a faithful rounding of $s$ due to 
	Property~\ref{prop:faith-pred-succ}.
	By Lemma~\ref{lemma:transformkro-def-1} and 
	Property~\ref{prop:fp-add-err-rne}, $s' = \rne(\tau_{1} + \tau'_{2})$ 
	and $|\tau_{1}+\tau'_{2} - s'| \le u\cdot\ufp(\tau_{1}+\tau'_{2})$.
	In conjunction with Lemma~\ref{lemma:transformkro-def-2}, which 
	guarantees $|\delta| < \frac{u}{2}|s'|$, 
	(\ref{prop:s-def}) induces the following bounds for $s$.
	\begin{align*}\label{prop:s-bound}
		s' - |\tau_{1} + \tau'_{2} - s'| - |\delta| \le \ &s \le 
		s' + |\tau_{1} + \tau'_{2} - s'| + |\delta|\\
		\Rightarrow s' - u\cdot\ufp(\tau_{1}+\tau'_{2}) - \frac{u}{2}|s'| < \ 
		&s  < s' + u\cdot\ufp(\tau_{1}+\tau'_{2}) + 
		\frac{u}{2}|s'| 
		\tag{\ref{theorem:faith-sum-sup}.2}
	\end{align*}

	Case 2: $\sigma \ge u^{-1}\alpha$ and $|s'| \le 2^{E_{min}}$. 
	If $|s'| \le 2^{E_{min}}$, then $\fpred(s') = s' - \alpha$, 
	$\fsucc(s') = s' + \alpha$, and $\ufp(\tau_{1}+\tau'_{2}) \le \ufp(s') \le 
	2^{E_{min}}$ by Definition~\ref{def:ufp-ulp} and 
	Property~\ref{prop:faith-ufp-ulp}. Furthermore, 
	Property~\ref{prop:ufp-mag-bound} guarantees $|s'| < 2\ufp(s')$. 
	From (\ref{prop:s-bound}), we derive $\fpred(s') < s < \fsucc(s')$ as 
	follows. 
		\begin{align*}
			s' - u\cdot\ufp(\tau_{1}+\tau'_{2}) - \frac{u}{2}|s'| < \ &s  
			< s' + u\cdot\ufp(\tau_{1}+\tau'_{2}) + 
			\frac{u}{2}|s'| \\
			\Rightarrow s' - u\cdot\ufp(\tau_{1}+\tau'_{2}) - u\cdot\ufp(s') < \ &s  < s' + u\cdot\ufp(\tau_{1}+\tau'_{2}) + u\cdot\ufp(s') \\
			\Rightarrow s' - 2^{E_{min}-p+1} = s' - 2u\cdot2^{E_{min}} < \ &s  
			< s' + 2u\cdot2^{E_{min}} = s' + 2^{E_{min}-p+1} \\
			\Rightarrow \fpred(s') = s' - \alpha < \ &s < s' + \alpha = \fsucc(s')
		\end{align*}

	Case 3: $\sigma \ge u^{-1}\alpha$, $|s'| > 2^{E_{min}}$, 
	and $|s'| > \ufp(s')$. The conditions $|s'| > 2^{E_{min}}$ and 
	$|s'| > \ufp(s')$ jointly produce $\fpred(s') = s' - \ulp(s') = 
	s' - 2u \cdot \ufp(s')$ and $\fsucc(s') = s' + \ulp(s') = 
	s' + 2u \cdot \ufp(s')$. Because $s' = \rne(\tau_{1}+\tau'_{2})$, 
	Property~\ref{prop:faith-ufp-ulp} dictates that $\ufp(\tau_{1}+\tau'_{2}) 
	\le \ufp(s')$ while Property~\ref{prop:ufp-mag-bound} ensures 
	$|s'| < 2\ufp(s')$. Applying $\ufp(\tau_{1}+\tau'_{2}) \le \ufp(s')$ 
	and $|s'| < 2\ufp(s')$ to (\ref{prop:s-bound}) then derives 
	$\fpred(s') < s < \fsucc(s')$.
		\begin{align*}
			s' - u\cdot\ufp(\tau_{1}+\tau'_{2}) - \frac{u}{2}|s'| < \ 
			&s  < s' + u\cdot\ufp(\tau_{1}+\tau'_{2}) + 
			\frac{u}{2}|s'|\\
			\Rightarrow s' - u\cdot\ufp(s') - u\cdot\ufp(s') < \ 
			&s  < s' + u\cdot\ufp(s') + u\cdot\ufp(s')\\
			\Rightarrow \fpred(s') = s' - 2u\cdot\ufp(s') < \ 
			&s  < s' + 2u\cdot\ufp(s') = \fsucc(s')
		\end{align*}

	Case 4: $\sigma \ge u^{-1}\alpha$, $|s'| > 2^{E_{min}}$, and $|s'| = 
	\ufp(s')$. Without loss of generality, we assume $s' > 0$, which also 
	implies $\tau_{1}+\tau'_{2} > 0$ due to Property~\ref{prop:faith-sign}. 
	If $s' > 2^{E_{min}}$ and $s' = \ufp(s')$ (\ie, $s'$ is an integer power of 
	two), then $\fpred(s') = s' - \frac{1}{2}\ulp(s') = s' - u\cdot\ufp(s')$ 
	and $\fsucc(s') = s' + \ulp(s') = s' + 2u\cdot\ufp(s')$ by 
	Definitions~\ref{def:ufp-ulp} and~\ref{def:pred-succ-fp}. 
	
	First, suppose $\tau_{1} + \tau'_{2} < s' = \ufp(s')$. If $0 < \tau_{1} + 
	\tau'_{2} < \ufp(s')$, then $\ufp(\tau_{1} + \tau'_{2}) \le 
	\frac{1}{2}\ufp(s')$. Given the definition of $s$ in (\ref{prop:s-def}), 
	$\tau_{1} + \tau'_{2} < s' = \ufp(s')$ and $\ufp(\tau_{1}+\tau'_{2})
	\le \frac{1}{2}\ufp(s')$ collectively induce $\fpred(s') < s < \fsucc(s')$.
		\begin{align*}
			&s' -u\cdot\ufp(\tau_{1} + \tau'_{2}) \le  
			s' + (\tau_{1}+\tau'_{2} - s') < s' \\
			&\Rightarrow s' - u\cdot\ufp(\tau_{1} + \tau'_{2}) 
			- |\delta| \le s < s' + |\delta| \\
			&\Rightarrow s' - u\cdot\ufp(\tau_{1}+\tau'_{2}) - \frac{u}{2}|s'| <  
			s  < s' + \frac{u}{2}|s'| \\
			&\Rightarrow s' - \frac{u}{2}\cdot\ufp(s') - \frac{u}{2}\ufp(s') < 
			s  < s' + \frac{u}{2}\ufp(s') \\
			&\Rightarrow \fpred(s') = s' - u\cdot \ufp(s') < 
			s  < s' + u\cdot\ufp(s') < s' + 2u\cdot\ufp(s') = \fsucc(s')
		\end{align*}

	The remaining case is $s' = \ufp(s') \le \tau_{1} + \tau'_{2}$, which 
	necessitates $\ufp(\tau_{1} + \tau'_{2}) = \ufp(s')$ when $s' = 
	\rne(\tau_{1}+\tau'_{2})$ due to Property~\ref{prop:faith-ufp-ulp}. 
	From (\ref{prop:s-def}), it then follows that $\fpred(s') < s < \fsucc(s')$.
		\begin{align*}
			&s' \le s' + (\tau_{1} + \tau'_{2} - s') 
			\le s' + u\cdot\ufp(\tau_{1} + \tau'_{2})  \\
			&\Rightarrow s' - |\delta| \le s \le s' + 
			u\cdot\ufp(\tau_{1} + \tau'_{2}) + |\delta| \\
			&\Rightarrow s' - \frac{u}{2}|s'| <  s  < s' + 
			u\cdot\ufp(\tau_{1} + \tau'_{2}) +  \frac{u}{2}|s'| \\
			&\Rightarrow s' - u\cdot\ufp(s') < 
			s  < s' + \frac{u}{2}\ufp(s') + u\cdot\ufp(s') \\
			&\Rightarrow \fpred(s') = s' - u\cdot \ufp(s') < 
			s  < s' + \frac{3}{2}u\cdot\ufp(s') < s' + 2u\cdot\ufp(s') = \fsucc(s')
		\end{align*}	
\end{proof}

After producing the faithfully rounded sum $s'$, $\transformkro(v)$ generates 
its second output $\rho$, which must satisfy $\rho + \Sigma_{i}v'_{i} 
= \Sigma_{i}v_{i} - s'$. By its definition,  
$\rho = \ro(\tau_{2} - \ro(s' - \tau_{1}))$ is an FP approximation of 
$\tau_{1} + \tau_{2} - s'$. 
We establish through Lemmas~\ref{lemma:rho-exact-1} and~\ref{lemma:rho-exact-2} 
that $s' - \tau_{1}, \tau_{1}+\tau_{2} - s' \in \mathbb{F}$, which 
subsequently implies $\rho = \tau_{1}+\tau_{2} - s'$. Leveraging this 
equality, we then establish through 
Theorem~\ref{theorem:faith-error-exact-sup} that 
$\rho + \Sigma_{i}v'_{i} = \Sigma_{i}v_{i} - s'$. 
Theorem~\ref{theorem:faith-error-exact-sup} corresponds to 
Theorem~\ref{theorem:faith-error-exact} from the main paper. 

\begin{lemma}\label{lemma:rho-exact-1}
Let $v \in \F^{n}$ for $n \ge 2$. 
Let $\tau_{1}, \tau_{2}, v', \sigma, M = \transformro(v, 0)$, $\tau_{3} 
= \fl(\Sigma_{i}v'_{i})$, $\tau'_{2} = \rorneadd(\tau_{2}, \tau_{3})$, 
and $s' = \rorneadd(\tau_{1}, \tau'_{2})$. If $2^{2M+2}u \le 1$, then 
$s' - \tau_{1} \in \mathbb{F}$.
\end{lemma}
\begin{proof}
	Since $s' = \rne(\tau_{1}+\tau'_{2})$, $\tau_{1} \in 
	\ulp(\tau'_{2})\mathbb{Z}$ implies $s' - \tau_{1} \in \mathbb{F}$ due to 
	Lemma~\ref{lemma:fts-second-exact}. We refer to the proof of 
	Lemma~\ref{lemma:transformkro-def-1} to confirm that 
	$\tau_{1} \in \ulp(\tau'_{2})\mathbb{Z}$. 
\end{proof}

\begin{lemma}\label{lemma:rho-exact-2}
Let $v \in \F^{n}$ for $n \ge 2$. 
Let $\tau_{1}, \tau_{2}, v', \sigma, M = \transformro(v, 0)$, $\tau_{3} 
= \fl(\Sigma_{i}v'_{i})$, $\tau'_{2} = \rorneadd(\tau_{2}, \tau_{3})$, 
and $s' = \rorneadd(\tau_{1}, \tau'_{2})$. If $2^{2M+2}u \le 1$, then 
$\tau_{1}+\tau_{2} - s' \in \mathbb{F}$.
\end{lemma}

\begin{proof}
	If $\mu = \max_{i}|v_{i}| = 0$, then $\tau_{1} = \tau_{2} = 0$, 
	$\max_{i} |v'_{i}| = 0$, and $\tau_{3} = \fl(\Sigma_{i}v'_{i}) = 0$. 
	Lemma~\ref{lemma:transformkro-def-1} then induces $\tau'_{2} = s' = 0$, which 
	immediately derives $\tau_{1} + \tau_{2} - s' \in \F$. 
	We thus henceforth only consider cases where $\mu \neq 0$. 
	When $\mu \neq 0$, $\sigma < u^{-1}\alpha$ implies 
	$\max_{i}|v'_{i}| = 0$, $\tau_{3} = \fl(\Sigma_{i}v'_{i}) = 0$, 
	$\tau'_{2} = \rne(\tau_{2}+\tau_{3}) = \tau_{2}$, and 
	$s' = \rne(\tau_{1}+\tau'_{2}) = \rne(\tau_{1}+\tau_{2})$ 
	due to Lemmas~\ref{lemma:transformro-inv-7-sup} 
	and~\ref{lemma:transformkro-def-1}. 
	Lemma~\ref{lemma:fts-delta-exact} then guarantees 
	$\tau_{1}+\tau_{2} - s' \in \mathbb{F}$. 
	For the remainder of the proof, we thus assume $\sigma \ge u^{-1}\alpha$ 
	(\ie, $\sigma \ge 2^{E_{min}+1}$ and $\ulp(\sigma) = 2u\cdot\ufp(\sigma)$).
	By Lemma~\ref{lemma:rho-exact-1}, $\tau_{2} = 0$ implies 
	$\tau_{1}+\tau_{2}-s' = \tau_{1}-s' \in \mathbb{F}$.
	Similarly, $s' = \tau_{1}$ induces $\tau_{1}+\tau_{2}-s' = 
	\tau_{2}\in \mathbb{F}$. Hence, we also assume 
	$s' \neq \tau_{1}$ and $\tau_{2} \neq 0$.

	As a prerequisite to showing $\tau_{1}+\tau_{2} - s' \in \mathbb{F}$, 
	we prove by contradiction that the outputs of $\transformro(v, 0)$ 
	satisfy $|\tau_{1}| < \frac{1}{2}u^{-1}\cdot\ufp(\sigma)$. 
	We first establish that $\frac{1}{2}u^{-1}\cdot\ufp(\sigma) \le |\tau_{1}|$ 
	implies $\transformro(v, 0)$ completed after one iteration of its loop  
	(\ie, the final iteration index is $m=1$ and $\sigma = \sigma_{0}$). 
	Using $\sigma = \sigma_{0}$, we derive $|\tau_{1}| < \ufp(\sigma)$, which  
	contradicts $\frac{1}{2}u^{-1}\cdot\ufp(\sigma) \le |\tau_{1}|$.

  	If $m \ge 2$, it must be the case that $\sigma_{m-2} \ge u^{-1}\cdot\alpha$ 
	and $|t^{(m-1)}| < \ro(2^{2M+2}u \times \sigma_{m-2})$, as 
	$\transformro$'s loop would have otherwise exited at iteration $m-1$  
	(see line 14). 
	\begin{align*}\label{prop:sign-m2-1}
		m \ge 2 \Rightarrow 
		\sigma_{m-2} \ge u^{-1}\cdot\alpha \ \text{and} \
		|t^{(m-1)}| < \ro(2^{2M+2}u \times \sigma_{m-2})
		\tag{\ref{lemma:rho-exact-2}.1}
	\end{align*}

	If  $\sigma_{m-2} \ge u^{-1}\alpha$, Property~\ref{prop:ufp-mag-bound} 
	induces $\ufp(\sigma_{m-2}) \ge u^{-1}\alpha = 2^{E_{min}+1}$. 
	Definitions~\ref{def:ufp-ulp} and~\ref{def:pred-succ-fp} along 
	with Lemma~\ref{lemma:transformro-inv-2-sup} induce 
	$\sigma_{m-2} = \fsucc(\ufp(\sigma_{m-2})) = (1+2u)\ufp(\sigma_{m-2})$. 
	It then follows that $\ro(2^{2M+2}u \times \sigma_{m-2}) = 
	\ro(2^{2M+2}u \times (1+2u)\ufp(\sigma_{m-2})) 
	= \fsucc(2^{2M+2}u\cdot\ufp(\sigma_{m-2}))$. Accordingly, 
	$|t^{(m-1)}| < \ro(2^{2M+2}u \times \sigma_{m-2})$ indicates  
	$|t^{(m-1)}| < \fsucc(2^{2M+2}u\cdot\ufp(\sigma_{m-2}))$ and  
	$|t^{(m-1)}| \le 2^{2M+2}u \cdot \ufp(\sigma_{m-2})$ for $t^{(m-1)} \in 
	\mathbb{F}$. 
	\begin{align*}\label{prop:sign-m2-2}
		m \ge 2 \Rightarrow 
		|t^{(m-1)}| \le 2^{2M+2}u \cdot \ufp(\sigma_{m-2})
		\tag{\ref{lemma:rho-exact-2}.2}
	\end{align*}	

	The final value of the running mask returned by $\transformro(v, 0)$ is 
	$\sigma = \sigma_{m-1} = \ro(2^{M+1}u \times \sigma_{m-2})$ (see line 17). 
	Since $M \ge 2$ (\ie, $M = \lceil \log_{2}(n+2) \rceil$ for $n \ge 2$), 
	$\sigma_{m-2} \ge u^{-1}\alpha$ ensures 
	$2^{M+1}u \times \sigma_{m-2} \ge 2^{M+1}\alpha > \alpha$. 
	Property~\ref{prop:ro-ufp} thus guarantees $\ufp(\ro(2^{M+1}u \times 
	\sigma_{m-2})) = \ufp(2^{M+1}u \times \sigma_{m-2})$, 
	so $\ufp(\sigma) = 2^{M+1}u\cdot\ufp(\sigma_{m-2})$. 
	Given $|t^{(m-1)}| \le 2^{2M+2}u \cdot \ufp(\sigma_{m-2})$, 
	$\ufp(\sigma) = 2^{M+1}u \cdot \ufp(\sigma_{m-2})$ produces 
	the following bound for $t^{(m-1)}$ under the condition $2^{2M+2}u \le 1$.  
	\begin{align*}\label{prop:sign-tm-1}
		m \ge 2 \Rightarrow |t^{(m-1)}| &\le 2^{2M+2}u \cdot \ufp(\sigma_{m-2}) 
		= 2^{M+1} \cdot \ufp(\sigma)\\
		&\le 2^{-M-1}u^{-1} \cdot \ufp(\sigma) 
		\le \frac{1}{8}u^{-1}\cdot\ufp(\sigma)
		\tag{\ref{lemma:rho-exact-2}.3}
	\end{align*}

	By (\ref{prop:transform-ro-8}) in Lemma~\ref{lemma:transformro-inv-3-sup}, 
	we derive $|\tau^{(m)}| < \ufp(\sigma_{m-1}) = \ufp(\sigma)$. 
	Subsequently, (\ref{prop:sign-tm-1}) induces 
	\begin{align*}\label{prop:sign-tau1-real}
		|t^{(m-1)}+\tau^{(m)}| &\le |t^{(m-1)}| + |\tau^{(m)}| 
		\le \frac{1}{8}u^{-1}\cdot\ufp(\sigma) + \ufp(\sigma)\\
		&\le u^{-1}(\frac{1}{8} + u)\ufp(\sigma) 
		\le \frac{1}{4}u^{-1}\cdot\ufp(\sigma)
		\tag{\ref{lemma:rho-exact-2}.4}
	\end{align*}

	By (\ref{prop:transform-ro-12}) in Lemma~\ref{lemma:transformro-inv-6-sup}, 
	$\tau_{1} = \rne(t^{(m-1)}+\tau^{(m)})$. Because 
	$\frac{1}{4}u^{-1}\cdot\ufp(\sigma)$ is an integer power of two 
	(\ie, requires 1 precision bit to represent) and 
	$\ufp(\sigma) \ge u^{-1}\alpha$, it follows that 
	$\frac{1}{4}u^{-1}\cdot\ufp(\sigma) \in \mathbb{F}$. 
	Property~\ref{prop:faith-bounds} subsequently enforces  
	$|\tau_{1}| \le \frac{1}{4}u^{-1}\cdot\ufp(\sigma)$, which directly 
	contradicts $\frac{1}{2}u^{-1}\cdot\ufp(\sigma)\le|\tau_{1}|$. As such, 
	$\frac{1}{2}u^{-1}\cdot\ufp(\sigma)\le|\tau_{1}|$ necessitates $m = 1$. 

	If $m = 1$ and $\sigma = \sigma_{0}$, then $\tau_{1}=\rne(t^{(0)} + 
	\tau^{(1)})$. As $t^{(0)} = \rho = 0$ for $\transformro(v, 0)$, 
	it follows that $\tau_{1} = \tau^{(1)}$. 
	From (\ref{prop:transform-ro-8}) in Lemma~\ref{lemma:transformro-inv-3-sup}, 
	we derive $|\tau_{1}| = |\tau^{(1)}| < \ufp(\sigma)$, which once again 
	contradicts $\frac{1}{2}u^{-1}\cdot\ufp(\sigma) \le |\tau_{1}|$. 
	We thus conclude $|\tau_{1}| < \frac{1}{2}u^{-1}\cdot\ufp(\sigma)$. 
	Given $|\tau_{1}| < \frac{1}{2}u^{-1}\cdot\ufp(\sigma)$, we separately 
	derive $\tau_{1}+\tau_{2}-s' \in \mathbb{F}$ for two cases: 
	(i) $|\tau_{1}| < \ufp(\sigma)$ and  (ii) $\ufp(\sigma) \le |\tau_{1}| < 
	\frac{1}{2}u^{-1}\cdot\ufp(\sigma)$.

	Case 1: $|\tau_{1}| < \ufp(\sigma)$. If $|\tau_{1}| < \ufp(\sigma)$, 
	Property~\ref{prop:ufp-mag-bound} imposes $\ufp(\tau_{1}) < \ufp(\sigma)$, 
	or alternatively, $\ufp(\tau_{1}) \le \frac{1}{2}\ufp(\sigma)$. 
	By Lemma~\ref{lemma:transformro-inv-6-sup}, $\ufp(\tau_{1}) \le 
	\frac{1}{2}\ufp(\sigma)$ derives $|\tau_{2}| \le u\cdot\ufp(\tau_{1}) 
	\le \frac{u}{2}\ufp(\sigma)$. Because $\tau_{2} \in u\cdot\ufp(\sigma)
	\mathbb{Z}$ when $\sigma \ge u^{-1}\alpha$
	(see (\ref{prop:transform-ro-14}) in Lemma~\ref{lemma:transformro-inv-6-sup}), 
	$|\tau_{2}| \le \frac{u}{2}\ufp(\sigma)$ implies $\tau_{2} = 0$. 
	Therefore, Lemma~\ref{lemma:rho-exact-1} guarantees 
	$\tau_{1}+\tau_{2} - s' = \tau_{1} - s' \in \mathbb{F}$.

	If $\ufp(\sigma) \le |\tau_{1}|$, then $\ufp(\sigma) < 2\ufp(\tau_{1})$ 
	and $\ufp(\sigma) \le \ufp(\tau_{1})$ due to 
	Property~\ref{prop:ufp-mag-bound}. By extension, $u\cdot\ufp(\sigma) 
	< 2u\cdot\ufp(\sigma) \le 2u\cdot\ufp(\tau_{1})$, so 
	Property~\ref{prop:fp-bin-factor} dictates $\tau_{1} 
	\in u\cdot\ufp(\sigma)\mathbb{Z}$. Property~\ref{prop:fp-add-factor-1} 
	enforces $s' = \rne(\tau_{1}+\tau'_{2}) \in 
	\frac{1}{2}\ulp(\tau_{1})\mathbb{Z}$, which guarantees 
	$s' \in \frac{1}{2}\ulp(\sigma)\mathbb{Z}$ and $s' 
	\in u\cdot\ufp(\sigma)\mathbb{Z}$ when $\ufp(\sigma) \le \ufp(\tau_{1})$.
	It then follows from Property~\ref{prop:fp-add-factor-2} that   
	$s' - \tau_{1} \in u\cdot\ufp(\sigma)\mathbb{Z}$.
	Given $\tau_{2} \in u\cdot\ufp(\sigma)\mathbb{Z}$ due to 
	Lemma~\ref{lemma:transformro-inv-6-sup}, Property~\ref{prop:fp-add-factor-2} 
	also induces $\tau_{1}+\tau_{2} - s' \in u\cdot\ufp(\sigma)\mathbb{Z}$.
	From Property~\ref{prop:fp-bin-factor}, we subsequently derive 
	$\tau_{1}, \tau_{2}, s' \in \alpha\mathbb{Z}$ and 
	$\tau_{1}+\tau_{2} - s' \in \max(u\cdot\ufp(\sigma), \alpha)\mathbb{Z}$. 
	\begin{equation}\label{prop:rho-bin-factor}
		\ufp(\sigma) \le |\tau_{1}| \Rightarrow \tau_{1}+\tau_{2} - s' 
		\in \max(u\cdot\ufp(\sigma), \alpha)\mathbb{Z} 
		\tag{\ref{lemma:rho-exact-2}.5}
	\end{equation}

	Due to Property~\ref{prop:fp-exact}, $|\tau_{1}+\tau_{2} - s'| 
	\le \ufp(\sigma)$ guarantees $\tau_{1}+\tau_{2} - s' \in \mathbb{F}$ 
	when $\tau_{1}+\tau_{2}-s' \in \max(u\cdot\ufp(\sigma), \alpha)\mathbb{Z}$. 
	We therefore prove $|\tau_{1}+\tau_{2} - s'| \le \ufp(\sigma)$ for 
	the remaining case where $\ufp(\sigma) \le |\tau_{1}| < \frac{1}{2}u^{-1}
	\cdot\ufp(\sigma)$.

	Case 2: $\ufp(\sigma) \le |\tau_{1}| < \frac{1}{2}u^{-1}\cdot\ufp(\sigma)$.
	From $s' = \tau_{1}+(\tau_{2}+\Sigma_{i}v'_{i}) - \delta_{1}-\delta_{2} 
	-\delta_{3}$, we obtain $\tau_{1}+\tau_{2} - s' = \delta_{1}+\delta_{2} 
	+\delta_{3}-\Sigma_{i}v'_{i} = \delta_{1}+\delta_{2} - \tau_{3}$. 
	We derive an upper bound for $\delta_{1}$ before establishing a bound for 
	$\tau_{1}+\tau_{2}-s'$. 
	We recall from the proof of Lemma~\ref{lemma:transformkro-def-1} that 
	$|\tau'_{2}| < 2\ufp(\tau_{1})$ (see (\ref{prop:sign-tau2p-bound-1})). 
	Property~\ref{prop:ufp-mag-bound} necessitates $|\tau_{1}| < 
	2\ufp(\tau_{1})$, so $|\tau_{1}+\tau'_{2}| \le |\tau_{1}| + 
	|\tau'_{2}| < 4\ufp(\tau_{1})$. Property~\ref{prop:ufp-mag-bound} 
	subsequently results in $\ufp(\tau_{1}+\tau'_{2}) \le 2\ufp(\tau_{1})$, 
	which leads to the following bound for $|\delta_{1}| = |\tau_{1}+\tau'_{2} 
	- \rne(\tau_{1}+\tau'_{2})|$.
	\begin{align*}\label{prop:sign-delta1-bound}
		|\delta_{1}| 
		&= |\tau_{1}+\tau'_{2} - \rne(\tau_{1}+\tau'_{2})| \\
		&\le u\cdot\ufp(\tau_{1}+\tau'_{2}) 
		\quad (\text{see Property~\ref{prop:fp-add-err-rne}})\\
		&\le 2u\cdot\ufp(\tau_{1})
		\tag{\ref{lemma:rho-exact-2}.6}
	\end{align*}

	When $M = \lceil \log_{2}(n+2)\rceil$ for $n \ge 2$, the condition  
	$2^{2M+2}u \le 1$ induces $2^{M+1} \le 2^{-M-1}u^{-1}\le\frac{1}{8}u^{-1}$.
	From $|\tau_{1}| < \frac{1}{2}u^{-1}\cdot\ufp(\sigma)$ and 
	Property~\ref{prop:ufp-mag-bound}, we derive $\ufp(\tau_{1}) \le 
	\frac{1}{4}u^{-1}\cdot\ufp(\sigma)$. In conjunction with 
	(\ref{prop:tau3-bound}), (\ref{prop:delta2-bound}), 
	and (\ref{prop:sign-delta1-bound}), $2^{M+1} \le \frac{1}{8}u^{-1}$ 
	and $\ufp(\tau_{1}) \le \frac{1}{4}u^{-1}\cdot\ufp(\sigma)$ result in 
	$|\tau_{1}+\tau_{2}-s'| = |\delta_{1}+\delta_{2}-\tau_{3}|<\ufp(\sigma)$. 
	\begin{align*}\label{prop:sign-rho-bound-1}
		|\tau_{1}| < \frac{1}{2}u^{-1}\cdot\ufp(\sigma) 
		\Rightarrow |\tau_{1}+\tau_{2}-s'| 
		&= |\delta_{1}+\delta_{2}-\tau_{3}|
		\le |\delta_{1}| + |\delta_{2}| + |\tau_{3}|\\
		&\le 2u\cdot\ufp(\tau_{1}) + u^{2}(\ufp(\tau_{1})+2n\cdot\ufp(\sigma)) 
		+ 2nu\cdot\ufp(\sigma) \\
		&= (2u + u^{2})\ufp(\tau_{1}) + 2n(u+u^{2})\ufp(\sigma)\\
		&< \frac{2+u}{4}\ufp(\sigma) + 2^{M+1}(u+u^{2})\ufp(\sigma) \\
		&\le \frac{2+u}{4}\ufp(\sigma) + \frac{1+u}{8}\cdot\ufp(\sigma) < 
		\ufp(\sigma) 
		\tag{\ref{lemma:rho-exact-2}.7}
	\end{align*}

	Because $\tau_{1}+\tau_{2}-s'\in\max(u\cdot\ufp(\sigma),\alpha)\mathbb{Z}$ 
	and $|\tau_{1}+\tau_{2}-s'| < \ufp(\sigma)$, we conclude via 
	Property~\ref{prop:fp-exact} that $\tau_{1}+\tau_{2}-s' \in \mathbb{F}$.
\end{proof}

\begin{theorem}\label{theorem:faith-error-exact-sup}
Let $v \in \F^{n}$ for $n \ge 2$. 
Let $s', \rho, v', \tau_{3}, \sigma, M = \transformkro(v)$. 
If $2^{2M+2}u \le 1$, then $\rho + \Sigma_{i}v'_{i} = \Sigma_{i}v_{i} - s'$.
\end{theorem}
\begin{proof}
	From Lemmas~\ref{lemma:rho-exact-1} and~\ref{lemma:rho-exact-2}, we derive  
	$\rho = \ro(\tau_{2} - \ro(s' - \tau_{1})) = \ro(\tau_{1}+\tau_{2} - s')
	= \tau_{1}+\tau_{2} - s'$. Because $\tau_{1}$ and $\tau_{2}$ emanate from 
	$\tau_{1}, \tau_{2}, v', \sigma, M = \transformro(v, 0)$, 
	Theorem~\ref{theorem:transformro-sup} ensures $\Sigma_{i}v_{i} = 
	\tau_{1}+\tau_{2} + \Sigma_{i}v'_{i}$, which then implies 
	$\tau_{1}+\tau_{2} = \Sigma_{i}v_{i} - \Sigma_{i}v'_{i}$. 
	It then follows from $\rho = \tau_{1}+\tau_{2} - s'$ that 
	$\rho =  \Sigma_{i}v_{i} - \Sigma_{i}v'_{i} - s'$.
	We thus conclude $\rho + \Sigma_{i}v'_{i} = \Sigma_{i}v_{i} - s'$.
\end{proof}

Theorem~\ref{theorem:faith-error-exact-sup} guarantees that $\transformkro$ 
produces the EFT $\Sigma_{i}v_{i} = s' + (\rho + \Sigma_{i}v'_{i})$. 
Moreover, it ensures that $\rho + \Sigma_{i}v'_{i}$ is the exact error of the 
faithfully rounded sum $s'$. 

\subsection{Computing the Sign of the Error Term (\accsignro)}
\label{sec:sup-accsignro}

For any real $r$, $\ro(r)$ is a faithful rounding of $r$ that must
have an odd significand when $r \not\in \mathbb{F}$.  If $s', \rho,
v', \tau_{3}, \sigma, M = \transformkro(v)$ for $v \in \mathbb{F}^{n}$, then 
$s'$ must be a faithful rounding of $\Sigma_{i}v_{i}$.  However, there is
no guarantee that $s'$ has an odd significand when $\Sigma_{i}v_{i}
\not\in \mathbb{F}$. If $\Sigma_{i}v_{i} \not\in \mathbb{F}$ and $s'$
has an \textit{even significand}, $\ro$ subsequently requires $s'$ and
$\ro(\Sigma_{i}v_{i})$ to be \textit{two separate FP neighbors} of
$\Sigma_{i}v_{i}$: $s' = \fpred(\Sigma_{i}v_{i})$ and
$\ro(\Sigma_{i}v_{i}) = \fsucc(\Sigma_{i}v_{i})$, or vice versa.
Discerning these cases requires comparing the magnitudes of
$\Sigma_{i}v_{i}$ and $s'$, or alternatively, identifying the sign of
$\Sigma_{i}v_{i} - s'$. Because $\transformkro$ ensures $\rho +
\Sigma_{i}v'_{i} = \Sigma_{i}v_{i} - s'$ (see
Theorem~\ref{theorem:faith-error-exact-sup}), this task is equivalent to
computing the sign of $\rho + \Sigma_{i}v'_{i}$, the sum of
$\transformkro$'s residual terms. For this purpose, we apply
$\accsignro$ (see Algorithm~\ref{alg:accsignro-new}).

Given a vector $v'$ and $\transformkro(v)$'s outputs 
$\rho$, $\tau_3$, $\sigma$, and $M$, 
$\accsignro(v', \rho, \tau_{3}, \sigma, M)$ 
produces the sign of $\rho + \Sigma_{i}v'_{i}$. 
For any real $r$, we define its sign as $\sign(r) = -1$ if $r < 0$, 
$\sign(r) = 1$ if $r > 0$, and $\sign(r) = 0$ otherwise. 
We first show in Lemma~\ref{lemma:infersign-sup} that when 
\accsignro is invoked with the outputs of 
\transformkro, \accsignro's use of \infersign (see lines 2 and 3) ensures the 
appropriate sign is returned for the easy-to-detect cases. 
Lemma~\ref{lemma:infersign-sup} corresponds to Lemma~\ref{lemma:infersign} in 
the main paper.

\begin{lemma}\label{lemma:delta3-bound-sup}
Let $v \in \F^{n}$ for $n \ge 2$. 
Let $s', \rho, v', \tau_{3}, \sigma, M = \transformkro(v)$  
and $\delta_{3} = \Sigma_{i}v'_{i} - \tau_{3}$. 
If $2^{2M+2}u \le 1$, then $|\delta_{3}| < 2^{2M+1}u^{2}\ufp(\sigma)$.
\end{lemma}

\begin{proof}
	If $\mu = \max_i |v_i| = 0$, then $\max_{i}|v'_{i}| = 0$, 
	$\tau_{3} = 0$, and $\sigma = \fsucc(2\alpha)$.  
	Subsequently, $|\delta_{3}| = 0 < 2^{2M+1}u^{2}\ufp(\sigma)$. 
	For the remaining inputs $v$ such that $\mu \neq 0$, we explore two cases:   
	$\sigma < u^{-1}\alpha$ and $\sigma \ge u^{-1}\alpha$. 
	By (\ref{lemma:transformro-inv-7-sup}.1) from 
	Lemma~\ref{lemma:transformro-inv-7-sup}, $\mu \neq 0$ and 
	$\sigma < u^{-1}\alpha$ imply 
	$\max_{i}|v'_{i}| = 0$. Subsequently, $\Sigma_{i}v'_{i} = 0$, 
	$\tau_{3} = \fl(\Sigma_{i}v'_{i}) = 0$, and 
	$|\delta_{3}| = |\Sigma_{i}v'_{i} - \tau_{3}| = 0<2^{2M+1}u^{2}\ufp(\sigma)$. 
	For the cases where $\sigma \ge u^{-1}\alpha$, we recall from the proof of 
	Lemma~\ref{lemma:transformkro-def-2} (see (\ref{lemma:transformkro-def-2}.2)) 
	that $|\delta_{3}| < 2n(n-1)u^{2}\ufp(\sigma)$. 
	Since $2^{M} = 2^{\lceil \log_{2}(n+2) \rceil} > n$, it follows that 
	$|\delta_{3}| < 2^{2M+1}u^{2}\ufp(\sigma)$.
\end{proof}

\begin{lemma}\label{lemma:infersign-sup}
Let $v \in \F^{n}$ for $n \ge 2$. 
Let $s', \rho, v', \tau_{3}, \sigma, M = \transformkro(v)$, 
$\delta' = \ro(\rho + \tau_{3})$, and 
$D = \ro(2^{2M+1}u^{2}\ufp(\sigma))$. If $2^{2M+2}u \le 1$, 
then $|\delta'| > D$ implies $\sign(\delta') = \sign(\rho + \Sigma_{i}v'_{i})$.
\end{lemma}
\begin{proof}
	We first show that (i) $D \ge 2^{2M+1}u^{2}\ufp(\sigma)$ and (ii) 
	$|\delta'| > D$ implies $|\rho + \tau_{3}| > D$. 
	If $2^{2M+1}u^{2}\ufp(\sigma) \le \alpha$, then 
	$D = \ro(2^{2M+1}u^{2}\ufp(\sigma)) = \alpha$ due to 
	Property~\ref{prop:ro-underflow}. If $2^{2M+1}u^{2}\ufp(\sigma) > \alpha$, 
	$2^{2M+1}u^{2}\ufp(\sigma)$ is a power of two that is exactly representable 
	with an even significand when $p \ge 2$, and thus 
	$D = \ro(2^{2M+1}u^{2}\ufp(\sigma)) 
	= 2^{2M+1}u^{2}\ufp(\sigma)$ due to Definition~\ref{def:ro}. 
	Hence, $D \ge 2^{2M+1}u^{2}\ufp(\sigma)$. 
	\begin{align*}\label{prop:infersign-bound-1}
		D = \ro(2^{2M+1}u^{2}\ufp(\sigma)) \ge 2^{2M+1}u^{2}\ufp(\sigma)
		\tag{\ref{lemma:infersign-sup}.1}
	\end{align*}	

	Since $D = \ro(2^{2M+1}u^{2}\ufp(\sigma))$ (\ie, a 
	faithfully rounded number), $D \in \F$. If $|\rho + \tau_{3}| \le D$, then 
	$|\delta'| \le D$ due to Property~\ref{prop:faith-bounds}. By contraposition, 
	$|\delta'| > D$ thus implies $|\rho + \tau_{3}| > D$. 
	\begin{align*}\label{prop:infersign-bound-2}
		|\delta'| > D \Rightarrow |\rho + \tau_{3}| > D
		\tag{\ref{lemma:infersign-sup}.2}
	\end{align*}	

	Using (\ref{prop:infersign-bound-1}), (\ref{prop:infersign-bound-2}), and 
	Lemma~\ref{lemma:delta3-bound-sup}, we show that $|\delta'| > D$ implies 
	$\sign(\delta') = \sign(\rho + \Sigma_{i}v'_{i})$. First, suppose 
	$\delta' > D$. Since $D > 0$, it follows that $\delta' > 0$. 
	Due to Property~\ref{prop:faith-sign} and Definition~\ref{def:ro}, 
	$\delta' > 0$ subsequently induces $\rho + \tau_{3} > 0$. 
	As such, (\ref{prop:infersign-bound-2}) and $\rho + \tau_{3} > 0$ 
	jointly imply $\rho + \tau_{3} > D$.
	Recall that $\tau_{3} = \fl(\Sigma_{i}v'_{i}) = \Sigma_{i}v'_{i} 
	- \delta_{3}$, which implies $\Sigma_{i}v'_{i} - |\delta_{3}| \le  
	\tau_{3} \le \Sigma_{i}v'_{i} + |\delta_{3}|$.
	We derive $\rho + \Sigma_{i}v'_{i} > 0$ from $\delta' > D$ as follows. 
	\begin{align*}\label{prop:infersign-bound-3}
		\delta' > D 
		&\Rightarrow \rho + \tau_{3} > D \quad
		(\text {see (\ref{prop:infersign-bound-2})})\\ 
		&\Rightarrow \rho + \tau_{3} > 2^{2M+1}u^{2}\ufp(\sigma) \quad 
		(\text{see (\ref{prop:infersign-bound-1})})\\ 
		&\Rightarrow \rho + \Sigma_{i}v'_{i} + |\delta_{3}| 
		> 2^{2M+1}u^{2}\ufp(\sigma) \quad
		(\Sigma_{i}v'_{i} - |\delta_{3}| \le \tau_{3} \le 
		\Sigma_{i}v'_{i} + |\delta_{3}|)\\
		&\Rightarrow \rho + \Sigma_{i}v'_{i} 
		> 2^{2M+1}u^{2}\ufp(\sigma) - |\delta_{3}|\\
		&\Rightarrow \rho + \Sigma_{i}v'_{i} 
		> 0 \quad (\text{see Lemma~\ref{lemma:delta3-bound-sup}})
		\tag{\ref{lemma:infersign-sup}.3}
	\end{align*}	

	Similarly, we show that $\delta' < - D < 0$, which implies  
	$\rho + \tau_{3} < 0$, induces $\rho + \Sigma_{i}v'_{i} < 0$. 
	\begin{align*}\label{prop:infersign-bound-4}
		\delta' < -D 
		&\Rightarrow \rho + \tau_{3} < -D \quad
		(\text {see (\ref{prop:infersign-bound-2})})\\ 
		&\Rightarrow \rho + \tau_{3} < -2^{2M+1}u^{2}\ufp(\sigma) \quad
		(\text{see (\ref{prop:infersign-bound-1})})\\ 
		&\Rightarrow \rho + \Sigma_{i}v'_{i} - |\delta_{3}| 
		< -2^{2M+1}u^{2}\ufp(\sigma) \quad
		(\Sigma_{i}v'_{i} - |\delta_{3}| \le \tau_{3} \le 
		\Sigma_{i}v'_{i} + |\delta_{3}|)\\
		&\Rightarrow \rho + \Sigma_{i}v'_{i} 
		< -2^{2M+1}u^{2}\ufp(\sigma) + |\delta_{3}|\\
		&\Rightarrow \rho + \Sigma_{i}v'_{i} 
		< 0
		\tag{\ref{lemma:infersign-sup}.4}
	\end{align*}

	From (\ref{prop:infersign-bound-3}) and (\ref{prop:infersign-bound-4}) 
	we conclude $|\delta'| > D$ implies $\sign(\delta') = 
	\sign(\rho + \Sigma_{i}v'_{i})$.
\end{proof}

Past its invocation of \infersign and its early exit condition,
\accsignro is structurally similar to \transformkro. 
Unlike $\transformkro$, however, $\accsignro$ invokes $\transformro$ with 
$\phi$ set to $2^{M+2}u$ instead of the default $2^{2M+2}u$ (see line 4). 
If $\phi = 2^{M+2}u$, $\transformro$'s loop break condition for its 
running accumulator (see line 14 in Algorithm~\ref{alg:transform-ro-new}) 
becomes $|t^{(m)}| \ge \ro(2^{M+2}u \times \sigma_{m-1})$. 
Since $2^{M+2} < 2^{2M+2}$, the new condition allows $\transformro$ to exit 
with a less precise running accumulator than before. The smaller 
$\phi$ value can thereby decrease the number of $\transformro$'s required 
iterations. This relaxation is possible due to the discrepancy between 
$\transformkro$ and $\accsignro$: while $\transformkro$ must produce a 
faithfully rounded sum, $\accsignro$ only requires a result with the correct 
sign. While maintaining the conditions for \transformro (\eg, 
$2^{2M+2}u \le 1$), we prove that the new break condition for \transformro is 
sufficient for \accsignro (see Theorem~\ref{theorem:acc-sign-sup}). For the 
purposes of evaluating \accsignro's usage of \transformro, we assume for 
Theorem~\ref{theorem:acc-sign-sup} that \accsignro's early exit through 
\infersign is not triggered. 

\begin{theorem}\label{theorem:acc-sign-sup}
Let $v \in \F^{n}$ for $n \ge 2$. 
Let $s', \rho, v', \tau_{3}, \sigma, M = 
\transformkro(v)$ and $\mu = \max_{i}|v'_{i}|$.
If $2^{2M+2}u \le 1$ and either (i) $\mu = 0$ or (ii) 
$\hat{\sigma} = 2^{M + \lceil \log_{2}(\mu)\rceil}$, 
$\sigma_{0} = \ro(\hat{\sigma} + \ro(2u \times \hat{\sigma}))$, 
and $\rho \in \frac{1}{2}\ulp(\sigma_{0})\mathbb{Z}$, 
then $\accsignro(v', \rho, \tau_{3}, \sigma, M) = 
\sign(\rho + \Sigma_{i}v'_{i})$.
\end{theorem}

\begin{proof}
	Let $\tau'_{1}, \tau'_{2}, v'', \sigma', M = \transformro(v', \rho)$. 
	If $\mu = \max_{i}|v'_{i}| = 0$, then $\rho + \Sigma_i v'_i = \rho$. 
	Because $\tau'_{1} = \rho$ and $\tau'_{2} = 0$ when $\mu = 0$, 
	it immediately follows that $\sign(\tau) = \sign(\rho) 
	= \sign(\rho + \Sigma_i v'_i)$.
	Assuming $\mu \neq 0$ (\ie, $\transformro$'s loop iterates at 
	least once), we summarize below the properties of 
	$\transformro$ most relevant to $\accsignro$. We denote by $m$ the index of 
	$\transformro$'s last iteration (\ie, $v'' = v'^{(m)}$).

  \begin{itemize}
    \item $\forall 1 \le i \le m, 
    \max_{j}|v'^{(i)}_{j}| < \ulp(\sigma_{i-1})$ 
    (see (\ref{prop:transform-ro-6}) from Lemma~\ref{lemma:transformro-inv-3-sup})
    \item $\forall 1 \le i \le m, 
    \rho + \Sigma_j v'_j = 
		t^{(i-1)} + \tau^{(i)} + \Sigma_{j}v'^{(i)}_{j}$ 
    (see Lemma~\ref{lemma:transformro-inv-5-sup})
		\item $\tau'_{1}+\tau'_{2} = t^{(m-1)}+\tau^{(m)}$ 
		(see (\ref{prop:transform-ro-13}) from Lemma~\ref{lemma:transformro-inv-6-sup})
    \item $\sigma_{m-1} < u^{-1}\alpha \Rightarrow 
    \max_{i}|v''_{i}| = 0$ 
		(see (\ref{prop:transform-ro-16}) from Lemma~\ref{lemma:transformro-inv-7-sup})
  \end{itemize}

  Given $\transformro$'s loop break conditions (see line 14 of 
	Algorithm~\ref{alg:transform-ro-new}), we analyze two 
	cases for the last iteration $m$: (i) $\sigma_{m-1} < u^{-1}\alpha$ and 
	(ii) $|t^{(m)}| \ge \ro(\phi \times \sigma_{m-1})$ where $\phi = 2^{M+2}u$.
	Let $s$ henceforth denote $\Sigma_i v'_i$. 
	If $\sigma_{m-1} < u^{-1}\alpha$, then $\max_{i}|v''_{i}| = 0$. 
	Due to the invariant $\rho + s = t^{(i-1)} + \tau^{(i)} 
	+ \Sigma_{j}v'^{(i)}_{j}$, it then follows that $\rho + s 
	= t^{(m-1)} + \tau^{(m)} = \tau'_{1}+\tau'_{2}$ and 
	$\tau = \ro(\tau'_{1}+\tau'_{2}) = \ro(\rho + s)$ 
	(see line 6 of \accsignro in Algorithm~\ref{alg:accsignro-new}). 
	By Property~\ref{prop:faith-sign}, we derive $\tau \cdot (\rho + s) 
	\ge 0$. Properties~\ref{prop:ro-ufp} and~\ref{prop:ro-underflow} ensure 
	$\tau = 0$ only if $\rho + s = 0$, thus $\sign(\tau) = \sign(\rho + s)$. 

  For the remaining case where $|t^{(m)}| \ge 
	\ro(2^{M+2}u \times \sigma_{m-1})$, we assume $\sigma_{m-1} \ge u^{-1}\alpha$
	(\ie, $\ulp(\sigma_{m-1}) = 2u \cdot \ufp(\sigma_{m-1})$). 
	Given $\tau'_{1}+\tau'_{2} = t^{(m-1)} + \tau^{(m)}$ and 
	$\tau = \ro(\tau'_{1}+\tau'_{2})$, we obtain 
	$\tau = \ro( t^{(m-1)} + \tau^{(m)}) = t^{(m)}$.
	Hence, $|t^{(m)}| \ge \ro(2^{M+2}u \times \sigma_{m-1})$ is equivalent 
	to $|\tau| \ge \ro(2^{M+2}u \times \sigma_{m-1})$. 
	If $\sigma_{m-1} \ge u^{-1}\alpha$, then 
	$2^{M+2}u \times \sigma_{m-1} \ge 2^{M+2}\alpha > \alpha$ 
	since $M = \lceil \log_{2}(n+2)\rceil \ge 2$ for $n \ge 2$.
  As such, $\ufp(\ro(2^{M+2}u \times \sigma_{m-1})) = 
	\ufp(2^{M+2}u\cdot \sigma_{m-1}) = 2^{M+2}u \cdot \ufp(\sigma_{m-1})$ due to 
  Property~\ref{prop:ro-ufp}. By Property~\ref{prop:ufp-mag-bound} it follows 
	that $\ro(2^{M+2}u \times \sigma_{m-1})\ge2^{M+2}u \cdot \ufp(\sigma_{m-1})$.	
	Subsequently, $|t^{(m)}| \ge \ro(2^{M+2}u \cdot \sigma_{m-1})$ implies 
	$|\tau| = |t^{(m)}| \ge 2^{M+2}u \cdot \ufp(\sigma_{m-1})$.
  
  Let $\delta = t^{(m-1)} + \tau^{(m)} - \tau$. 
  Given $\rho + s = t^{(m-1)} + \tau^{(m)} + \Sigma_{i}v''_{i}$, it 
  follows that $\rho + s = \tau + \delta + \Sigma_{i}v''_{i}$.
  Since $\tau = \ro(\tau'_{1}+\tau'_{2}) = \ro(t^{(m-1)} + \tau^{(m)})$, 
	Properties~\ref{prop:fp-add-err-ufp} and~\ref{prop:ro-ufp} ensure 
	$|\delta| < 2u \cdot \ufp(t^{(m-1)} + \tau^{(m)}) = 2u \cdot \ufp(\tau)$. 
  Property~\ref{prop:ufp-mag-bound} then induces $|\delta| \le 2u|\tau|$. 
	We recall that the condition $2^{2M+2}u \le 1$ necessitates 
	$u \le 2^{-2M-2} \le 2^{-6}$ when $M \ge 2$. Using $|\delta| \le 2u|\tau|$, 
	$\max_{i}|v''_{i}| < 2u \cdot \ufp(\sigma_{m-1})$, and $2^{M+2}u \cdot 
	\ufp(\sigma_{m-1}) \le |\tau|$, we derive the inequality below.
		\begin{align*}
			|\delta + \Sigma_{i}v''_{i}| 
			&\le |\delta| + |\Sigma_{i}v''_{i}|\\
			&< 2u|\tau| + 2nu \cdot \ufp(\sigma_{m-1})\\
			&\le 2u|\tau| + 2(2^{M}-2)u \cdot \ufp(\sigma_{m-1})\\
			&\le 2u|\tau| + (2^{M+1} - 4)u \cdot \ufp(\sigma_{m-1})\\
			&< 2u|\tau| + \frac{1}{2}|\tau| < |\tau|
		\end{align*}

  From $\rho + s = \tau + \delta + \Sigma_{i}v''_{i}$ and 
  $|\delta + \Sigma_{i}v''_{i}| < |\tau|$, we conclude    
  $\sign(\tau) = \sign(\rho + s)$.
\end{proof}

We now prove that the $\rho$ and $v'$ values returned by \transformkro satisfy 
the conditions of Theorem~\ref{theorem:acc-sign-sup}, ensuring that  
\accsignro identifies the correct sign for the general cases. 
Lemma~\ref{lemma:deltap-sign-sup} corresponds to Theorem~\ref{theorem:acc-sign} 
in the main paper. 

\begin{lemma}\label{lemma:deltap-sign-sup}
Let $v \in \F^{n}$ for $n \ge 2$. 
Let $s', \rho, v', \tau_{3}, \sigma, M = \transformkro(v)$. 
If $2^{2M+2}u \le 1$, then 
$\accsignro(v', \rho, \tau_{3}, \sigma, M) = \sign(\rho + \Sigma_{i}v'_{i})$.
\end{lemma}

\begin{proof}
	Recall from Algorithm~\ref{alg:transformk-ro-new} and 
	Lemma~\ref{lemma:transformkro-def-1} that $\rho = 
	\ro(\tau_{2} - \ro(s' - \tau_{1}))$ where $\tau_{1}, \tau_{2}, v', 
	\sigma, M = \transformro(v, 0)$, $\tau_{3} = \fl(\Sigma_{i}v'_{i})$, 
	$\tau'_{2} = \rne(\tau_{2} + \tau_{3})$, and 
	$s' = \rne(\tau_{1}+\tau'_{2})$. 
	Let $\delta' = \ro(\rho + \tau_{3})$. If $|\delta'| > 
	D = \ro(2^{2M+1}u^{2}\ufp(\sigma))$, then 
	$\infersign(\rho, \tau_{3}, \sigma, M)$ returns $\sign(\delta')$, which 
	Lemma~\ref{lemma:infersign-sup} ensures is equivalent to 
	$\sign(\rho + \Sigma_{i}v'_{i})$. 
	If the sign returned by \infersign is non-zero, \accsignro subsequently 
	returns $\sign(\delta') = \sign(\rho + \Sigma_{i}v'_{i})$ as required.
	We henceforth only consider cases such that $|\delta'| \le D$ 
	and $\infersign(\rho, \tau_{3}, \sigma, M) = 0$
	(\ie, the early exit in \accsignro is not triggered).
	If $\max_i |v'_i| = 0$, Theorem~\ref{theorem:acc-sign-sup} immediately 
	guarantees $\accsignro(v', \rho, \tau_{3}, \sigma, M) = 
	\sign(\rho + \Sigma_{i}v'_{i})$. 
	We thus also assume henceforth that $\max_i |v'_i| \neq 0$. 
	If $\sigma < u^{-1}\alpha$, Lemma~\ref{lemma:transformro-inv-7-sup} 
	induces $\max_{i}|v'_{i}| = 0$. We therefore assume for the remainder of the 
	proof that $\sigma \ge u^{-1}\alpha$.

	If $\sigma \ge u^{-1}\alpha$, Lemma~\ref{lemma:transformro-inv-7-sup} 
	enforces $\ufp(\tau_{1}) \ge 2^{2M+2}u \cdot \ufp(\sigma)$, from which we 
	derive $\ulp(\tau_{1}) \ge 2^{2M+2}u \cdot \ulp(\sigma)$.	
	Lemma~\ref{lemma:transformro-inv-3-sup} guarantees 
	$\max_{i}|v'_{i}| < \ulp(\sigma)$, which ensures 
	$\ufp(\hat{\sigma}) \le 2^{M}\ulp(\sigma)$ for 
	$\mu = \max_{i}|v'_{i}|$ and $\hat{\sigma} = 
	2^{M +\lceil \log_{2}(\mu)\rceil}$.
	Lemma~\ref{lemma:transformro-inv-2-sup} in turn leads to  
	$\ufp(\sigma_{0}) = \ufp(\hat{\sigma}) \le 2^{M}\ulp(\sigma)$, so 
	$\ulp(\sigma_{0}) \le \max(2^{M+1}u \cdot \ulp(\sigma), \alpha)$. 
	Since $\ulp(\tau_1) \ge \alpha$, 
	the previously derived $\ulp(\tau_{1}) \ge 2^{2M+2}u \cdot \ulp(\sigma)$
	implies $\ulp(\tau_{1}) \ge \ulp(\sigma_{0})$. 
	Property~\ref{prop:fp-add-factor-1} thereby guarantees 
	$\ro(s' - \tau_{1}) \in \frac{1}{2}\ulp(\sigma_{0})\mathbb{Z}$. 
	Since $\ulp(\sigma_{0}) \le \ulp(\sigma)$, 
	(\ref{prop:transform-ro-14}) from 
	Lemma~\ref{lemma:transformro-inv-6-sup} guarantees 
	$\tau_{2} \in \frac{1}{2}\ulp(\sigma_{0})\Z$. 
	Because $\ro(s' - \tau_{1}), \tau_{2} \in 
	\frac{1}{2}\ulp(\sigma_{0})\Z$, 
	Property~\ref{prop:fp-add-factor-2} induces 
	$\rho = \ro(\tau_{2} - \ro(s' - \tau_{1})) \in 
	\frac{1}{2}\ulp(\sigma_{0})\Z$. 
	Hence, $\rho$ satisfies 
	the requirements of Theorem~\ref{theorem:acc-sign-sup}. 
	By Theorem~\ref{theorem:acc-sign-sup},  
	$\accsignro(v', \rho, \tau_{3}, \sigma, M) = \sign(\rho + \Sigma_{i}v'_{i})$.
\end{proof}

\subsection{Correctly Rounded Summation and Dot Products under $\ro$ (\odddot, \oddsum)}
\label{sec:odd-sum-dot}

Augmenting $\transformkro$ with $\accsignro$, we construct $\oddsum$, 
an algorithm for correctly rounded summation under $\ro$ 
(see Algorithm~\ref{alg:odddotsum}). By invoking $\transformkro(v)$, 
$\oddsum$ obtains a faithfully rounded sum over the $n$  
FP numbers in $v$. To ascertain whether $s' = \ro(\Sigma_{i}v_{i})$, 
$\oddsum$ checks the significand parity of $s'$ (see line 4) and  
the sign of $\rho + \Sigma_{i}v'_{i}$ via $\accsignro$ (lines 5-7). 
We leverage the guarantees of $\transformkro$ and $\accsignro$ to validate this 
approach. The resultant Theorem~\ref{theorem:oddsum-sup}, which expresses  
\oddsum's correctness, corresponds to Theorem~\ref{theorem:oddsum} in the main  
paper.

\begin{theorem}\label{theorem:oddsum-sup}
Let $v \in \F^{n}$ and $M = \lceil \log_{2}(n+2) \rceil$ for $n \ge 2$. 
If $2^{2M+2}u \le 1$, then $\oddsum(v) = \ro(\Sigma_{i}v_{i})$.
\end{theorem}

\begin{proof}
	Let $s = \Sigma_{i}v_{i}$. Theorem~\ref{theorem:faith-sum-sup} guarantees 
	$s'$, the first output of $\transformkro(v)$, is a faithful rounding of $s$.
	If $s'$ has an odd significand, then \oddsum returns $s'' = s'$. It then 
	immediately follows from the definition of $\ro$ that $s'' = s' = \ro(s)$. 
	If $s'$ has an \textit{even} significand, there exist three possibilities: 
	(i) $\ro(s) = s = s'$ (\ie, $s \in \mathbb{F}$), (ii) $\ro(s) < s < s'$ 
	(\ie, $\ro(s) - s', s - s' < 0$), and (iii) $s' < s < \ro(s)$ 
	(\ie, $\ro(s) - s', s - s' > 0$). Because the latter two cases necessitate 
	that $s \not\in \mathbb{F}$, (ii) and (iii) also imply 
	$\ro(s) = \fpred(s) = \fpred(s')$ and $\ro(s) = \fsucc(s) = \fsucc(s')$ 
	respectively.
	
	Lemma~\ref{lemma:deltap-sign-sup} ensures $\delta' = \accsignro(v', \rho, \tau_{3}, \sigma, M) = \sign(\rho + \Sigma_{i}v'_{i})$. 
	By Theorem~\ref{theorem:faith-error-exact-sup}, which guarantees 
	$\rho + \Sigma_{i}v'_{i} = s - s'$, we derive $\delta' = \sign(s - s')$. 
	If $s = s'$ and $\delta' = \sign(s - s') = 0$, 
	$s'' = \oddsum(v) = s'$ as required. If $s < s'$, then $\delta' < 0$, 
	and thus $s'' = \oddsum(v) = \fpred(s')$. Lastly, 
	$s'' = \oddsum(v) = \fsucc(s')$ when $s > s'$ and $\delta' > 0$, so 
	\oddsum returns the expected value for $\ro(s)$ in all cases.
\end{proof}

We complete our correctly rounded dot product algorithm 
by combining $\oddsum$ with $\tp$ from 
Section~\ref{sec:scalar-eft}. Given two vectors $x, y \in \mathbb{F}^{n}$, 
$\tp$ on elements $x_{1}, y_{1} \in \mathbb{F}$ produces an error-free 
transformation of their real product: $v_{1}, v_{2} = \tp(x_{1}, y_{1})$ 
satisfies $v_{1} + v_{2} = x_{1} \times y_{1}$. By extension, pairwise $\tp$ on 
all elements of $x$ and $y$ produces a vector $v \in \mathbb{F}^{2n}$ 
such that $\Sigma_{i=1}^{n}(v_{2i-1}+v_{2i}) 
= \Sigma_{i=1}^{n}(x_{i} \times y_{i}) = x \cdot y$ (see lines 2 through 5). 
With this transformation enabled by $\tp$, a correctly rounded sum over $v$ 
suffices for a correct rounding of $x \cdot y$. The ensuing theorem for 
\odddot corresponds to Theorem~\ref{theorem:odddot} in the main paper.

\begin{theorem}\label{theorem:odddot-sup}
Let $x, y \in \F^{n}$ and $M = \lceil \log_{2}(2n+2) \rceil$ for $n \ge 1$. 
If $\forall_{1 \le i \le n}, x_{i} \times y_{i} \in \alpha\mathbb{Z}$ and 
$2^{2M+2}u \le 1$, then $\odddot(x, y) = \ro(x \cdot y)$.
\end{theorem}

\begin{proof}
	If $\forall_{1 \le i \le n}, x_{i} \times y_{i} \in \alpha\mathbb{Z}$, 
	then $\forall_{1 \le i \le n}, v_{2i-1} + v_{2i} = x_{i} \times y_{i}$ by 
	Lemma~\ref{lemma:tp-eft-sup}. Hence, lines 2 through 5 in 
	Algorithm~\ref{alg:odddot} guarantee $\Sigma_{i=1}^{2n}v_{i} 
	= \Sigma_{i=1}^{n}(x_{i} \times y_{i}) = x \cdot y$. 
	By Theorem~\ref{theorem:oddsum-sup}, we conclude 
	$s'' = \ro(\Sigma_{i=1}^{2n}v_{i}) = \ro(x \cdot y)$.
\end{proof}

\end{document}